\pdfoutput=1
\documentclass[runningheads]{llncs}
\usepackage[T1]{fontenc}
\usepackage{graphicx}

\usepackage{amsmath,amssymb,amsfonts,mathtools}
\usepackage{bm}
\usepackage{enumitem}
\usepackage{microtype}
\usepackage{subcaption}
\usepackage{multirow}
\usepackage{booktabs}
\usepackage[colorlinks,allcolors=blue,bookmarksdepth=2]{hyperref}
\usepackage{cryptocode}
\usepackage[nameinlink,capitalize,noabbrev]{cleveref}
\usepackage{color}
\usepackage{tikz}
\usetikzlibrary{arrows,automata,cd, graphs, positioning, fit, decorations.pathreplacing}

\usepackage[colorinlistoftodos]{todonotes}

\newcommand{\F}{\mathbb{F}}
\newcommand{\NN}{\mathbb{N}}

\newcommand{\Fq}{\mathbb{F}_q}

\newcommand{\Ccal}{\mathcal{C}}

\newcommand{\RS}{\mathrm{RS}}
\newcommand{\Diag}{\mathsf{Diag}}
\newcommand{\D}{\mathrm{d}}
\newcommand{\Eq}{\mathrm{eq}}

\newcounter{algorithm}[section]
\renewcommand{\thealgorithm}{\thesection.\arabic{algorithm}}
\crefname{algorithm}{Algorithm}{Algorithms}
\Crefname{algorithm}{Algorithm}{Algorithms}
\newcommand{\algcaption}[2]{%
  \refstepcounter{algorithm}%
  \par\medskip\noindent\textbf{Algorithm~\thealgorithm. #1}\label{#2}\par\smallskip
}
\makeatletter

\renewcommand{\theH@pclinenumber}{\thealgorithm.\arabic{@pclinenumber}}

\makeatother

\begin{document}
\title{ListFold: Field-Agnostic Polynomial Commitment with Improved Mutual Correlated Agreement}
\titlerunning{ListFold}
\author{Ignacio Cascudo \inst{1} \and Daniele Cozzo \inst{2} \and Dario Fiore \inst{1} \and
        Antonio Guimar{\~a}es \inst{1} \and Aoxuan~Li \inst{1}}
\authorrunning{I. Cascudo et al.}
\institute{IMDEA Software Institute, Madrid, Spain\\
  \email{ignacio.cascudo@imdea.org},
  \email{dario.fiore@imdea.org}\\ \email{antonio.guimaraes@imdea.org},
  \email{aoxuan.li@software.imdea.org}
  \and
  Universitat Pompeu Fabra, Barcelona, Spain\\
  \email{daniele.cozzo@upf.edu}}
\maketitle              %
\begin{abstract}
We present ListFold, a folding-based polynomial commitment protocol for foldable linear codes. For a linear code of relative minimum distance $\Delta$, we prove mutual correlated agreement up to the Johnson radius $\delta<1-\sqrt{1-\Delta}$ for candidates satisfying three random evaluations of their message polynomials before folding. In the interactive evaluation protocol, the responses identify a nearby polynomial for the given opening. Different openings of a malformed commitment may select different polynomials.

We compare ListFold with Basefold on the same foldable code. At rate $1/16$ with one fold per oracle, the largest proof-size reduction is a factor of $3.3$ at $12$ variables, and the largest verification speedup is a factor of $1.7$ at $22$ variables. The latter benchmark uses $83$ consistency queries for ListFold and $255$ for Basefold.
\end{abstract}

\section{Introduction}

Succinct Non-interactive ARguments of Knowledge (SNARKs) are powerful cryptographic primitives that allow a prover to convince a verifier of the validity of a statement with a proof that is much shorter than the size of the witness.
SNARKs are frequently built from polynomial commitment schemes (PCSs) \cite{ben2016interactive,bunz2020transparent,chiesa2020marlin,setty2020spartan,campane2021lunar}, and many PCS constructions with a transparent setup are obtained by compiling an interactive oracle proof of proximity (IOPP) with Fiat--Shamir and Merkle Tree commitments \cite{ben2018fast,ben2020deep,ben2020proximity}.

In an IOPP, the prover provides oracle access to a string $\varphi$, and the verifier queries this oracle, as well as other oracles sent during the protocol, to test if $\varphi$ is close to the target code $\Ccal$. In common cases, the string is an encoded evaluation of polynomials.
In folding-based IOPPs, the verifier provides random challenges that allow reducing the problem of testing if a large oracle $\varphi$ is close to the code $\Ccal$ to testing if a smaller oracle $\varphi'$ is close to a smaller code $\Ccal'$. This reduction is performed round by round until reaching a small codeword $\varphi_0$, e.g., of constant size, that can be fully given to, and checked by, the verifier.

A common approach to perform this reduction is a process called \emph{folding}~\cite{zeilberger2024basefold} that consists in dividing a large oracle $\varphi$ into a `left' part $\varphi_l$ and a `right' part $\varphi_r$ and, given a random challenge $z$ from the verifier, defining the shorter oracle as $\varphi' = \varphi_l + z \cdot \varphi_r$.
The soundness of each round of folding is governed by how reliably the verifier can reject oracles that are far from the code.
This analysis relies on the \textit{proximity gap} \cite{ben2020proximity}, a property
ensuring that if the fraction of $z$ for which $\varphi_l + z \cdot \varphi_r$ is $\delta$-close to $\Ccal'$ is non-negligible, then $\varphi_l$ and $\varphi_r$ are themselves close to $\Ccal'$.
The proximity gap $\delta$ governs both efficiency and soundness: a larger $\delta$ allows the verifier to achieve a fixed soundness target with fewer queries at each round, reducing verification time and proof size.

For a code with minimum distance $\Delta$, a basic use of the proximity gap in the soundness analysis is safe only in the unique decoding regime where $\delta < \Delta/2$.
Beyond this radius, in the list-decoding regime, the folded oracle may be close to several codewords, and a cheating prover may continue the protocol with a different one.
Since a larger $\delta$, beyond the unique-decoding radius, would lead to shorter proofs, several works \cite{ben2020proximity,habock2024basefold,arnon2025whir,zeilberger2026khatam,bordage2025all} investigated how to analyze soundness in the list-decoding regime. To do so, Arnon, Chiesa, Fenzi, and Yogev \cite{arnon2025whir} introduced the stronger notion of \emph{mutual correlated agreement} (MCA), which guarantees that, whenever a random linear combination of two oracles is close to a code, the two oracles themselves must agree with some codewords on a large \emph{common} subset of coordinates.

For Reed--Solomon codes with minimum distance $\Delta_\RS$, it has been shown \cite{habock2024basefold,guo2025deepfold,arnon2025whir}
how to achieve MCA with radius $\delta$ up to the Johnson bound, i.e., $\delta \leq 1-\sqrt{1-\Delta_\RS}$.
On the other hand, for every linear code with minimum distance $\Delta$, the best known guarantees stop at the 1.5 Johnson bound $1 - (1 - \Delta)^{1/3}$ \cite{zeilberger2026khatam,gao2024linear,bordage2025all}, and closing this gap has been open.

The gap matters in practice because Reed--Solomon-based IOPPs cannot always be used: FRI-style protocols \cite{ben2018fast} need evaluation domains with large multiplicative subgroups (equivalently, many roots of unity), which many application-determined fields do not have. A prominent example is verifiable computation over FHE-native fields, where one cannot freely switch to a subgroup-friendly extension field without incurring substantial overhead \cite{cascudo2025verifiable,arxiv:CCCFGS26}.

This situation raises two questions. \emph{First, is it possible to achieve mutual correlated agreement up to the Johnson radius for linear codes beyond Reed--Solomon? Second, which concrete code family turns such a guarantee into an efficient, field-agnostic polynomial commitment with logarithmic proof size?}

\medskip
Our work addresses these two questions with a focus on reducing \emph{verification time and proof size}.
We use the stronger MCA guarantee to reduce the number of consistency queries needed for a fixed soundness target, thereby reducing both the verifier's checking work and the authentication data included in the proof.
Our contributions are as follows.

\begin{itemize}
      \item \textbf{Johnson-radius MCA beyond Reed--Solomon codes.}
            We show that any linear code $\Ccal$ can achieve mutual correlated agreement up to the Johnson radius $\delta < 1-\sqrt{1-\Delta_{\Ccal}}$, provided that the folding step is preceded by three random evaluation constraints on the encoded messages (see Section \ref{sec:intro-mca} for more details).
            Notably, our technique does not require any subgroup structure in the evaluation domain.
            Therefore, compared with prior work's analyses for general linear codes based on $1.5$-Johnson-type thresholds, our result reaches the stronger Johnson-radius regime previously only known for Reed--Solomon codes.
      \item \textbf{Field-agnostic folding IOPP/PCS instantiation.}
            We propose ListFold, a folding-based IOPP for foldable linear codes, and show that the resulting protocol has logarithmic rounds and low-query verification, while supporting fields where roots-of-unity domains are unavailable.
            For a top oracle of length $n$, a fixed query count, bounded folds per oracle, and a constant-size base code, commitment takes $O(n\log n)$ time and subsequent folding and sumcheck work takes $O(n)$. The algebraic transcript and queried symbols occupy $O(\log n)$ field elements. With individual Merkle paths the authenticated proof occupies $O(\log^2 n)$ words, counting each field element and digest as one word.
      \item \textbf{Implementation and experimental evaluation.}
            We support our theoretical results with a full implementation of Basefold~\cite{zeilberger2024basefold} and ListFold (which uses Basefold's foldable code with our Johnson-radius MCA analysis). We also compare with Basefold using Khatam's parameters~\cite{zeilberger2026khatam}.
            At code rate $1/16$ over a degree-four extension of a 48-bit prime field, ListFold reduces proof size by a factor of up to $3.3$ relative to Basefold, with the largest reduction at $12$ variables. Verification is up to $1.7$ times as fast as Basefold's, with the largest speedup at $22$ variables, where ListFold uses $83$ consistency queries compared with Basefold's $255$.

\end{itemize}

We elaborate on each contribution below and then give a roadmap for the rest of the paper.

\subsection{Proximity gap and mutual correlated agreement}\label{sec:intro-mca}
We briefly recall the notions we use. A code is $(\delta,L)$-list-decodable if every received word has at most $L$ codewords within relative distance $\delta$. Our $(\delta,b,\tau)$-line-decodability formulation preserves selected candidates: from any $b$ distinct scalars $z$ and chosen codewords $c_z$ within distance $\delta$ of $\varphi_l+z\varphi_r$, it identifies at least $\tau$ of these candidates on one affine codeword line $c_z=v_0+zv_1$.

List decoding bounds the number of nearby codewords, but does not by itself relate the candidates associated with different folding challenges.
We impose additional constraints on their messages.
Before the folding challenge is sampled, the verifier samples three independent multilinear evaluation points, and the prover supplies three degree-at-most-one response polynomials in the challenge.
A nearby candidate must satisfy all three evaluations simultaneously.
Our key refinement is a triple-counting argument: three decoded messages that are not affine in the folding challenge can match the affine responses only if their nonzero interpolation defect vanishes at all three sampled points. This cubic suppression matches the cubic count of candidate triples, removing the cube-root probability loss of the single-sample DEEP analysis (see \Cref{lem:improved-deep-line-decodability}).
This gives constrained line-decodability while retaining arbitrary selections of candidates. Taking $\tau=n+1$ yields strong constrained MCA at the Johnson radius. Except with probability at most $(L\log_2 k+n)/q$, every nearby codeword satisfying the three OOD constraints is a linear combination of two codewords that agree with the original oracles on every coordinate where the combined oracle agrees with that candidate.

The analysis mirrors the protocol structure. Each round of folding combines two oracles using a random scalar and imposes linear constraints on the encoded message, so the natural decoding object is an affine line of received words rather than a single word. Line-decodability guarantees the consistency required for this setting: if sufficiently many constrained combinations are close to the code, then a subset of their selected nearby codewords has the form $v_0+zv_1$ for fixed codewords $v_0,v_1$. MCA converts this statement into a coordinate-wise agreement property that the verifier can test with a small number of queries.

\subsection{Application to IOPP and PCS}
We use sumcheck-style constraints to encode evaluations of multilinear polynomials and construct an IOPP for the corresponding constrained foldable linear code.
Combining this IOPP with Merkle commitments gives a multilinear polynomial commitment protocol over fields where smooth evaluation domains are unavailable. We prove knowledge soundness of the interactive evaluation protocol in the random-oracle model (\Cref{thm:knowledge-soundness}). The proof uses out-of-domain responses to identify a polynomial in the decoding list that is consistent with the evaluation transcript. Its uniqueness holds for continuations of the same opening after the first OOD responses. Different openings of a malformed commitment may select different nearby polynomials.

For fixed query count $t$, bounded folds per oracle and a constant-size base code, the protocol uses $O(\log n)$ rounds. The algebraic messages and queried oracle symbols total $O(\log n)$ field elements. The PCS also sends one root per committed oracle and authenticates each opening along a Merkle path.
With Merkle authentication, verification takes $O(\log^2 n)$ time.
\Cref{sec:experiments} reports proof sizes and verification times across the benchmark configurations.

\subsection{Related works}

\paragraph{MCA and proximity gaps.}
Let $\Delta_{\Ccal}$ denote the (relative) minimum distance of the underlying code family, and let $\delta'$ denote the proximity radius at which one seeks sound rejection/agreement guarantees (i.e., the verifier should reject words at distance $>\delta'$).
For general linear codes, \cite{zeilberger2026khatam,gao2024linear,bordage2025all} establish agreement/proximity thresholds up to the $1.5$ Johnson-type radius $\delta' \approx 1-(1-\Delta_{\Ccal})^{1/3}$.
For Reed--Solomon codes, stronger Johnson-radius bounds are known, corresponding to $\delta' \approx 1-\sqrt{1-\Delta_{\Ccal}}$~\cite{habock2024basefold,guo2025deepfold}.
In this work, we show that general linear codes, with the added message-evaluation constraints, achieve the same Reed--Solomon--level Johnson bound, $\delta' \approx 1-\sqrt{1-\Delta_{\Ccal}}$, by leveraging out-of-domain sampling.

\paragraph{IOPPs.}
FRI, STIR, and WHIR are efficient IOPP constructions but are tied to Reed--Solomon structure and therefore are not field-agnostic~\cite{ben2018fast,ben2020deep,arnon2024stir,arnon2025whir}. Basefold~\cite{zeilberger2024basefold} is field-agnostic, but its MCA-style argument is within unique-decoding bounds.
Khatam~\cite{zeilberger2026khatam} improves the Basefold analysis to the list-decoding radius, but the proximity gap is a 1.5 Johnson-radius style bound.
In contrast, our protocol has a Johnson-radius style proximity gap and MCA guarantee.

Brakedown is field-agnostic but has proof size and verification time $O(\sqrt{n})$~\cite{golovnev2023brakedown}.
BrakingBase~\cite{nair2025brakingbase} combines the Brakedown code and the Basefold PCS. The verification time is $O(\log n)$, but the construction is within the unique-decoding regime only.
Tensorswitch~\cite{bunz2025tensorswitch} and \cite{baweja2025query} are IOPPs for tensor codes. Both works have $O(\log n)$ verification time. However, the proximity gap of \cite{baweja2025query} is a 1.5 Johnson-radius style bound. Also, the base code in \cite{bunz2025tensorswitch} is a Reed--Solomon code or an RAA code, and the IOPP is not field-agnostic.
We note that a typical tensor-code IOPP initializes the tensor code by combining a linear-time encodable code with a foldable base code, e.g., a Reed--Solomon code or a random foldable code. The IOPP is then reduced to the IOPP of the base code, e.g. WHIR or Basefold. A compatible foldable base code could instead use ListFold as its base-code IOPP.

We summarize the comparison of related work in \Cref{tab:related-work-comparison}.

\begin{table}[htbp]
      \centering
      \small
      \setlength{\tabcolsep}{4pt}
      \renewcommand{\arraystretch}{1.2}
      \resizebox{\textwidth}{!}{\begin{tabular}{|l|l|c|c|l|l|}
                  \hline
                  \textbf{IOPP}                            & \textbf{Code} & \textbf{Type} & \textbf{Field-agnostic} & \textbf{Proximity radius}                           & \textbf{Verif. time}          \\
                  \hline
                  FRI~\cite{ben2018fast,ben2020proximity}              & RS            & Uni           & No                      & $\textcolor{blue}{1-\sqrt{1-\Delta_{\Ccal}}}$ & $\textcolor{blue}{O(\log n)}$ \\
                  \hline
                  STIR~\cite{arnon2024stir}                & RS            & Uni           & No                      & $\textcolor{blue}{1-\sqrt{1-\Delta_{\Ccal}}}$ & $\textcolor{blue}{O(\log n)}$ \\
                  \hline
                  WHIR~\cite{arnon2025whir}                & RS            & Multi         & No                      & $\textcolor{blue}{1-\sqrt{1-\Delta_{\Ccal}}}$ & $\textcolor{blue}{O(\log n)}$ \\
                  \hline
                  Basefold~\cite{zeilberger2024basefold,habock2024basefold}       & Foldable      & Multi         & \textcolor{blue}{Yes}   & $\lesssim \Delta_{\Ccal}/2$                   & $\textcolor{blue}{O(\log n)}$ \\
                  \hline
                  Khatam~\cite{zeilberger2026khatam}       & Foldable      & Multi         & \textcolor{blue}{Yes}   & $1-\sqrt[3]{1-\Delta_{\Ccal}}$                & $\textcolor{blue}{O(\log n)}$ \\
                  \hline
                  Brakedown~\cite{golovnev2023brakedown}   & Brakedown     & Multi         & \textcolor{blue}{Yes}   & $\lesssim \Delta_{\Ccal}/2$                   & $\widetilde{O}(\sqrt{n})$     \\
                  \hline
                  BrakingBase~\cite{nair2025brakingbase}   & Brakedown     & Multi         & \textcolor{blue}{Yes}   & $\lesssim \Delta_{\Ccal}/2$                   & $\textcolor{blue}{O(\log n)}$ \\
                  \hline
                  Tensorswitch~\cite{bunz2025tensorswitch} & TC (RS base)  & Multi         & No                      & $\textcolor{blue}{1-\sqrt{1-\Delta_{\Ccal}}}$ & $\textcolor{blue}{O(\log n)}$ \\
                  \hline
                  \cite{baweja2025query}                   & TC            & Multi         & \textcolor{blue}{Yes}   & $1-\sqrt[3]{1-\Delta_{\Ccal}}$                & $\textcolor{blue}{O(\log n)}$ \\
                  \hline
                  ListFold (This work)                     & Foldable      & Multi         & \textcolor{blue}{Yes}   & $\textcolor{blue}{1-\sqrt{1-\Delta_{\Ccal}}}$ & $\textcolor{blue}{O(\log n)}$ \\
                  \hline
            \end{tabular}}
      \caption{High-level comparison of related work.
            RS denotes a Reed--Solomon code,
            and TC denotes a tensor code.
            Tensorswitch uses an RS base code. The radius column reports the regime of the cited proximity analysis. ListFold's MCA guarantee at the Johnson radius applies to candidates satisfying three OOD evaluations per fold. Verifier costs are in the oracle model. The ListFold entry counts fold and sumcheck checks at fixed query count.
            We instantiate Khatam using our protocol design,
            but with Khatam's MCA analysis in place of our Johnson-radius MCA analysis.}
      \label{tab:related-work-comparison}
\end{table}

\subsection{Roadmap}
\Cref{sec:prelim} introduces the coding and proof-system notions. \Cref{sec:mca} establishes constrained MCA for linear codes, \Cref{sec:polycom} constructs ListFold, and \Cref{sec:experiments} reports the benchmarks. The appendices give additional definitions (\Cref{app:notions}), the deferred MCA proofs (\Cref{app:mca}), and the soundness, extraction, and complexity analyses (\Cref{app:pcs}).

\section{Background and Notions}\label{sec:prelim}

In this section we briefly recall the standard notions. Our focus is on linear error-correcting codes and their list-decoding and proximity properties.

\subsection{Coding Theory}
\paragraph{Linear Codes.}
A \emph{linear code} of block length $n$ over a finite field $\Fq$ is a linear subspace $\Ccal \subseteq \Fq^n$ with dimension $k$.
The \emph{rate} of $\Ccal$ is $R = k/n$.
Define
$
    d_H(x,y):=|\{j:x_j\neq y_j\}|$,
$
    \Delta(x,y):=\frac{d_H(x,y)}n.
$
Its \emph{minimum (Hamming) distance} is
$
    \D_\Ccal = \min\{d_H(x,y) \big| x,y \in \Ccal,\, x \neq y\}
$.
We often normalize by the block length and speak of the
\emph{relative distance} $\Delta_\Ccal = \D_\Ccal/n$.
For a word $x \in \Fq^n$, write $\Delta(x,\Ccal) := \min_{c \in \Ccal} \Delta(x,c)$.
If $k+\D_\Ccal = n+1$, then $\Ccal$ is a \emph{maximum distance separable (MDS) code}.

$\Ccal$ is associated with a generator matrix $G \in \Fq^{k \times n}$, whose rows span $\Ccal$. The encoding of a message $m \in \Fq^k$ is $c = mG$.

\paragraph{List Decoding}
For a linear code $\Ccal$ with minimum distance $\Delta_\Ccal$, classical (unique) decoding algorithms correct up to $\Delta_\Ccal/2$ fraction of errors. \emph{List decoding}, introduced by Elias~\cite{elias1957list} and Wozencraft~\cite{wozencraft1958list} and developed by Guruswami and Sudan~\cite{guruswami1998improved}, relaxes this requirement: given a received word $y \in \Fq^n$ and an error radius $\delta$, the goal is to output all codewords $c \in \Ccal$ with $\Delta(y,c) \leq \delta$.

\begin{definition}[List-decodability]\label{def:list-decodable}
    A code $\Ccal\subseteq\Fq^n$ is $(\delta,L)$-list-decodable if for every $\varphi\in\Fq^n$ the number of codewords within (relative) distance $\delta$ is bounded by $L$: $|\{c\in\Ccal:\Delta(\varphi,c)\le\delta\}|\le L$.
    Let $\operatorname{List}(\Ccal, \varphi, \delta) = \{c\in\Ccal:\Delta(\varphi,c)\le\delta\}$ denote the list of all such codewords.
\end{definition}

\subsection{Interactive Oracle Proofs and Polynomial Commitments}
\begin{definition}[Interactive Oracle Proof (IOP)]\label{def:iopsimple}
    Let $R \subseteq \mathcal{X}\times\mathcal{W}$ be a relation and let
    $\mathsf{Lang}(R) := \{\mathbf{x} \in \mathcal{X} : \exists \mathbf{w} \in \mathcal{W},\ (\mathbf{x},\mathbf{w})\in R\}$.
    A public-coin $k$-round IOP for $R$ is a protocol between a prover $\mathsf{Prv}$ and a verifier $\mathsf{Vrf}$ in which the prover sends oracle messages
    $\varphi_0,\varphi_1,\ldots,\varphi_k$, and $\mathsf{Vrf}$ uses random challenges
    $z_1,\ldots,z_k$ and queries selected locations of these oracle messages.
    The verifier outputs a bit in $\{0,1\}$.
\end{definition}
We defer the formal definition of IOP to~\Cref{def:iop}.

\begin{definition}[IOPP]\label{def:iopp}
    Let $R \subseteq \mathcal{X}\times\mathcal{W}$ be a relation and let $\mathsf{IOP}=(\mathsf{Prv},\mathsf{Vrf})$ be as in \Cref{def:iop}.
    We say $\mathsf{IOP}$ is a $\nu(\cdot)$-\emph{interactive oracle proof of proximity} (IOPP) for $R$ and function $\nu(\cdot)$ if it satisfies completeness and the following soundness condition: for every input $\mathbf{x}$, every oracle $\mathbf{w}$ that is $\delta$-far (relative Hamming distance) from all $\mathbf{w}'$ with $(\mathbf{x},\mathbf{w}')\in R$, and every unbounded adversary $\mathcal{A}$ whose message $\varphi_j$ may depend on $(\mathbf{x},\mathbf{w})$, its private coins, and the challenges $z_1,\ldots,z_j$ received so far (with no challenges available for $\varphi_0$),
    \[
        \Pr
        \!\left[
            \mathsf{Vrf}^{\,\mathbf{w},\varphi_0,\ldots,\varphi_k}(\mathbf{x},z_1,\ldots,z_k)=1
            \right]
        \le \nu(\delta).
    \]
\end{definition}

Round-by-round soundness bounds the probability of escaping a doomed transcript at any single verifier challenge~\cite{canetti2019fiat}. \Cref{proof:roundbyround} studies these transitions and uses a joint bound on the OOD and folding challenges to obtain the interactive acceptance bound in \Cref{thm:roundbyround}.
\begin{definition}[Round-by-Round Soundness]
    A public-coin IOP for $R$ has $\epsilon(\cdot)$ round-by-round soundness if there exists a set $\mathcal{D}$ of doomed transcripts such that:
    \begin{itemize}
        \item If $x\notin\mathsf{Lang}(R)$, $(x,\emptyset)\in\mathcal{D}$.
        \item If $(x,\mathbf{tr})\in\mathcal{D}$, where $\mathbf{tr}$ is the partial transcript, then for every message $m$ that the prover can send, we have \[
                  \Pr_{\mu\leftarrow\mathsf{Chal}(x,\mathbf{tr}\Vert m)}\left((x,\mathbf{tr}\Vert m\Vert \mu )\notin\mathcal{D}\right)\le \epsilon(\lambda),
              \] where $\mathsf{Chal}(x,\mathbf{tr}\Vert m)$ is the prescribed distribution of the next verifier challenge conditional on the current transcript, and $\lambda$ is the security parameter.
        \item For any complete transcript $\mathbf{tr}$, if $(x,\mathbf{tr})\in \mathcal{D}$, the verifier rejects the proof.
    \end{itemize}
\end{definition}

\subsection{Proximity Testing}
In interactive proofs we often need to test \emph{proximity}: given oracle access to $\varphi \in \Fq^n$, decide whether $\Delta(\varphi,\Ccal) \le \delta$, without fully decoding.
If at least a $\delta$ fraction of positions reveal a disagreement, one uniform query misses all disagreements with probability at most $1-\delta$. For $\ell$ independent queries, the probability of missing every disagreement is at most $(1-\delta)^\ell$.
To make this term at most $2^{-\lambda}$ it suffices to take $\ell\ge\lceil\lambda/[-\log_2(1-\delta)]\rceil$ for $0<\delta<1$. A larger detectable disagreement fraction therefore permits fewer queries.

\paragraph{Mutual correlated agreement}
A recurring pattern is \emph{correlated} or \emph{mutual} agreement. Let $\varphi=(\varphi_l,\varphi_r)$ and let $\varphi'=\varphi_l+z\varphi_r$ for random $z$.
If $\varphi'$ is close to $\Ccal$ for many $z$, proximity tests and list-decoding imply that both components $\varphi_l,\varphi_r$ must agree with codewords on a large common subset, up to negligible error.
This consensus property underlies folding-based protocols and their soundness analyses.

\subsection{Sum-Check Protocol}
We recall the sum-check protocol and properties of multilinear polynomials.
A multilinear polynomial $\hat f\in\F [X_1,X_2,\dots,X_d]$ can be expressed as the following sum
\[
    \hat f(X_1,X_2,\dots,X_d) = \sum_{\mathbf{b}\in\{0,1\}^{d}} \hat f(\mathbf{b})\cdot \Eq_\mathbf{b}(X_1,X_2,\dots,X_d)
\]
where $\Eq_\mathbf{b}(X_1,X_2,\dots,X_d)=\prod_{i=1}^{d}[\mathbf{b}[i]X_i+(1-\mathbf{b}[i])(1-X_i)]$.
Therefore, an evaluation claim $\hat f(\mathbf{z})=y$ is equivalent to the sum-check claim
$$y=\sum_{\mathbf{b}\in\{0,1\}^{d}}\hat f(\mathbf{b})\cdot \Eq_\mathbf{b}(\mathbf{z}) = \sum_{\mathbf{b}\in\{0,1\}^{d}} g(\mathbf{b})$$
for the polynomial $g = \hat f \cdot \Eq_\mathbf{z}$ of degree $2$.
We briefly recall the classical sum-check protocol \cite{lund1992algebraic}. Its main idea is to reduce the problem of evaluating a multivariate polynomial over the hypercube to a single evaluation query at a random point.
\begin{itemize}
    \item The prover sends a univariate polynomial $g_d(X) = \sum_{\mathbf{b}\in\{0,1\}^{d-1}} g(\mathbf{b},X)$. The verifier checks $g_d(0)+g_d(1) = y$, and sends $r_{d}\xleftarrow{\$}\F$. The problem is reduced to checking $g_d(r_{d})=\sum_{\mathbf{b}\in\{0,1\}^{d-1}} g(\mathbf{b},r_{d})$.
    \item From rounds $i$ from $d-1$ to $1$, the prover sends a univariate polynomial
          \[
              g_{i}(X) = \sum_{\mathbf{b}\in\{0,1\}^{i-1}} g(\mathbf{b},X,r_{i+1},\dots,r_{d})
              .
          \]
          The verifier checks $g_i(0)+g_i(1)=g_{i+1}(r_{i+1})$ and sends $r_{i}\xleftarrow[]{\$}\F$.
    \item The verifier queries $g(r_1,\dots,r_{d})$ and checks if $g(r_1,\dots,r_{d}) = g_1(r_1)$.
\end{itemize}
The protocol runs in $d$ rounds, and the prover sends $O(d \cdot \deg(g))$ field elements. The verifier makes $O(d\cdot \deg(g))$ field operations and queries $g$ at a single random point.

\section{Mutual correlated agreement}\label{sec:mca}
The proximity gap is a key notion for constructing IOPPs with optimal query complexity. Let $\mathcal{F}$ be a family of algebraic structures, e.g., lines, curves or affine spaces. A code $\Ccal$ has proximity gap $\delta$ with respect to $\mathcal{F}$ if either \textit{all} elements in $\mathcal{F}$ are at distance less than $\delta$ from $\Ccal$, or \textit{most} elements in $\mathcal{F}$ are at distance greater than $\delta$ from $\Ccal$.
Mutual correlated agreement (MCA) is a stronger property. Except for a small fraction of combination challenges, every set of at least $(1-\delta)n$ coordinates on which the combination agrees with a codeword is also an agreement set for each original oracle with a codeword. The same set of coordinates must work for both original oracles.

For $\mathcal{F}$ the family of affine lines, for any linear code $\Ccal$ with relative minimum distance $\Delta_\Ccal$, DEEP-FRI \cite{ben2020deep} establishes the proximity gap up to the so-called ``1.5 Johnson radius'', i.e., $\delta < 1 - (1-\Delta_\Ccal)^{1/3}$. DEEP-FRI also shows that Reed-Solomon codes have proximity gap up to the Johnson radius, i.e., $\delta < 1 - \sqrt{1-\Delta_\Ccal}$, with the help of evaluating a point sampled from a larger domain. Such technique is also called out-of-domain sampling. They also show their result can be extended to arbitrary linear codes.\footnote{The following work \cite{ben2020proximity} shows Reed-Solomon codes have proximity gap up to the Johnson radius bound without relying on out-of-domain sampling. However, in this case, their technique only works for Reed-Solomon codes.}

For MCA, prior work~\cite{zeilberger2026khatam,gao2024linear,bordage2025all} gives a guarantee for general linear codes up to the 1.5 Johnson radius. Here we reach the Johnson radius for candidates satisfying three out-of-domain message evaluations.

For any oracles $\varphi_l,\varphi_r\in\Fq^n$, we explain the out-of-domain sampling as follows.
Assume the prover claims that both $\varphi_l$ and $\varphi_r$ are in the code $\Ccal$. The verifier samples a point $\mathbf x \gets \Fq^{\log k}$, and sends it to the prover.
The prover replies with a linear function $B_{x}(Z)$, which is supposed to be the evaluation of the multilinear polynomial decoded from $\varphi_l$ and $\varphi_r$ at $\mathbf{x}$. In the honest case, $B_x(Z) = \Ccal^{-1}(\varphi_l)(\mathbf{x}) + Z \cdot \Ccal^{-1}(\varphi_r)(\mathbf{x})$, where $\Ccal^{-1}(\varphi)$ is the multilinear polynomial decoded from $\varphi$. The verifier then checks the proximity of $\varphi_l + z \varphi_r$ to the constrained code $\mathsf{cC}$ for a random $z$.
Here $\mathsf{cC}$ denotes the set of all codewords in $\Ccal$ such that the corresponding message $f$ satisfies the constraint $f(\mathbf{x}) = B_x(z)$.
Our theorem uses three independent samples of this type. Except with probability at most $(L\log_2 k+n)/q$ over the samples and the subsequent scalar $z$, every nearby codeword $c$ satisfying the three constraints can be written as $c=v_0+zv_1$, where $v_0,v_1\in\Ccal$ agree with $\varphi_l,\varphi_r$, respectively, on every coordinate where $c$ agrees with $\varphi_l+z\varphi_r$.

The argument combines two ingredients: (i) Johnson bound list decoding coupled with our three-sample refinement of the out-of-domain sampling technique~\cite[Lemma~4.6]{ben2020deep}, yielding constrained line-decodability that preserves arbitrarily selected nearby codewords; and (ii) the reduction from line-decodability to MCA in~\cite[Theorem~3.5]{goyal2026optimal}. Applying the latter with $n+1$ selected candidates gives agreement on each candidate's original agreement set, without a loss in the agreement radius.

\subsection{Mutual Correlated Agreement from Line-Decodability}
\begin{figure}[!t]
    \centering
    \captionsetup{skip=4pt}
    \tikzset{
        result/.style={draw, rectangle, align=center, text width=2.9cm,
            minimum height=0.9cm, inner sep=3pt, font=\scriptsize},
        notion/.style={result, dashed},
        dependency/.style={->, >=stealth, semithick},
        background/.style={dependency, dashed}
    }
    \begin{tikzpicture}
        \path (-1.86,0);
        \node[notion] (lddef) at (0,0)
            {\Cref{def:line-decodable}\\Line-decodability};
        \node[result, very thick] (ordinary) at (3.7,0)
            {\Cref{lem:mutual-corr-agreement-linedec}\\Line-decodability\\$\Rightarrow$ MCA};
        \node[notion] (mcadef) at (7.4,0)
            {\Cref{def:mca}\\Mutual correlated\\agreement};

        \draw[background] (lddef) -- (ordinary);
        \draw[background] (mcadef) -- (ordinary);
    \end{tikzpicture}
    \caption{Line-decodability and mutual correlated agreement in \Cref{lem:mutual-corr-agreement-linedec}.}
    \label{fig:ordinary-mca-dependencies}

    \vspace{6pt}
    \begin{tikzpicture}
        \node[notion] (code) at (0,0)
            {\Cref{def:constrained-linear}\\Constrained linear code};
        \node[result] (list) at (3.7,0)
            {\Cref{lem:list-decodability}\\Johnson list bound};
        \node[notion] (robustdef) at (7.4,0)
            {\Cref{def:robust}\\Robust sets};

        \node[notion] (clddef) at (0,-1.25)
            {\Cref{def:constrained-line-decodable}\\Constrained\\line-decodability};
        \node[result] (deep) at (3.7,-1.25)
            {\Cref{lem:improved-deep-line-decodability}\\Improved DEEP line decoding};
        \node[result] (robust) at (7.4,-1.25)
            {\Cref{lemma:robust-distance}\\Distance $\Rightarrow$ robustness};

        \node[notion] (cmcadef) at (0,-2.5)
            {\Cref{def:constrained-mca}\\Constrained MCA};
        \node[result] (cld) at (3.7,-2.5)
            {\Cref{lem:line-decodability}\\Constrained line decoding};

        \node[result] (conversion) at (3.7,-3.85)
            {\Cref{lem:mutual-corr-agreement-constrained-lindec}\\Constrained line decoding\\$\Rightarrow$ constrained MCA};
        \node[result] (counting) at (7.4,-3.85)
            {\Cref{lem:exact-line-agreement}\\Exact agreement\\on the same set};
        \node[result, very thick] (final) at (3.7,-5.2)
            {\Cref{thm:cag-mca}\\MCA for constrained\\linear codes};

        \draw[background] (code) -- (list);
        \draw[background] (code) -- (clddef);
        \draw[background] (code.west) -- ++(-0.3,0)
            |- (cmcadef.west);
        \draw[background] (robustdef) -- (robust);
        \draw[background] (clddef) -- (cld);
        \draw[background] (cmcadef) -- (conversion);
        \draw[dependency] (list) -- (deep);
        \draw[dependency] (deep) -- (cld);
        \draw[dependency] (robust) -- (cld);
        \draw[dependency] (cld) -- (conversion);
        \draw[dependency] (counting) -- (conversion);
        \draw[dependency] (conversion) -- (final);
        \draw[dependency] (cld.south east) -- (5.55,-3.125)
            -- (5.55,-4.7) -- (final.north east);
    \end{tikzpicture}
    \caption{Dependencies leading to \Cref{thm:cag-mca}.
        Solid arrows indicate result dependencies; dashed arrows indicate notions used.
        \Cref{lem:mutual-corr-agreement-constrained-lindec} adapts the reduction in \Cref{lem:mutual-corr-agreement-linedec}.}
    \label{fig:mca-dependencies}
\end{figure}
\Cref{fig:ordinary-mca-dependencies,fig:mca-dependencies} summarize the logical structure of this section.
We first recall the standard notions of line-decodability and mutual correlated agreement.
Mutual correlated agreement was introduced by \cite{arnon2025whir} as a strengthening of correlated agreement.
Subsequent work~\cite{goyal2026optimal} gave an abstract route from line- or curve-decodability to mutual correlated agreement. We use the following formulation, which retains the particular nearby codewords selected at each scalar.
\begin{definition}[Line-decodability]\label{def:line-decodable}
    Let $\delta\in(0,1)$ and let $\tau,b$ be integers with $2\leq\tau\leq b\leq q$.
    A linear code $\Ccal\subseteq\Fq^n$ is $(\delta,b,\tau)$-line-decodable if the following holds for all $\varphi_l,\varphi_r\in\Fq^n$, every set $A\subseteq\Fq$ with $|A|\geq b$, and every choice of codewords $(c_z)_{z\in A}$ satisfying
    \[
        c_z\in\Ccal,\qquad
        \Delta(\varphi_l+z\varphi_r,c_z)\leq\delta.
    \]
    There exist $v_0,v_1\in\Ccal$ and $T\subseteq A$ with $|T|\geq\tau$ such that
    \[
        c_z=v_0+zv_1\qquad(z\in T).
    \]
    The conclusion concerns the selected codewords $c_z$, rather than other nearby codewords.
\end{definition}

We use the same-agreement-set notion of mutual correlated agreement introduced in~\cite{arnon2025whir}, specialized to affine combinations of two oracles.
\begin{definition}[Mutual Correlated Agreement]\label{def:mca}
    Let $\Ccal\subseteq\Fq^n$ be a linear code, $\delta\in(0,1)$, and $\beta\in[0,1]$.
    The code has $(\delta,\beta)$-mutual correlated agreement if, for every $\varphi_l,\varphi_r\in\Fq^n$, with probability at least $1-\beta$ over $z\gets\Fq$, the following holds simultaneously for every $S\subseteq[n]$ with $|S|\geq(1-\delta)n$:
    if $(\varphi_l+z\varphi_r)|_S=c|_S$ for some $c\in\Ccal$, then there exist $v_0,v_1\in\Ccal$ such that
    \[
        \varphi_l|_S=v_0|_S,\qquad
        \varphi_r|_S=v_1|_S.
    \]
    In particular, the conclusion uses the given set $S$, without discarding any of its coordinates.
\end{definition}

\begin{lemma}[Mutual Correlated agreement from Line-Decodability { \cite[Theorem~3.5]{goyal2026optimal}}]\label{lem:mutual-corr-agreement-linedec}
    Let $\Ccal\subseteq\Fq^n$ be a linear code, $\delta\in(0,1)$, and let $b$ be an integer with $n+1\leq b\leq q$.
    If $\Ccal$ is $(\delta,b,n+1)$-line-decodable, then it has $(\delta,b/q)$-mutual correlated agreement.
\end{lemma}

\subsection{Constrained Codes}

\begin{definition}[Constrained Linear Code]\label{def:constrained-linear}
    Let $\Ccal\subseteq \Fq^n$ be a linear code of dimension $k=2^a$ (hence  encoding messages of length $k$), and let $G\in\F^{k\times n}$ be a generator matrix for $\Ccal$. Let $\hat{w}\in \F[X_0, X_1,\dots,X_{\log k}]$ be a ``weight'' multilinear polynomial and $\sigma\in\F$ be a target value. For a message $\mathbf{f} \in \Fq^k$, let $c = \mathbf{f}G$ be the corresponding codeword and $\hat{f} \in \F[ X_1,\dots,X_{\log k}]$ denote the multilinear polynomial whose coefficients are given by the vector $\mathbf{f}$. The constrained code associated with $(\Ccal,\hat{w},\sigma)$ is
    $
        \mathsf{cC}_{\Ccal,\hat{w},\sigma} \;:=\; \bigl\{\, c \in \Ccal : c = \mathbf{f} G ,\; \sum_{b\in\{0,1\}^{\log k}} \hat{w}\bigl(\hat{f}(b),b\bigr) = \sigma \,\bigr\}.
    $
    For convenience, for $\Sigma : = [(\hat{w}_1, \sigma_1),(\hat{w}_2, \sigma_2),\dots,(\hat{w}_m, \sigma_m)]$, we define $\mathsf{cC}_{\Ccal, \Sigma} = \bigcap_{i=1}^m \mathsf{cC}_{\Ccal, \hat{w}_i, \sigma_i}$.
\end{definition}

Intuitively, $\mathsf{cC}_{\Ccal,\hat{w},\sigma}$ is obtained by taking the base code $\Ccal$ and filtering to those codewords whose underlying message $f$ satisfies a (linear) global constraint (here written as a weighted sum over the Boolean hypercube). In our application to polynomial commitments, we use this type of constraints to encode evaluations of the committed polynomial, including the main evaluation $\hat f(\bm z)$ to be proven as well as extra ``out-of-domain'' evaluations.

\begin{remark}
    WHIR~\cite{arnon2025whir} defines constrained Reed-Solomon codes.
    Here we generalize the definition to linear codes.
    In our work, we fix $(\hat{w}_\mathbf{x},\sigma)$ to be an evaluation constraint of the form $\hat{f}(\mathbf{x}) = \sigma$, where $\mathbf{x}\in\Fq^{\log k}$ is a random point.
    Writing $\bm X=(X_1,\dots,X_{\log k})$, the weight is $\hat w_{\mathbf x}(X_0,\bm X)=X_0\Eq_{\mathbf x}(\bm X)$, where
    \[
        \Eq_{\mathbf x}(\bm X)=\prod_{i=1}^{\log k}\bigl[\mathbf{x}[i]X_i+(1-\mathbf{x}[i])(1-X_i)\bigr].
    \]
\end{remark}

Here we give the constrained versions needed for out-of-domain sampling. The response polynomials may depend on the entire sampled tuple, but are fixed before the independent scalar $z$. The line-decodability statement applies to any choice of nearby codewords satisfying these constraints, including codewords for which the conclusion of constrained MCA does not hold.
\begin{definition}[Constrained line-decodability]\label{def:constrained-line-decodable}
    Let $\Ccal\subseteq \Fq^n$ be a linear code of dimension $k=2^a$. For each $\mathbf x\in\Fq^a$, let $\hat{w}_\mathbf{x}$ be the evaluation constraint. Let $\mathbb{B}$ be a family of degree-at-most-one response polynomials indexed by $\overrightarrow{\mathbf{x}}
        :=(\mathbf{x}_1,\ldots,\mathbf{x}_m)\in (\Fq^{\log k})^m$, $i\in[m]$, $\varphi_l\in\Fq^n$, and $\varphi_r\in\Fq^n$.  When  $\varphi_l$, $\varphi_r$ are fixed, define (as a shorthand) $
        B_{\overrightarrow{\mathbf{x}}}^{(i)}(Z)
        :=
        \mathbb{B}
        [\overrightarrow{\mathbf{x}},i,\varphi_l,\varphi_r](Z)
        \in\Fq[Z]_{\leq1},
    $ and let $
        \Sigma_{\overrightarrow{\mathbf{x}},z}
        :=
        \left[
            \left(
            \hat{w}_{\mathbf{x}_i},
            B_{\overrightarrow{\mathbf{x}}}^{(i)}(z)
            \right)
            \right]_{i=1}^{m}
    $.
    Fix $\delta\in(0,1)$, $\beta\in(0,1]$, and an integer $\tau$ with $2\leq\tau\leq q$.
    The code is $(\mathbb B,\delta,\beta,\tau,m)$-constrained-line-decodable if the following holds for all $\varphi_l,\varphi_r\in\Fq^n$ and every family of sets $A_{\overrightarrow{\mathbf x}}\subseteq\Fq$ with selected codewords $(c_{z,\overrightarrow{\mathbf x}})_{z\in A_{\overrightarrow{\mathbf x}}}$ satisfying
    \[
        \begin{aligned}
            c_{z,\overrightarrow{\mathbf x}}
            &\in\mathsf{cC}_{\Ccal,\Sigma_{\overrightarrow{\mathbf x},z}},\\
            \Delta(\varphi_l+z\varphi_r,c_{z,\overrightarrow{\mathbf x}})
            &\leq\delta.
        \end{aligned}
    \]
    If
    \[
        \Pr_{\substack{
            z\gets\Fq\\
            \overrightarrow{\mathbf x}\gets(\Fq^a)^m
        }}
            [z\in A_{\overrightarrow{\mathbf x}}]
        \geq\beta,
    \]
    then there exist a tuple $\overrightarrow{\mathbf x}$, codewords $v_0,v_1\in\Ccal$, and a set $T\subseteq A_{\overrightarrow{\mathbf x}}$ with $|T|\geq\tau$ such that
    \[
        c_{z,\overrightarrow{\mathbf x}}=v_0+zv_1
        \qquad(z\in T).
    \]
    Since $\tau\geq2$, the selected candidates' constraints also imply the full-line identities
    \[
        B_{\overrightarrow{\mathbf x}}^{(j)}(Z)
        \equiv\widehat f_{v_0}(\mathbf x_j)
                  +Z\widehat f_{v_1}(\mathbf x_j)
        \qquad(j\in[m]),
    \]
    where $\widehat f_v$ denotes the message polynomial encoded by $v$.
\end{definition}
\begin{definition}[Constrained mutual correlated agreement]
    \label{def:constrained-mca}
    Use the notation of \Cref{def:constrained-line-decodable}, with $\delta\in(0,1)$ and $\beta\in[0,1]$.
    The code has $(\mathbb B,\delta,\beta,m)$-constrained mutual correlated agreement if, for every $\varphi_l,\varphi_r\in\Fq^n$, with probability at least $1-\beta$ over independent
    $\overrightarrow{\mathbf x}\gets(\Fq^a)^m$ and $z\gets\Fq$, the following holds simultaneously for every codeword
    \[
        c\in\mathsf{cC}_{\Ccal,\Sigma_{\overrightarrow{\mathbf x},z}}
        \quad\text{with}\quad
        \Delta(\varphi_l+z\varphi_r,c)\leq\delta.
    \]
    Define its full agreement set
    \[
        S_z(c):=\{i\in[n]:\varphi_l[i]+z\varphi_r[i]=c[i]\}.
    \]
    There exist codewords $v_0,v_1\in\Ccal$ satisfying
    \[
        \begin{gathered}
            c=v_0+zv_1,\\
            \varphi_l|_{S_z(c)}=v_0|_{S_z(c)},\qquad
            \varphi_r|_{S_z(c)}=v_1|_{S_z(c)},
        \end{gathered}
    \]
    as well as
    \[
        B_{\overrightarrow{\mathbf x}}^{(j)}(Z)
        \equiv\widehat f_{v_0}(\mathbf x_j)
                  +Z\widehat f_{v_1}(\mathbf x_j)
        \qquad(j\in[m]).
    \]
\end{definition}

\begin{lemma}[Johnson list bound for the base code and its constrained subsets]\label{lem:list-decodability}
    Let $\Ccal$ be a linear code of relative distance $\Delta_{\Ccal}$, and let $\delta < 1-\sqrt{1-\Delta_{\Ccal}}$.
    There exists $L=\mathsf{poly}(n)$ such that $\Ccal$ and each constrained subset $\mathsf{cC}_{\Ccal,\Sigma}$ are $(\delta,L)$-list-decodable.
\end{lemma}
\begin{proof}
    The Johnson bound~\cite{johnson1962new} bounds each decoding list of $\Ccal$ by a polynomial in $n$. Intersecting the list with $\mathsf{cC}_{\Ccal,\Sigma}$ preserves this upper bound.
\end{proof}

The counting argument uses the list of the base code at each scalar, fixed before the OOD points are drawn. The next lemma applies to any subset of the scalars with nearby constrained codewords and any choice of one such codeword at each scalar in that subset.

\begin{lemma}[Constrained line-decodability of linear codes]
    \label{lem:line-decodability}
    Let $\Ccal$ be a linear code of dimension
    $
        k=2^a
    $
    and relative distance $\Delta_{\Ccal}$.
    Let
    $
        0<\delta<1-\sqrt{1-\Delta_{\Ccal}},
    $
    and let $L=\mathsf{poly}(n)$ be the list-size bound such that $\Ccal$ is $(\delta,L)$-list-decodable.
    Fix an integer $\tau$ satisfying
    $
        3\leq \tau\leq q,
    $
    and set
    $
        N:=q^a,
    $
    $
        s:=q^a-(q-1)^a+1.
    $
    Let $\mathbb B$ be any response family as in \Cref{def:constrained-line-decodable}, and let $\beta\in(0,1]$ satisfy
    $
        \beta
        >
        L\frac{s-1}{N}
        +
        \frac{\tau-1}{q}.
    $
    Then $\Ccal$ is
    $
        (\mathbb B,\delta,\beta,\tau,3)
        \text{-constrained-line-decodable}.
    $

\end{lemma}

\begin{remark}\label{rem:simplerbeta}
    In particular, using that     	   $
        \frac{s-1}{N}
        =
        1-\left(1-\frac1q\right)^a
        \leq
        \frac aq,
    $
    we have
    $
        L\frac{s-1}{N}
        +
        \frac{\tau-1}{q}
        \leq
        \frac{La+\tau-1}{q}.
    $
    Therefore the lemma above holds for $\beta> \frac{La+\tau-1}{q}$.
\end{remark}

To prove \cref{lem:line-decodability}, we express the evaluation constraint from \Cref{def:constrained-linear} as an inner product on message coefficients. Write $a=\log_2 k$ and index the coefficient vector $\mathbf f$ by $\mathbf e\in\{0,1\}^a$, so that
$
    \hat f(\mathbf X)
    =\sum_{\mathbf e\in\{0,1\}^a}
    f_{\mathbf e}\prod_{i:e_i=1}X_i.
$
For an evaluation point $\mathbf x\in\Fq^a$, define its evaluation vector
$
    \nu(\mathbf x)
    :=\left(\prod_{i:e_i=1}x_i\right)_{\mathbf e\in\{0,1\}^a}
    \in\Fq^k,
$
where the empty product is $1$. Then the earlier weighted-sum constraint satisfies
\begin{equation}\label{eq:evaluation-inner-product}
    \sum_{\mathbf b\in\{0,1\}^a}
    \hat w_{\mathbf x}\bigl(\hat f(\mathbf b),\mathbf b\bigr)
    =\hat f(\mathbf x)
    =\langle\mathbf f,\nu(\mathbf x)\rangle.
\end{equation}
Thus $\mathbf fG\in\mathsf{cC}_{\Ccal,\hat w_{\mathbf x},\sigma}$ if and only if $\langle\mathbf f,\nu(\mathbf x)\rangle=\sigma$. 
In the constraint notation below, we distinguish evaluation points $\mathbf x\in\Fq^a$ from inner-product vectors $\mathbf y\in\Fq^k$. 

We first restate the definition of robust sets and its connection to the minimum distance of linear codes.
\begin{definition}[Robust]\label{def:robust}
    A set $S \subseteq \mathbb{F}^k$ is called $d$-robust if every subset of $S$ of size $d$ contains a basis for $\mathbb{F}^k$.
\end{definition}
The following lemma connects the robust property with the minimum distance of linear codes.
\begin{lemma}[Robustness and minimum distance {\cite[Problem~2.8]{roth2006introduction}}]\label{lemma:robust-distance}
    Fix a full-rank matrix $G \in \mathbb{F}_q^{k \times N}$ with $N \ge k$, and let
    $
        \Ccal = \{ \mathbf{x} \cdot G \mid \mathbf{x} \in \mathbb{F}_q^k \}
    $
    be the linear code generated by $G$. Then the set of columns of $G$ is $d$-robust if and only if the minimum distance of $\Ccal$ is at least $N - d + 1$.
\end{lemma}

The single-sample DEEP bound~\cite[Lemma~4.6]{ben2020deep} has a cube-root dependence on the robust set's relative hyperplane-intersection bound.
Our refinement removes this probability loss by using three independent out-of-domain samples.
The improvement is quantitative: list-decodability supplies the decoding radius, while the three-sample argument improves the probability threshold needed for constrained line-decodability.
The original lemma is stated in~\Cref{lem:deep-line-decodability} for completeness.
We first state the lemma for arbitrary vectors $\mathbf y$ and then specialize to $\mathbf y=\nu(\mathbf x)$.
\begin{lemma}[Improved~\Cref{lem:deep-line-decodability}]
    \label{lem:improved-deep-line-decodability}
    Let $\Ccal\subseteq\Fq^n$ be a linear code of dimension $k$
    that is $(\delta,L)$-list-decodable, and let
    $G\in\Fq^{k\times n}$ be a full-rank generator matrix for $\Ccal$.
    Let $E\subseteq\Fq^k$ be an $s$-robust set of size $N$, where
    $
        k\leq s\leq N.
    $
    Let $\varphi_l,\varphi_r\in\Fq^n$. For every
    $\overrightarrow{\mathbf y}
        =(\mathbf y_1,\mathbf y_2,\mathbf y_3)\in E^3$
    and every $j\in\{1,2,3\}$, let
    $
        B_{\overrightarrow{\mathbf y}}^{(j)}(Z)
        \in\Fq[Z]_{\leq1}
    $
    be an arbitrary polynomial of degree at most one.
    Fix an integer $\tau$ satisfying
    $
        3\leq \tau\leq q,
    $
    and let $\beta$ satisfy
    $
        \beta
        >
        L\frac{s-1}{N}
        +
        \frac{\tau-1}{q}.
    $
    For $\overrightarrow{\mathbf y}\in E^3$ and $z\in\Fq$, define the code subject to these three inner-product constraints by
    \[
        \Ccal^{\mathrm{ip}}_{\overrightarrow{\mathbf y},z}
        :=
        \left\{
        c=\mathbf f_cG\in\Ccal
        \;\middle|\;
        \langle\mathbf f_c,\mathbf y_j\rangle
        =B_{\overrightarrow{\mathbf y}}^{(j)}(z)
        \text{ for }j=1,2,3
        \right\}.
    \]
    Here $\mathbf f_c\in\Fq^k$ is the unique message satisfying $c=\mathbf f_cG$. 

    For every $\overrightarrow{\mathbf y}\in E^3$, let $A_{\overrightarrow{\mathbf y}}\subseteq\Fq$ be arbitrary, and for every $z\in A_{\overrightarrow{\mathbf y}}$ choose any codeword satisfying
    \[
        \begin{aligned}
            c_{z,\overrightarrow{\mathbf y}}
            &\in\Ccal^{\mathrm{ip}}_{\overrightarrow{\mathbf y},z},\\
            \Delta(\varphi_l+z\varphi_r,c_{z,\overrightarrow{\mathbf y}})
            &\leq\delta.
        \end{aligned}
    \]
    Suppose that
    \[
        \Pr_{\overrightarrow{\mathbf y}\gets E^3,\ z\gets\Fq}
            [z\in A_{\overrightarrow{\mathbf y}}]
        \geq\beta.
    \]
    Then there exist a tuple $\overrightarrow{\mathbf y}\in E^3$, codewords $v_0,v_1\in\Ccal$, and a set $T\subseteq A_{\overrightarrow{\mathbf y}}$ with $|T|\geq\tau$ such that
    \[
        c_{z,\overrightarrow{\mathbf y}}=v_0+zv_1
        \qquad(z\in T).
    \]
    Writing $v_b=\mathbf f_{v_b}G$, these witnesses also satisfy
    \[
        B_{\overrightarrow{\mathbf y}}^{(j)}(Z)
        \equiv\langle\mathbf f_{v_0},\mathbf y_j\rangle
                  +Z\langle\mathbf f_{v_1},\mathbf y_j\rangle
        \qquad(j=1,2,3).
    \]
\end{lemma}
\begin{proof}
    We defer the proof to \Cref{proof:improved-deep-line-decodability}.
\end{proof}

\paragraph{Why three samples suffice.}
Write $\rho:=(s-1)/N$. For a fixed triple of candidate messages $\mathbf f_1,\mathbf f_2,\mathbf f_3$ at distinct scalars $z_1,z_2,z_3$, set $\lambda:=(z_3-z_2)/(z_1-z_2)$ and $\mathbf d:=\mathbf f_3-\lambda\mathbf f_1-(1-\lambda)\mathbf f_2$.
The triple is non-affine in $z$ precisely when $\mathbf d\ne\mathbf0$.
Matching the affine responses forces $\langle\mathbf d,\mathbf y_j\rangle=0$ for every sample $j$.
Robustness bounds each such event by $\rho$, so three independent samples give probability at most $\rho^3$.
There are at most $L^3$ candidate triples for each scalar triple.
Conversely, if no affine family contains $\tau$ of the chosen codewords at any sampled tuple, and $A=|A_{\overrightarrow{\mathbf y}}|$ for that tuple, there are at least $(A-\tau+1)_+^3$ non-affine triples of these codewords.
Since the average size of $A_{\overrightarrow{\mathbf y}}$ is at least $q\beta$, counting and Jensen's inequality give
\[
    (q\beta-\tau+1)_+^3
    \leq q^3L^3\rho^3,
    \qquad
    \beta\leq L\rho+\frac{\tau-1}{q}.
\]
This contradicts the lemma's hypothesis.
With only one or two samples, the same argument leaves a $\rho^{1/3}$ or $\rho^{2/3}$ loss, respectively; three samples match the cubic count.
The lists of nearby codewords are fixed before sampling, and the response polynomials cancel in $\mathbf d$. Thus the sets $A_{\overrightarrow{\mathbf y}}$, the codewords $c_{z,\overrightarrow{\mathbf y}}$, and the response polynomials may all depend on the full sampled tuple.

We now instantiate \cref{lem:improved-deep-line-decodability} with a robust set $E$ obtained from Reed-Muller codes.

\begin{proof}[Proof of \cref{lem:line-decodability}]
    Let $G'\in\Fq^{k\times q^a}$ have columns $\nu(\mathbf x)$ indexed by $\mathbf x\in\Fq^a$, using the same monomial order as the message coefficients. Thus $\mathbf fG'=(\hat f(\mathbf x))_{\mathbf x\in\Fq^a}$, and $G'$ generates the Reed-Muller code of $a$-variate multilinear polynomials. This code has dimension $k=2^a$ and minimum distance $(q-1)^a$.

    Set $E:=\{\nu(\mathbf x):\mathbf x\in\Fq^a\}$ and $s_{\mathrm{RM}}:=q^a-(q-1)^a+1$. The map $\nu:\Fq^a\to E$ is a bijection, since its degree-one coordinates recover $\mathbf x$. Hence $|E|=q^a$, and \cref{lemma:robust-distance} shows that $E$ is $s_{\mathrm{RM}}$-robust.

    Fix $\varphi_l,\varphi_r\in\Fq^n$. For $\overrightarrow{\mathbf x}\in(\Fq^a)^3$, set $\mathbf y_j:=\nu(\mathbf x_j)$ for $j=1,2,3$, and define
    $
        B_{\overrightarrow{\mathbf y}}^{(j)}(Z)
        :=\mathbb B[\overrightarrow{\mathbf x},j,\varphi_l,\varphi_r](Z)
        =B_{\overrightarrow{\mathbf x}}^{(j)}(Z).
    $
    Using the constraint list from \Cref{def:constrained-line-decodable}, namely
    $
        \Sigma_{\overrightarrow{\mathbf x},z}
        :=\left[(\hat w_{\mathbf x_j},B_{\overrightarrow{\mathbf x}}^{(j)}(z))\right]_{j=1}^3,
    $
    \Cref{eq:evaluation-inner-product} gives the exact equality
    $
        \Ccal^{\mathrm{ip}}_{\overrightarrow{\mathbf y},z}
        =\mathsf{cC}_{\Ccal,\Sigma_{\overrightarrow{\mathbf x},z}}.
    $
    Moreover, uniform independent points $\mathbf x_1,\mathbf x_2,\mathbf x_3\gets\Fq^a$ induce uniform independent vectors $\mathbf y_1,\mathbf y_2,\mathbf y_3\gets E$. Use the same sets $A_{\overrightarrow{\mathbf x}}$ and codewords $c_{z,\overrightarrow{\mathbf x}}$ under this bijection. Their constraints, the probability that $z\in A_{\overrightarrow{\mathbf x}}$, and the equalities $c_{z,\overrightarrow{\mathbf x}}=v_0+zv_1$ are unchanged. Applying \Cref{lem:improved-deep-line-decodability} with $N=q^a$ and $s=s_{\mathrm{RM}}$ proves the claim.
\end{proof}

To obtain MCA, apply line-decodability to codewords for which the conclusion of \Cref{def:constrained-mca} does not hold. The following lemma compares the coordinates on which $\varphi_l+z\varphi_r$ agrees with $v_0+zv_1$ with those on which $\varphi_l,\varphi_r$ agree with $v_0,v_1$, respectively.
\begin{lemma}[Exact agreement on an affine line]\label{lem:exact-line-agreement}
    Let $u_0,u_1,v_0,v_1\in\Fq^n$, and define
    \[
        S_*:=\{i\in[n]:(u_0[i],u_1[i])=(v_0[i],v_1[i])\}.
    \]
    For all but at most $n$ scalars $z\in\Fq$,
    \[
        \{i\in[n]:u_0[i]+zu_1[i]=v_0[i]+zv_1[i]\}=S_*.
    \]
\end{lemma}
\begin{proof}
    At a coordinate outside $S_*$, the discrepancy
    $(u_0[i]-v_0[i])+Z(u_1[i]-v_1[i])$ is a nonzero affine polynomial. It has at most one root. The union of these root sets over all coordinates contains at most $n$ scalars. At every other scalar, agreement occurs exactly on $S_*$.
\end{proof}

We now adapt \Cref{lem:mutual-corr-agreement-linedec} to the codewords satisfying the constraints in \Cref{lem:line-decodability}.
\begin{lemma}[Constrained mutual correlated agreement from constrained line-decodability]\label{lem:mutual-corr-agreement-constrained-lindec}
    Let $\Ccal\subseteq\Fq^n$ be a linear code, $\delta\in(0,1)$, $\beta\in(0,1]$, and $q>n$.
    If $\Ccal$ is $(\mathbb B,\delta,\beta,n+1,m)$-constrained-line-decodable, then it has $(\mathbb B,\delta,\beta,m)$-constrained mutual correlated agreement.
\end{lemma}
\begin{proof}
    Fix $\varphi_l,\varphi_r$ and call a pair $(\overrightarrow{\mathbf x},z)$ bad if some nearby constrained codeword does not satisfy the conclusion of \Cref{def:constrained-mca}. For every tuple $\overrightarrow{\mathbf x}$, let $A_{\overrightarrow{\mathbf x}}$ be its bad scalars, and choose one such codeword $c_{z,\overrightarrow{\mathbf x}}$ for each $z\in A_{\overrightarrow{\mathbf x}}$.

    Suppose the joint probability of a bad pair is at least $\beta$. Constrained line-decodability gives a tuple $\overrightarrow{\mathbf x}$ and $n+1$ of its selected candidates satisfying $c_{z,\overrightarrow{\mathbf x}}=v_0+zv_1$ for fixed $v_0,v_1\in\Ccal$. By \Cref{lem:exact-line-agreement}, at least one of these scalars has
    \[
        S_z(c_{z,\overrightarrow{\mathbf x}})
        =\{i:(\varphi_l[i],\varphi_r[i])=(v_0[i],v_1[i])\}.
    \]
    Moreover, two distinct selected scalars already force all the full OOD response-line identities, because both sides are affine polynomials in $Z$. Hence this codeword satisfies every conclusion of \Cref{def:constrained-mca}, contrary to its choice. The bad-pair probability is therefore less than $\beta$, which proves the claimed bound. Since $\varphi_l$ and $\varphi_r$ agree with $v_0$ and $v_1$, respectively, on the full set $S_z(c_{z,\overrightarrow{\mathbf x}})$, they also agree on every subset of that set.
\end{proof}

For the folding analysis we also retain the quantitative agreement bound for shorter affine families. It permits a radius loss when fewer than $n+1$ candidates are used and is distinct from the exact-set conversion above.
\begin{lemma}[Line agreement counting {\cite[Lemma~3.3]{goyal2026optimal}}]\label{lem:line-agreement-counting}
    Let $\mathsf{V}$ be an $\F_q$-linear space, and let $u_0,u_1,c_0,c_1 \in \mathsf{V}^n$.
    Fix $\delta \in (0,1)$ and $t>1$.
    If
    $
        \bigl|\{\alpha \in \F_q \big| \Delta(u_0 + \alpha u_1,\; c_0 + \alpha c_1) \le \delta\}\bigr| \;\ge\; t ,
    $
    then for every $\alpha \in \F_q$,
    $
        \Delta(u_0 + \alpha u_1,\; c_0 + \alpha c_1)
        \;\le\;
        \delta\!\left(1 + \frac{1}{t-1}\right),
    $
    and moreover
    $
        \bigl|\{\,i \in [n] \big| (u_{0,i},u_{1,i}) \neq (c_{0,i},c_{1,i})\,\}\bigr|
        \;\le\;
        \delta\!\left(1 + \frac{1}{t-1}\right) n .
    $
\end{lemma}

\begin{theorem}[MCA for constrained linear codes]\label{thm:cag-mca}
    Let $\Ccal\subseteq\Fq^n$ be a linear code with $n\geq2$ and $q>n$, of dimension $k=2^a$ and relative distance $\Delta_{\Ccal}$.
    Fix
    \[
        0<\delta<1-\sqrt{1-\Delta_{\Ccal}},
    \]
    and let $L=\mathsf{poly}(n)$ be a uniform list-size bound such that $\Ccal$ is $(\delta,L)$-list-decodable.
    Let $\mathbb B$ be a family of affine response functions as in \Cref{lem:line-decodability}, and set
    \[
        N:=q^a,\qquad s:=q^a-(q-1)^a+1.
    \]
    Then, for every $\beta\in(0,1]$ satisfying
    \[
        \beta>L\frac{s-1}{N}+\frac nq,
    \]
    the code $\Ccal$ has $(\mathbb B,\delta,\beta,3)$-constrained mutual correlated agreement.
    In particular, the probability that the conclusion of \Cref{def:constrained-mca} fails for some nearby constrained codeword is at most
    \[
        L\frac{s-1}{N}+\frac nq
        \leq\frac{La+n}{q}.
    \]
    There is no loss in the agreement radius. This is an OOD-assisted guarantee for constrained candidates, not an assertion of unconstrained MCA for arbitrary linear codes.
\end{theorem}

\begin{proof}
    Apply \Cref{lem:line-decodability} with $\tau=n+1$, which is admissible since $n\geq2$ and $q>n$. Then $\Ccal$ is
    \[
        (\mathbb B,\delta,\beta,n+1,3)
    \]
    constrained-line-decodable. \Cref{lem:mutual-corr-agreement-constrained-lindec} now gives $(\mathbb B,\delta,\beta,3)$-constrained MCA.
    Since this holds for every $\beta>L(s-1)/N+n/q$, the bad-candidate probability is at most $L(s-1)/N+n/q$; if this bound is at least $1$, the assertion is trivial. Finally, \Cref{rem:simplerbeta} gives the bound $(La+n)/q$.
\end{proof}

\Cref{thm:cag-mca} gives MCA for three separate OOD constraints. The protocol soundness proof uses the quantitative variant in \Cref{lem:spoiled-mca-inheritance} to lift a folded candidate to the preceding layer, then bounds the error from randomly batching the three constraints with the running sumcheck claim. A coefficient mismatch produces disagreements on at least $\tau-1$ of $\tau$ distinct challenges, since two distinct affine functions agree at most once. Thus a folded radius $r$ gives a preceding-layer radius of at most $\tau r/(\tau-1)$.

\section{Multilinear Polynomial Commitment From ListFold}\label{sec:polycom}

ListFold combines Basefold's folding operation~\cite{zeilberger2024basefold} with sumcheck.
Following WHIR, we express the evaluation claim $\widehat f(\mathbf x)=y$ as the weight constraint of~\Cref{def:constrained-linear} with
$\widehat w_M(X_0,\bm X)=X_0\Eq_{\mathbf x}(\bm X)$ and target $\sigma_M=y$.
Before each fold, the verifier samples three out-of-domain (OOD) points.
At each point the prover supplies the entire affine response in the variable about to be folded.
Before batching, these responses constrain which nearby codewords can explain the next oracle, as in~\Cref{thm:cag-mca}.

\subsection{ListFold IOPP}

\paragraph{Foldable codes.}
We first describe the protocol with one fold per oracle message.
Let $\Ccal_0$ have a public full-row-rank generator $G_0\in\F^{k_0\times n_0}$, where $k_0$ is a power of two.
Write $\mathcal P_i=\{0,\ldots,n_i-1\}$ for the ordered coordinates of layer $i$.
To build $\Ccal_i$ from $\Ccal_{i-1}$, give each $j\in\mathcal P_{i-1}$ two public field elements $t_0[j]\ne t_1[j]$.
Let $D_b$ be the diagonal matrix with $j$-th entry $t_b[j]$. The generator matrices satisfy
\[
  G_i=
    \begin{pmatrix}
      G_{i-1} & G_{i-1}\\
      G_{i-1}D_0 & G_{i-1}D_1
    \end{pmatrix}.
\]
Thus $n_i=2n_{i-1}$ and $k_i=2k_{i-1}$.
In the message basis, the two blocks $(\mathbf u,\mathbf v)$ are the coefficient vectors of the multilinear polynomials in
$\widehat f_i(\bm X,Z)=\widehat u(\bm X)+Z\widehat v(\bm X)$.

\paragraph{Fold operator.}
Given any word $\varphi_i\in\F^{n_i}$ and challenge $z\in\F$, define
\[
  \mathrm{Fold}(\varphi_i,z)[j]
   :=\mathrm{Interp}\bigl((t_0[j],\varphi_i[j]),
            (t_1[j],\varphi_i[n_{i-1}+j]);\,z\bigr)
  \qquad(j\in\mathcal P_{i-1}),
\]
where $\mathrm{Interp}$ evaluates the unique affine interpolant at $z$.
For an encoding of $(\mathbf u,\mathbf v)$, the two oracle entries are evaluations of the same affine polynomial
$(\mathbf uG_{i-1})[j]+Z(\mathbf vG_{i-1})[j]$ at the two branch labels.
The folded word is therefore $(\mathbf u+z\mathbf v)G_{i-1}$, the encoding of $\widehat f_i(\bm X,z)$.
For a sequence of challenges, $\mathrm{Fold}$ applies these folds in the order the challenges are sent.

\paragraph{ListFold IOPP protocol.}
Let $\varphi_M : \mathcal{P}_M \to \F$ be the top-layer oracle, which the prover claims is close to the constrained foldable code $\mathsf{cC}_{\Ccal_M,\widehat w_M,\sigma_M}$.
In \Cref{alg:listfold-single-fold-pcs} the prover sends an oracle after each of the $M=\log_2(n_M/n_0)$ folds.

The reduction carries a sumcheck-style evaluation claim alongside the oracle.
Write $m_i:=\log_2 k_i$.
At layer $i$, the honest message polynomial satisfies
\[
  \sum_{\mathbf b\in\{0,1\}^{m_i}}
  \widehat w_i\bigl(\widehat f_i(\mathbf b),\mathbf b\bigr)
  =\sigma_i.
\]
The verifier first samples three independent points $\mathbf x_i^{(a)}\gets\F^{m_i-1}$.
The prover replies with three affine polynomials $B_i^{(a)}(Z)$ and the degree-at-most-two sumcheck polynomial $h_i(Z)$.
An honest prover sets $B_i^{(a)}(Z)=\widehat f_i(\mathbf x_i^{(a)},Z)$ and obtains $h_i$ by summing over the first $m_i-1$ variables.
In the sumcheck round, the verifier checks $h_i(0)+h_i(1)=\sigma_i$.
The fold challenge $z_i$ then fixes the last variable, giving the reduced sumcheck claim with target $h_i(z_i)$ and the three evaluation claims $\widehat f_{i-1}(\mathbf x_i^{(a)})=B_i^{(a)}(z_i)$.
Independent coefficients $\gamma_i^{\mathsf{OOD},(a)}$ batch these claims into the next weight and target $(\widehat w_{i-1},\sigma_{i-1})$.
The soundness proof applies \Cref{lem:spoiled-mca-inheritance} to the three separate responses before batching, then bounds the probability that the random aggregate accepts a candidate violating one of the claims.

After receiving $z_i$, the prover sends $\varphi_{i-1}$, which should equal $\mathrm{Fold}(\varphi_i,z_i)$ (\hyperref[step:listfold-single-oracle]{\textsf{Evaluate} step~\ref*{step:listfold-single-oracle}}).
The algebraic messages alone do not establish this equality, so the verifier also checks the oracle values locally.
In \hyperref[step:listfold-single-queries]{\textsf{Verify} step~\ref*{step:listfold-single-queries}}, once all oracle messages and algebraic messages and challenges are fixed, it samples $t$ independent top-layer indices and follows each index down through every layer by reduction modulo the next oracle length.
At a lower-layer position $j$, it queries $\varphi_i[j]$, $\varphi_i[n_{i-1}+j]$, and $\varphi_{i-1}[j]$, and checks that interpolating the first two values at $z_i$ gives the third.
Finally, the verifier checks the entire small base oracle for membership in $\Ccal_0$ and for satisfaction of $(\widehat w_0,\sigma_0)$ (\hyperref[step:listfold-single-base]{\textsf{Verify} step~\ref*{step:listfold-single-base}}).

In the polynomial commitment scheme, the prover commits to each oracle by sending its Merkle root.
Each queried value is accompanied by an authentication path under the corresponding root.

\algcaption{\textsf{ListFold polynomial commitment with an oracle after every fold}}{alg:listfold-single-fold-pcs}
\begingroup
\footnotesize
\setlength{\abovedisplayskip}{3pt}
\setlength{\belowdisplayskip}{3pt}
\begin{description}[leftmargin=0pt,labelindent=0pt,itemsep=2pt,topsep=2pt]
  \item[\textsf{Commit}$(\mathbf f)$:]
        Send $\varphi_M\gets\operatorname{Enc}_{\Ccal_M}(\mathbf f)$.

  \item[\textsf{Evaluate}$(\varphi_M,\mathbf x,y)$:]
        Set $\widehat w_M(X_0,\bm X)=X_0\Eq_{\mathbf x}(\bm X)$ and $\sigma_M=y$.
        For $i=M,\ldots,1$, perform:
        \begin{enumerate}[label=(\roman*),ref=(\roman*),leftmargin=*,itemsep=1pt,topsep=1pt]
          \item\label{step:listfold-single-polynomials} The verifier samples
                $(\mathbf x_i^{(a)})_{a=1}^3\gets(\F^{m_i-1})^3$.
                The prover sends three polynomials $B_i^{(a)}(Z)$
                of degree at most $1$ and a polynomial $h_i(X)$
                of degree at most $2$. The honest prover sets
                \[
                  B_i^{(a)}(Z)=\widehat f_i(\mathbf x_i^{(a)},Z),
                  \qquad
                  h_i(X)=\sum_{\mathbf b\in\{0,1\}^{m_i-1}}
                  \widehat w_i\bigl(\widehat f_i(\mathbf b,X),\mathbf b,X\bigr).
                \]
          \item\label{step:listfold-single-batch} The verifier sends $z_i\gets\F$ and
                $(\gamma_i^{\mathsf{OOD},(a)})_{a=1}^3\gets\F^3$.
                Both parties set
                \begin{align*}
                  \widehat w_{i-1}(X_0,\bm X)
                  &=\widehat w_i(X_0,\bm X,z_i)
                    +X_0\sum_{a=1}^3
                    \gamma_i^{\mathsf{OOD},(a)}\Eq_{\mathbf x_i^{(a)}}(\bm X),\\
                  \sigma_{i-1}
                  &=h_i(z_i)+\sum_{a=1}^3
                    \gamma_i^{\mathsf{OOD},(a)}B_i^{(a)}(z_i),
                \end{align*}
                where $\bm X$ denotes the remaining $m_i-1$ variables.
          \item\label{step:listfold-single-oracle} The prover sends the next oracle $\varphi_{i-1}$.
                The honest prover sets
                \[
                  \varphi_{i-1}=\mathrm{Fold}(\varphi_i,z_i),
                  \qquad
                  \widehat f_{i-1}(\bm X)=\widehat f_i(\bm X,z_i).
                \]
        \end{enumerate}

  \item[\textsf{Verify}$(\varphi_M,\ldots,\varphi_0,\mathbf x,y)$:]
        Reject if any $B_i^{(a)}$ has degree greater than $1$ or any
        $h_i$ has degree greater than $2$.
        Recompute the constraints and targets using the updates above, and reject unless all the following checks pass:
        \begin{enumerate}[label=(\roman*),ref=(\roman*),leftmargin=*,itemsep=1pt,topsep=1pt]
          \item\label{step:listfold-single-sumcheck} For every layer $i$, $h_i(0)+h_i(1)=\sigma_i$.
          \item\label{step:listfold-single-queries} \textbf{Chained consistency queries.}
                After all oracle messages and algebraic messages and challenges have been fixed, sample
                $\mu_1,\ldots,\mu_t$ independently and uniformly from
                $\{0,\ldots,n_M-1\}$, with replacement.

                For each $j=1,\ldots,t$, set $x_{M,j}:=\mu_j$.
                For $i=M,\ldots,1$, perform:
                \begin{enumerate}[label=(\alph*),leftmargin=*]
                  \item Set $x_{i-1,j}:=x_{i,j}\bmod n_{i-1}$.
                  \item Query $\varphi_i[x_{i-1,j}]$,
                        $\varphi_i[n_{i-1}+x_{i-1,j}]$, and
                        $\varphi_{i-1}[x_{i-1,j}]$.
                  \item Using the public branch labels from the fold operator, compute
                        \[
                          \widetilde y_{i-1,j}
                          :=\mathrm{Interp}\bigl(
                          (t_0[x_{i-1,j}],\varphi_i[x_{i-1,j}]),
                          (t_1[x_{i-1,j}],\varphi_i[n_{i-1}+x_{i-1,j}]);\ z_i
                          \bigr).
                        \]
                        Reject unless
                        $\widetilde y_{i-1,j}=\varphi_{i-1}[x_{i-1,j}]$.
                \end{enumerate}
          \item\label{step:listfold-single-base} Check that $\varphi_0$ is a codeword of $\Ccal_0$ satisfying
                $(\widehat w_0,\sigma_0)$; if so, accept.
        \end{enumerate}
\end{description}
\endgroup

\Cref{alg:listfold-pcs} groups $s_i$ folds between two oracle messages, so $n_i=2^{s_i}n_{i-1}$ and $k_i=2^{s_i}k_{i-1}$.
Each fold still has its own OOD samples, response lines, sumcheck polynomial and fold challenge.
For each consistency check the verifier opens the $2^{s_i}$ upper-layer entries that fold to the queried lower-layer position.
Taking $s_i=1$ throughout gives \Cref{alg:listfold-single-fold-pcs}.

\paragraph{Fiat--Shamir transform.}
\textsf{Commit} consists of the top-layer Merkle root.
The implementation applies Fiat--Shamir to the public-coin evaluation protocol.
It derives each verifier message from the transcript available at that point, including the three response lines and the sumcheck polynomial before deriving the fold challenge.
The soundness and extraction theorems below concern evaluation with fresh verifier randomness.

\subsection{Soundness}
We bound the acceptance probability of the interactive verifier when the initial oracle is far from the constrained code.
For each $i\in\{M,\ldots,1\}$, set
$\varphi_{i,0}:=\varphi_i$ and $\Ccal_{i,0}:=\Ccal_i$.
For $\ell=1,\ldots,s_i$, define the virtual intermediate oracle
$
  \varphi_{i,\ell}
  :=\operatorname{Fold}(\varphi_{i,\ell-1},z_{i,\ell}),
$
and let $\Ccal_{i,\ell}$ be the corresponding intermediate foldable code of length $n_{i,\ell}=n_i/2^\ell$.
Thus $\Ccal_{i,s_i}=\Ccal_{i-1}$.
The virtual oracle $\varphi_{i,s_i}$ is compared with the separately provided oracle $\varphi_{i-1}$ by the consistency queries.
At the base level, set $\varphi_{0,0}:=\varphi_0$ and $\Ccal_{0,0}:=\Ccal_0$.
Let
$\mathbf z_{i,\ell}:=(z_{i,\ell},\ldots,z_{i,1})$,
with $\mathbf z_{i,0}:=\emptyset$, and let $\bm X$ denote the remaining $m_i-\ell$ variables.

\begin{theorem}[Soundness]\label{thm:roundbyround}
  Consider the ListFold IOPP protocol above with chained consistency
  queries and layers
  \[
    (\mathbb{F},M,(k_i,\mathcal P_i)_{0\le i\le M},
    (s_i)_{1\le i\le M},t,
    \widehat w_M,\sigma_M),
  \]
  where $\widehat w_M$ is multilinear, and let
  $\mathsf{cC}^{(M)}=\mathsf{cC}_{\Ccal_M,\widehat w_M,\sigma_M}$.
  Fix proximity parameters $\delta_{0,0}$ and
  $\delta_{i,\ell}$ for $1\le i\le M$ and $0\le\ell\le s_i$, and assume
  $\delta_{i,\ell} < 1-\sqrt{1-\Delta_{\Ccal_{i,\ell}}}$
  for every such pair $(i,\ell)$.
  Moreover, for every $i$ and $\ell\in[s_i]$, assume
  $
    \delta_{i,\ell}
    \left(1+\frac{1}{\tau_{i,\ell}-1}\right)
    \leq
    \delta_{i,\ell-1}.
  $
  Set $\delta_M:=\delta_{M,0}$ and assume
  $
    \delta_{i,0}=\delta_{i+1,s_{i+1}}
  $
  for $0\le i<M$.
  For every initial oracle $\varphi_M$ that is not $\delta_M$-close to
  $\mathsf{cC}^{(M)}$, the probability that the ListFold IOPP verifier
  accepts is at most
  $$
    \sum_{i=1}^{M}\sum_{\ell=1}^{s_i}
    \left(
    \epsilon_{\mathrm{od}}(i,\ell)
    \;+\;
    \beta(i,\ell)
    \;+\;
    \frac{2 L_{i,\ell}}{|\F|}
    \;+\;
    \frac{2}{|\F|}
    \right)
    \;+\;
    (1-\delta_{0,0})^t,
  $$
  where
  $
    \epsilon_{\mathrm{od}}(i,\ell)
    :=
    \frac{L_{i,\ell-1}^{2}}{2}\cdot
    \left(
    \frac{m_i-\ell}{|\F|}
    \right)^3
  $,
  $
    \beta(i,\ell)
    :=
    \frac{L_{i,\ell}(m_i-\ell)+\tau_{i,\ell}-1}{|\F|}
  $,
  with
  $
    L_{i,\ell}
    =
    \max_{\varphi\in\F^{n_{i,\ell}}}
    |\operatorname{List}(\Ccal_{i,\ell},\varphi,\delta_{i,\ell})|
  $,
  and integers $3\le\tau_{i,\ell}\le|\F|$.
\end{theorem}
\begin{proof}
  If disagreements between the announced oracles and their computed folds spoil more than a $\delta_{0,0}$ fraction of top-layer indices, all $t$ independent query chains miss them with probability at most $(1-\delta_{0,0})^t$.
  The proof is deferred to \Cref{proof:roundbyround}.
\end{proof}

\subsection{Knowledge soundness}\label{subsec:knowledge-soundness}
Several codewords can lie within distance $\delta_M$ of the committed word.
To reconstruct a polynomial from accepting continuations, the extractor must follow the same candidate in each continuation.
Let $\xi$ be the public evaluation transcript through the first three OOD response lines and the first sumcheck polynomial, immediately before the verifier draws $z_{M,1}$.
The extractor fixes $\xi$ and rewinds the prover from that point.

\begin{theorem}[Knowledge soundness]\label{thm:knowledge-soundness}
  Let $q:=|\F|$ and $\nu:=\sum_i s_i$, and let the proximity parameters satisfy \Cref{thm:roundbyround}. Suppose that the error bound in that theorem and $\nu/q$ are negligible, that $n_M$ is polynomial in the security parameter, and that valid base-code messages can be recovered efficiently. Model the Merkle hash as an $h$-bit random oracle with $h\ge\lambda$, and grant the extractor the hash-query access specified in \Cref{def:pcs}.

  ListFold is complete and satisfies the commitment-binding property of \Cref{def:pcs}. Its interactive evaluation protocol is knowledge-sound for $R_{\mathsf{Eval},\mathsf{pp}}^\xi$. There is an expected polynomial-time extractor that returns $\bot$ or a witness $(\widehat f,\psi_M,\boldsymbol\pi_M)$ such that $\boldsymbol\pi_M$ authenticates every available position of $\psi_M$ under $\mathbf{cm}$ and
  \[
    \begin{aligned}
      \widehat f(\mathbf x)&=y,\\
      \Delta_\bot\bigl(\psi_M,
          \operatorname{Enc}_{\Ccal_M}(\widehat f)\bigr)&\le\delta_M,\\
      \widehat f(\mathbf x_{M,1}^{(a)},Z)
         &\equiv B_{M,1}^{(a)}(Z)\quad(a=1,2,3).
    \end{aligned}
  \]
  Averaged over the prefix distribution in \Cref{def:pcs}, the extractor's valid-witness probability differs from the prover's acceptance probability by a negligible amount.
\end{theorem}
\begin{proof}
  The proof is given in \Cref{proof:knowledge-soundness}.
\end{proof}

\paragraph{Why the prefix identifies a candidate.}
Fix the top word before the first OOD challenge and write $d=\log_2 k_M$ and $L_M=L_{M,0}$.
For two distinct polynomial messages in its decoding list, at least one coefficient of their difference as an affine polynomial in $Z$ is a nonzero polynomial of degree at most $d-1$ in the remaining variables.
The two messages therefore give the same line at a uniform OOD point with probability at most $(d-1)/q$.
Independence across three points and a union bound over pairs give a collision probability of at most
\begin{equation}\label{eq:listfold-eval-ood-error}
  \epsilon_{\mathsf{OOD},M}
  :=\binom{L_M}{2}\left(\frac{d-1}{q}\right)^3.
\end{equation}
Outside this event, the response lines match at most one list member, even though the prover chooses them after seeing the points.
Witness inheritance then identifies the checked base messages in accepting continuations as folds of that candidate, except with the error bounded in \Cref{proof:roundbyround}.
With sufficiently many linearly independent coefficient rows from these folds, the extractor recovers the top message by linear algebra~\cite[Lemma~9]{zeilberger2024basefold}.
Different evaluation prefixes of a malformed commitment may select different nearby polynomials.
Commitment binding in \Cref{def:pcs} follows from injectivity of the encoding and collision resistance of the Merkle tree.

\paragraph{Merkle authentication.}
With the hash-query access of \Cref{def:pcs}, the extractor traverses recorded preimages as soon as each root is supplied, before the next verifier challenge.
It recovers a partial word $\psi_i$ with a path for each available leaf. A missing preimage makes the leaves below it unavailable.
Thus $\psi_M$ is fixed before the first OOD points are drawn. The algebraic analysis fills unavailable positions with zero, whereas the witness distance $\Delta_\bot$ counts each such position as a disagreement.
Outside a hash collision or a later hash output matching a previously exposed digest with no recorded preimage, every valid opening in the experiment agrees with a recovered leaf.
For $Q_{\mathsf{MT}}$ hash queries and $R$ root-digest exposures, counting preprocessing, rewinds and witness checks, the probability of an exceptional hash event is bounded by
\[
  \epsilon_{\mathsf{MT}}
    =O\!\left((Q_{\mathsf{MT}}+R)^2/2^h\right).
\]
For an expected polynomial number of queries and exposures, apply this bound up to $2^{h/3}$ and use Markov's inequality for the probability of exceeding that threshold.
Both terms are negligible. Indexing the query records by hash inputs and outputs in tries keeps each lookup polynomial in the record bit lengths.
The spoiled-set argument in \Cref{proof:roundbyround} gives the stated $\Delta_\bot$ bound. Every polynomial satisfying that bound is also in the decoding list of the zero completion, so \eqref{eq:listfold-eval-ood-error} applies.

\subsection{Complexity analysis}
We analyze the complexity measures of \textsf{ListFold IOPP}.
Let $M$ be the number of folding layers, with oracles
$\varphi_M,\ldots,\varphi_0$ of lengths $n_M,\ldots,n_0$,
and let $\nu:=\sum_{i=1}^M s_i$.
Each folding step sends one degree-$2$ sumcheck polynomial and three
degree-$1$ OOD response polynomials, so the prover's algebraic transcript
contains $O(\nu)$ field elements.
The verifier uses the same $t$ chained seeds at every layer; a layer-$i$
fiber contains $2^{s_i}$ field symbols.
The query responses, including the exact base-code check, contain
$O(t\sum_{i=1}^M2^{s_i}+n_0)$ field elements, ignoring Merkle
authentication costs.

If $s_i$, $t$, and $n_0$ are constants, the number of layers is
$M=O(\log n_M)$.
The protocol then has $O(\log n_M)$ rounds, algebraic transcript length,
and oracle query complexity.
Checking the sumcheck equations and folding consistency uses
$O(\log n_M)$ field operations, in addition to the cost of evaluating
the aggregate weights and checking the base code.
Since oracle lengths decrease geometrically, folding and sumcheck take $O(n_M)$ prover time after commitment. Encoding and committing to the top oracle takes $O(n_M\log n_M)$ time. With individual Merkle paths, the $O(\log n_M)$ openings contribute up to $O(\log^2 n_M)$ digests and hash evaluations.

\section{Experiments}\label{sec:experiments}
We benchmark Basefold~\cite{zeilberger2024basefold,habock2024basefold}, the same folding construction with Khatam's parameters~\cite{zeilberger2026khatam}, and ListFold. Our Khatam implementation samples one OOD point per intermediate oracle. ListFold samples three points per binary fold. All three use the same foldable code over $\F_{p^4}$ for a 48-bit prime $p$, and group $s\in\{1,4\}$ folds per oracle, with the remaining folds in the last layer.

\paragraph{Choice of query count.}
For each row of \Cref{tab:parameters}, we estimate the code's relative distance $\Delta$ using a nominal field size of $2^{192}$~\cite{arxiv:CCCFGS26,vfhe}. For Basefold and Khatam, we take the smallest number of queries $t$ for which the respective soundness estimate is at most $2^{-128}$~\cite{zeilberger2024basefold,zeilberger2026khatam}. For ListFold, we use the Johnson-radius estimate $r=1-\sqrt{1-\Delta}$ and take the smallest $t$ for which the query error $(1-r)^t$ is at most $2^{-128}$.

\begin{table}[htbp]
  \centering
  \caption{Benchmark query counts for $k_0=2^7$ and $m$ variables. The two measured fold schedules give the same counts.}
  \label{tab:parameters}
  \begin{tabular}{@{\hskip 2.5pt}l@{\hskip 5pt}l@{\hskip 5pt}c@{\hskip 5pt} @{\hskip 5pt}c@{\hskip 5pt}c@{\hskip 5pt}c@{\hskip 5pt}c@{\hskip 2.5pt}}
    \toprule
    \multirow{2}{*}{Scheme} & \multirow{2}{*}{Proximity bound} & \multirow{2}{*}{$1/\rho$} & \multicolumn{4}{c}{Number of consistency queries} \\
    \cmidrule(l){4-7}
    & & & $m=12$ & $m=16$ & $m=20$ & $m=22$ \\
    \midrule
    \multirow{2}{*}{Basefold~\cite{zeilberger2024basefold}}
      & \multirow{2}{*}{Unique decoding~\cite{zeilberger2024basefold,habock2024basefold}}
      & 16 & 243 & 247 & 252 & 255 \\
      & &  4 & 320 & 330 & 340 & 345 \\
    \midrule
    \multirow{2}{*}{Khatam~\cite{zeilberger2026khatam}}
      & \multirow{2}{*}{Relaxed MCA~\cite{zeilberger2026khatam}}
      & 16 & 106 & 113 & 120 & 124 \\
      & &  4 & 206 & 216 & 228 & 234 \\
    \midrule
    \multirow{2}{*}{\textbf{ListFold}}
      & \multirow{2}{*}{Johnson query estimate}
      & 16 &  71 &  76 &  80 &  83 \\
      & &  4 & 137 & 144 & 152 & 156 \\
    \bottomrule
  \end{tabular}
\end{table}

\begin{figure}[htbp]
    \centering

    \begin{subfigure}[b]{0.48\textwidth}
        \centering
        \includegraphics[width=\textwidth]{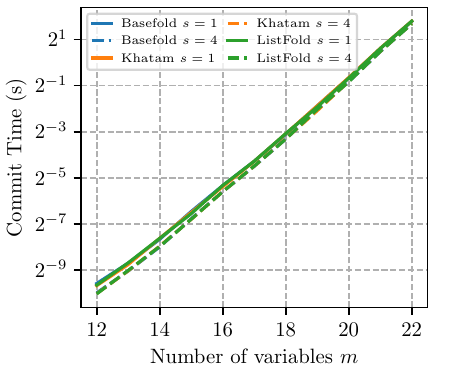}
    \end{subfigure}
    \hfill
    \begin{subfigure}[b]{0.48\textwidth}
        \centering
        \includegraphics[width=\textwidth]{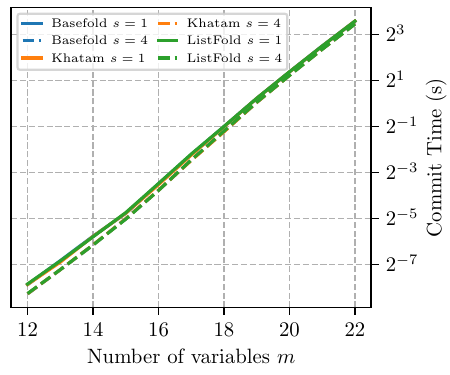}
    \end{subfigure}
    \hfill
    \begin{subfigure}[b]{0.48\textwidth}
        \centering
        \includegraphics[width=\textwidth]{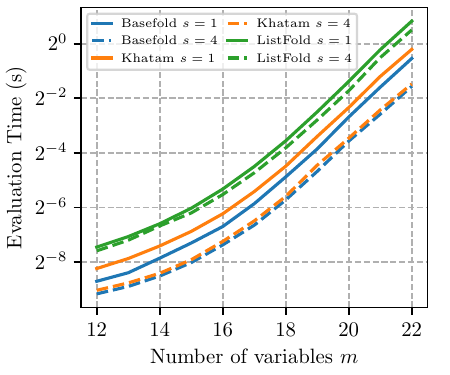}
    \end{subfigure}
    \hfill
    \begin{subfigure}[b]{0.48\textwidth}
        \centering
        \includegraphics[width=\textwidth]{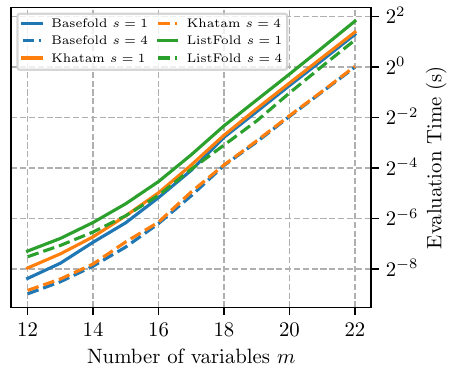}
    \end{subfigure}
    \caption{Commit and evaluation time with $\rho = 1/4$ (left) and $\rho = 1/16$ (right).}
    \label{fig:commit-eval}
\end{figure}

\begin{figure}[htbp]
    \centering

    \begin{subfigure}[b]{0.48\textwidth}
        \centering
        \includegraphics[width=\textwidth]{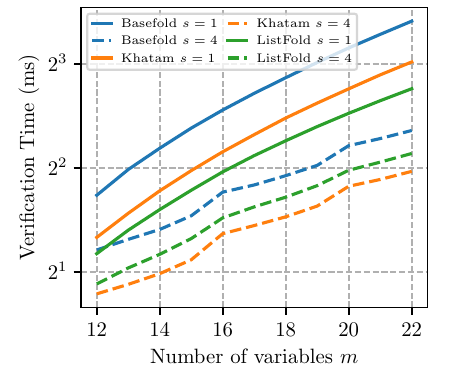}
    \end{subfigure}
    \hfill
    \begin{subfigure}[b]{0.48\textwidth}
        \centering
        \includegraphics[width=\textwidth]{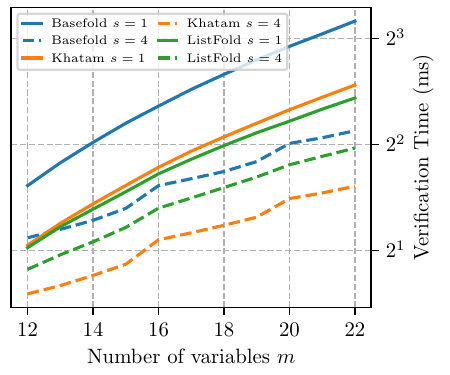}
    \end{subfigure}
    \hfill
    \begin{subfigure}[b]{0.48\textwidth}
        \centering
        \includegraphics[width=\textwidth]{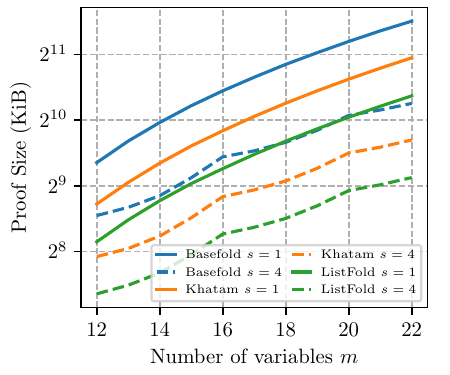}
    \end{subfigure}
    \hfill
    \begin{subfigure}[b]{0.48\textwidth}
        \centering
        \includegraphics[width=\textwidth]{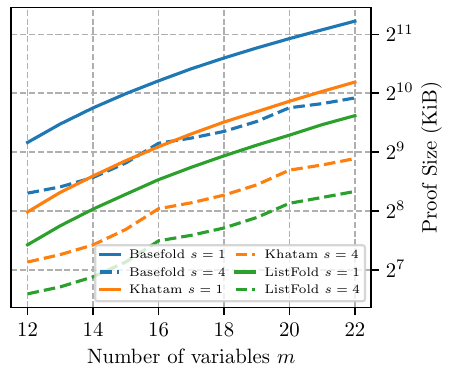}
    \end{subfigure}
    \caption{Verification time and proof size with $\rho = 1/4$ (left) and $\rho = 1/16$ (right).}
    \label{fig:verify}
\end{figure}

These timings compare single-threaded implementations on the same machine. We implemented all protocols in Python using the \texttt{vfhe} library~\cite{vfhe} (version 0.0.4), and run all our experiments single-threaded on an \texttt{r8i.metal-96xl} instance on AWS (Intel(R) Xeon(R) 6975P-C at up to 3.9GHz). We measure commit, evaluation, and verification time, as well as proof sizes. Commit and evaluation times (\Cref{fig:commit-eval}) are the average of at least 10 executions, while verification time (\Cref{fig:verify}) is the median of 1000 executions. Commit time is, as expected, the same for all schemes, as they share the same code and commitment; grouping $s = 4$ folding rounds reduces it slightly (by about 8\% for $m = 22$). Evaluation time is similar for relatively small inputs. However, Khatam and ListFold add an overhead linear in the input size over this procedure by computing the out-of-domain sampling. This overhead is relatively small for $1/\rho = 16$, but takes a larger part of the execution time when codewords are smaller (compared to the input) with $1/\rho = 4$. At $m=22$, grouping folding rounds reduces the evaluation time of Basefold and Khatam by 2.0 to 2.6 times, but ListFold's only by 1.3 to 1.7 times, as its out-of-domain sampling happens at every folding round. This translates into a performance advantage of up to 4.2 times for Basefold over ListFold on input size $m = 22$.

Verification time and proof size (\Cref{fig:verify}), on the other hand, clearly show the advantage of our construction, with ListFold providing 3.0 and 1.5 times smaller proofs than Basefold and Khatam, respectively, for $(m, \rho, s) = (22, 1/16, 4)$. At $m=22$, grouping $s = 4$ folding rounds reduces proof sizes by 2.4 to 2.5 times for all schemes. For the same $m$ and $\rho$, ListFold's verification is also faster than Basefold's by factors of $1.65$ and $1.12$ for $s = 1$ and $s = 4$, respectively, while Khatam, with fewer out-of-domain samples, is the fastest for $s = 4$.

\clearpage
\section*{Acknowledgements}
This work is partially funded by the grants PID2022-142290OB-I00, JDC2024-055789-I, and CEX2024-001471-M, funded by MCIN/AEI/10.13039/501100011033/FEDER, UE and ESF+, and it is part of the PICOCRYPT project that has received funding from the European Research Council (ERC) under the European Union's Horizon 2020 research and innovation programme (Grant agreement No.~101001283), and of the VERIFHE project funded by the European Union (GA: 101287502).
Views and opinions expressed are however those of the author(s) only and do not necessarily reflect those of the European Union or the European Research Council.
Neither the European Union nor the granting authority can be held responsible for them.

\appendix
\renewcommand{\theHsection}{\Alph{section}}

\section{Additional definitions and protocol background}\label{app:notions}

\subsection{Reed-Solomon Codes}
Given distinct evaluation points $\mathcal{P} = \{\alpha_1,\ldots,\alpha_n\} \subseteq \Fq$
and a degree parameter $k < n$, the \emph{Reed-Solomon code}
of dimension $k$ is defined as
\[
\RS[n,k,\mathcal{P}] = \{(f(\alpha_1),\ldots,f(\alpha_n)) \big| f \in \Fq[x],\, \deg f < k\}.
\]
Such codes have minimum distance $d = n-k+1$ and rate $R = k/n$. They are maximum distance separable (MDS).

\subsection{IOP and Polynomial Commitment Scheme}
\begin{definition}[Interactive Oracle Proof (IOP)]\label{def:iop}
    Consider a family of relations and protocols indexed by a security parameter $\lambda$ and a public size bound $S$ on the bit lengths of the statement, witness, and total prover messages. These parameters are available to all algorithms; we suppress them in the protocol notation. Let $R=R_{\lambda,S}\subseteq \mathcal{X}\times\mathcal{W}$ and let
    $\mathsf{Lang}(R) := \{\mathbf{x} \in \mathcal{X} : \exists \mathbf{w} \in \mathcal{W},\ (\mathbf{x},\mathbf{w})\in R\}$.
    A public-coin $k$-round IOP for $R$ is a protocol between a prover $\mathsf{Prv}$ and a verifier $\mathsf{Vrf}$ in which the prover sends oracle messages
    $\varphi_0,\varphi_1,\ldots,\varphi_k$, and $\mathsf{Vrf}$ uses random challenges
    $z_1,\ldots,z_k$ and queries selected locations of these oracle messages.
    The verifier outputs a bit in $\{0,1\}$.

    The guarantees hold for every prover auxiliary input. Write $\langle\mathcal A,\mathsf{Vrf}\rangle(\mathbf{x})$ for the verifier's output in this interaction.

    The protocol satisfies:
    \begin{itemize}
        \item \textbf{Completeness:} for every $(\mathbf{x},\mathbf{w})\in R$, if $\mathsf{Prv}$ is honest on witness $\mathbf{w}$, then
              \[
                  \Pr\!\left[
                      \mathsf{Vrf}^{\,\varphi_0,\ldots,\varphi_k}(\mathbf{x},z_1,\ldots,z_k)=1
                      \right] = 1.
              \]
        \item \textbf{Soundness:} the protocol has soundness error $\epsilon_{\mathrm s}(\lambda,S)$ if, for every $\mathbf{x}\notin \mathsf{Lang}(R)$ and every possibly unbounded prover strategy $\mathcal A$,
              \[
                  \Pr[\langle\mathcal A,\mathsf{Vrf}\rangle(\mathbf{x})=1]
                  \le \epsilon_{\mathrm s}(\lambda,S).
              \]
        \item \textbf{Knowledge soundness:} the protocol has knowledge error $\epsilon_{\mathrm{KS}}(\lambda,S)$ if there exists an expected polynomial-time oracle extractor $\mathsf{Ext}$ such that, for every $\mathbf{x}$ and every possibly unbounded prover strategy $\mathcal A$,
              \[
                  \Pr\!\left[
                      (\mathbf{x},\mathbf{w})\in R
                      \;:\;
                      \mathbf{w}\leftarrow \mathsf{Ext}^{\mathcal{A}}(1^\lambda,1^S,\mathbf{x})
                      \right]
                  \ge
                  \Pr[\langle\mathcal A,\mathsf{Vrf}\rangle(\mathbf{x})=1]
                  -\epsilon_{\mathrm{KS}}(\lambda,S).
              \]
              The extractor may return $\bot$, which counts as failure. It has black-box access to the initialized prover: it may obtain its next message, query any submitted oracle string, and save and restore previously reached states through opaque handles. Restoration preserves the prover's auxiliary input, random tape, and tape position; only subsequent verifier messages may change. The prover's private state and tape are not readable. The extractor's own bit operations and oracle accesses have expected cost polynomial in $\lambda+S$, excluding the possibly unbounded computation performed internally by the prover.
    \end{itemize}

    The verifier complexity is measured by its running time and total number of oracle queries.
\end{definition}

\begin{definition}[Polynomial commitment scheme]\label{def:pcs}
For a finite field $\F$, write
\[
 \operatorname{ML}_d(\F)
 :=\{f\in\F[X_1,\ldots,X_d]:\deg_{X_i}(f)\le1
                                      \text{ for every }i\}.
\]
Represent each such polynomial by its $2^d$ coefficients in a fixed ordering of the multilinear monomial basis. The algorithms are defined for every supported parameter choice. Asymptotic security is quantified over admissible parameter families indexed by $\lambda$, with $2^d$, $\lceil\log_2|\F|\rceil$, and the public-parameter description length polynomially bounded in $\lambda$. Field elements have canonical encodings and field arithmetic is polynomial-time in their bit length. For ListFold, also require $n_M$ and the Merkle hash-output length $h$ to be polynomially bounded in $\lambda$, with $h\ge\lambda$. Thus dense coefficients, partial words, and authentication paths have polynomial bit length. PPT and expected polynomial time refer to bit complexity in $\lambda$ and the encoded input lengths; negligible errors are measured in $\lambda$ along these families.

A multilinear polynomial commitment scheme over $\F$ consists of a tuple
of algorithms $(\mathsf{Setup},\mathsf{Commit},\mathsf{Eval})$:
\begin{itemize}
    \item $\mathsf{Setup}(1^\lambda,d)\to \mathsf{pp}$ takes security parameter $\lambda$ and $d\in\NN$ (the number of variables) and outputs public parameters $\mathsf{pp}$.
    \item $\mathsf{Commit}(\mathsf{pp},f)\to \mathbf{cm}$ takes a multilinear polynomial
          $f\in\operatorname{ML}_d(\F)$ and deterministically outputs a commitment $\mathbf{cm}$.
    \item $\mathsf{Eval}(\mathsf{pp},\mathbf{cm},\mathbf{x},y;f)$ is a protocol between a prover $\mathsf{Prv}$ and verifier $\mathsf{Vrf}$ with
          public input a commitment $\mathbf{cm}$, an evaluation point $\mathbf{x}\in \F^d$, and a value $y\in\F$.
          $\mathsf{Prv}$ additionally knows $f\in\operatorname{ML}_d(\F)$ and wants to
          convince $\mathsf{Vrf}$ that $f(\mathbf{x})=y$ and that $f$ is consistent with the authenticated oracle and the actual evaluation prefix in the relation below. The verifier outputs a bit $b$ at the end.
\end{itemize}
For ListFold, $\mathbf{cm}=\mathsf{MT}_{\mathsf{pp}}(\operatorname{Enc}_{\Ccal_M}(f))$ is the original Merkle root; the commitment contains no evaluation messages. Public parameters fix the injective encoding, proximity radius $\delta_M$, and Merkle format. The cryptographic analysis models the existing Merkle hash as an $h$-bit random oracle shared by every algorithm within an experiment.

The scheme satisfies \emph{completeness} if for every supported parameter choice, every
$f\in\operatorname{ML}_d(\F)$, and every $\mathbf{x}\in \F^d$,
\[
\Pr\!\left[
\mathsf{Eval}(\mathsf{pp},\mathbf{cm},\mathbf{x},f(\mathbf{x});f)=1 \;:\;
\begin{array}{l}
\mathsf{pp} \leftarrow \mathsf{Setup}(1^\lambda,d)\\
\mathbf{cm} \leftarrow \mathsf{Commit}(\mathsf{pp},f)
\end{array}
\right] = 1.
\]

The scheme is \emph{binding} if for every admissible parameter family and every PPT adversary $\mathcal{A}$,
\[
\Pr\!\left[
\begin{array}{l}
\mathsf{pp} \leftarrow \mathsf{Setup}(1^\lambda,d)\\
(\mathbf{cm},f_0,f_1) \leftarrow \mathcal{A}(\mathsf{pp})\\
\mathsf{Commit}(\mathsf{pp},f_0)=\mathsf{Commit}(\mathsf{pp},f_1)=\mathbf{cm}\\
{}\wedge\; f_0\neq f_1
\end{array}
\right] \le \mathrm{negl}(\lambda).
\]
Malformed outputs, including $f_0$ or $f_1$ outside $\operatorname{ML}_d(\F)$, do not satisfy the binding event.

For knowledge soundness, let $\xi$ record the actual public prefix of an evaluation immediately before its first folding challenge $z_{M,1}$: it contains the first three OOD points $(\mathbf x_{M,1}^{(a)})_{a=1}^3$, the prover's complete response lines $(B_{M,1}^{(a)})_{a=1}^3$, and its first sumcheck polynomial $h_{M,1}$. These are messages already present in $\mathsf{Eval}$; $\xi$ is an analysis record, with no change to the commitment or protocol messages. We consider the nontrivial case $d\ge1$ with at least one folding step.

A witness is $\mathbf w=(f,\psi_M,\boldsymbol\pi_M)$, where $f\in\operatorname{ML}_d(\F)$ and $\psi_M\in(\F\cup\{\bot\})^{n_M}$ is a partial word. An unavailable coordinate $\bot$ always counts as a disagreement: for $c\in\F^{n_M}$, set
\[
 \Delta_\bot(\psi_M,c)
 :=1-\frac{|\{j:\psi_M[j]=c[j]\}|}{n_M}.
\]
The vector $\boldsymbol\pi_M$ authenticates $\psi_M$ under $\mathbf{cm}$ if it contains a valid Merkle authentication path for every coordinate $j$ with $\psi_M[j]\ne\bot$:
\[
 \mathsf{MT.Verify}(\mathsf{pp},\mathbf{cm},j,
                    \psi_M[j],\pi_M^{(j)})=1.
\]
For the public statement $(\mathbf{cm},\mathbf x,y)$, a prefix is well formed if its OOD points have the prescribed domains, each $B_{M,1}^{(a)}$ has degree at most one, $h_{M,1}$ has degree at most two, and $h_{M,1}(0)+h_{M,1}(1)=y$. For a well-formed prefix $\xi$, define the evaluation relation
\[
 R_{\mathsf{Eval},\mathsf{pp}}^{\xi}
 :=\left\{[(\mathbf{cm},\mathbf x,y);\mathbf w]:
 \begin{array}{l}
   \boldsymbol\pi_M\text{ authenticates }\psi_M
        \text{ under }\mathbf{cm},\\
   \Delta_\bot(\psi_M,\operatorname{Enc}_{\Ccal_M}(f))
        \le\delta_M,\quad f(\mathbf x)=y,\\
   f(\mathbf x_{M,1}^{(a)},Z)\equiv B_{M,1}^{(a)}(Z)
        \quad(a=1,2,3)
 \end{array}\right\}.
\]
For a malformed prefix, the relation is empty. The line equalities are polynomial identities. The authentication and proximity conditions require at least $(1-\delta_M)n_M$ authenticated coordinates agreeing with the encoding of $f$; no preimage is required for an unavailable Merkle leaf. This relation concerns the authenticated oracle together with the actual evaluation prefix. For a malicious commitment it does not require $\mathsf{Commit}(\mathsf{pp},f)=\mathbf{cm}$. The binding condition above concerns two outputs of $\mathsf{Commit}$ and does not assert uniqueness of nearby polynomials across different evaluation sessions.

The scheme satisfies \emph{knowledge soundness} if, for every pair of PPT algorithms $\mathcal A$ and $\mathsf{Prv}^*$, there is an expected polynomial-time extractor $\mathsf{Ext}$ satisfying the following guarantee for every admissible parameter family, every allowed auxiliary input, and every fixed adversarial random tape $r$. Here $r$ fixes the coins of both adversarial algorithms; their auxiliary input and any state passed from $\mathcal A$ to $\mathsf{Prv}^*$ are implicit in the notation. Sample $\mathsf{pp}$, run $\mathcal A(\mathsf{pp},r)$ to obtain $(\mathbf{cm},\mathbf x,y)$, and execute the prescribed evaluation with an honest verifier up to $\xi$, saving its continuation state $\mathsf{st}_\xi$. Write $\mathcal D_r$ for the resulting distribution of
\[
 (\mathsf{pp},\mathbf{cm},\mathbf x,y,\xi,\mathsf{st}_\xi).
\]
If the execution rejects before this prefix exists, use $\xi=\bot$ and a terminal rejecting state, and set $R_{\mathsf{Eval},\mathsf{pp}}^\bot=\varnothing$. The saved state includes the prover state and the verifier state needed to continue the same evaluation. The extractor observes the Merkle-hash queries from the beginning of the adversarial commitment execution, including oracle-dependent preprocessing, evaluation, and rewound executions; auxiliary input of polynomial length in $\lambda$ and independent of the random oracle is allowed. The same sampled public oracle is used throughout.

The extractor has rewindable access to the saved evaluation prover. The prover component of $\mathsf{st}_\xi$ is an opaque reset handle, not readable private memory; restoring it preserves the adversarial tape and its position. The verifier state and the observed hash-query record are available to the extractor. The probabilities
\[
 p_{\mathsf{acc}}:=
 \Pr\!\left[
 \begin{array}{l}
   (\mathsf{pp},\mathbf{cm},\mathbf x,y,\xi,\mathsf{st}_\xi)
      \gets\mathcal D_r\\
   \mathsf{Eval}\langle\mathsf{Prv}^*,\mathsf{Vrf}\rangle_{
                         \mathsf{st}_\xi}=1
 \end{array}\right],
\]
where the saved execution continues with fresh honest verifier coins, and
\[
 p_{\mathsf{ext}}:=
 \Pr\!\left[
 \begin{array}{l}
 (\mathsf{pp},\mathbf{cm},\mathbf x,y,\xi,\mathsf{st}_\xi)
      \gets\mathcal D_r\\
 \mathbf w\gets\mathsf{Ext}(\mathsf{pp},\mathbf{cm},\mathbf x,y,
                            \xi,\mathsf{st}_\xi)\\
 {}[(\mathbf{cm},\mathbf x,y);\mathbf w]
      \in R_{\mathsf{Eval},\mathsf{pp}}^\xi
 \end{array}\right]
\]
satisfy
\[
 |p_{\mathsf{acc}}-p_{\mathsf{ext}}|
      \le\mathrm{negl}(\lambda).
\]
The prefix in the extraction experiment is sampled by the prescribed evaluation, before extraction begins. The extractor returns only $\mathbf w$ or $\bot$; it may neither replace $\xi$ nor restart its generation to choose a different prefix. It may continue and rewind the saved state while retaining this prefix and the same public oracle. Its expected running time is measured over $\mathcal D_r$ and its continuation and extraction coins.
\end{definition}

\subsection{Previous IOPPs}
In IOPP, the goal is to check the oracle $\varphi_d$ sent by the prover is close to a code $C_d$.
We recall the IOPP protocol in Basefold \cite{zeilberger2024basefold}, STIR \cite{arnon2024stir}, and WHIR \cite{arnon2025whir}. 

\paragraph{Basefold}
Let $(G_0,G_1,\dots,G_d)$ be generator matrices satisfying the binary folding recursion in \Cref{sec:polycom}. Write $\mathcal{T}_i^b$ for the corresponding diagonal matrix $D_b$ at the elementary step from $G_{i+1}$ to $G_i$, using one-based coordinate indices below. We recall the IOPP protocol for foldable codes.

\algcaption{\textsf{BasefoldIOPP.commit}}{alg:basefoldiopp-commit}
\pseudocodeblock[space=auto,linenumbering,codesize=\footnotesize]{
  \text{Input: oracle } \varphi_d \in \F^{n_d} \\
  \text{Output: oracles } (\varphi_{d-1},\ldots,\varphi_0) \\
  \pcfor i=d-1,\ldots,0 \pcdo \\
  \mathsf{Vrf}: z_i \leftarrow \F \text{ and send } z_i \text{ to } \mathsf{Prv}\\
  \pcfor j=1,\ldots,n_i \pcdo\\
  g(X) \gets \text{interpolate}\bigl((\Diag(\mathcal{T}_i^0)[j],\varphi_{i+1}[j]),(\Diag(\mathcal{T}_i^1)[j],\varphi_{i+1}[j+n_i])\bigr)\\
  \varphi_i[j] \gets g(z_i)\\
  \pcendfor \\
  \mathsf{Prv}: \text{output oracle } \varphi_i \in \F^{n_i}\\
  \pcendfor
}

\algcaption{\textsf{BasefoldIOPP.query}}{alg:basefoldiopp-query}
\pseudocodeblock[space=auto,linenumbering,codesize=\footnotesize]{
  \text{Input: oracles } (\varphi_d,\ldots,\varphi_0) \\
  \mathsf{Vrf}: \mu \leftarrow [1,n_{d-1}] \\
  \pcfor i=d-1,\ldots,0 \pcdo \\
  \mathsf{Vrf}: \text{query } \varphi_{i+1}[\mu] \text{ and } \varphi_{i+1}[\mu+n_i]\\
  p(X) \gets \text{interpolate}\bigl((\Diag(\mathcal{T}_i^0)[\mu],\varphi_{i+1}[\mu]),(\Diag(\mathcal{T}_i^1)[\mu],\varphi_{i+1}[\mu+n_i])\bigr) \\
  \pcassert p(z_i)=\varphi_i[\mu]\\
  \pcif i>0 \land \mu>n_{i-1} \pcthen \\
  \mu \gets \mu-n_{i-1} \\
  \pcfi \\
  \pcendfor \\
  \pcif \varphi_0 \text{ is a valid codeword for } \mathbf{G}_0 \pcthen\\
  \pcreturn \mathsf{accept} \\
  \pcelse \\
  \pcreturn \mathsf{reject} \\
  \pcfi
}

\paragraph{STIR and WHIR}
STIR\cite{arnon2024stir} is an IOPP for Reed--Solomon codes. For a univariate polynomial $f$, the prover convinces the verifier that $f$ is a low-degree polynomial. STIR employs out-of-domain sampling to improve soundness and shift queries to improve code rate. Out-of-domain sampling requires the verifier to supply an additional evaluation point~$x$, to which the prover responds with a claimed value~$y$, which must satisfy $f(x) = y$ in the honest case. Deep-FRI~\cite{ben2020deep} and STIR~\cite{arnon2024stir} enforce this constraint via quotienting: the prover sends the
polynomial
\[
  g := \frac{f - y}{X - x},
\]
which should have low degree, and the verifier checks this by querying both $f$ and~$g$.
Shift queries, together with the more general right-extension operation introduced by TensorSwitch~\cite{bunz2025tensorswitch}, require the verifier to query the function on an extension of the evaluation domain.

WHIR~\cite{arnon2025whir} is an IOPP for constrained Reed–Solomon codes, combining the rate-improving ideas of STIR~\cite{arnon2024stir} with the sumcheck-based structure of BaseFold~\cite{zeilberger2024basefold}. The constraint is expressed through a sumcheck relation, and WHIR begins by running a sumcheck protocol together with a BaseFold-style IOPP under shared randomness.
WHIR enforces out-of-domain sampling without repeated quotienting: it uses a random linear combination to batch the out-of-domain evaluation claim and the shift-query claim into a single proximity statement, which is then reduced to an IOPP over a smaller constrained Reed--Solomon code.

\paragraph{One Iteration of WHIR.}
\begin{definition}[Constrained Reed--Solomon code]
  Let $\Ccal : =\RS[n,k,\mathcal{P}]$ be a Reed-Solomon Code.
  A constrained Reed-Solomon code $\mathrm{CRS}[n,k,\mathcal{P},\widehat{w},\sigma]$ is defined as $ \mathsf{cC}_{\Ccal,\hat{w},\sigma}$.
\end{definition}
Set $m=\log_2 k$.
Let $f \colon \mathcal{P} \to \F$ be a function that is purported to lie in the constrained
Reed--Solomon code
\[
  f \in \mathrm{CRS}[n,k,\mathcal{P},\widehat w,\sigma] \,.
\]
One iteration of the WHIR protocol reduces proximity testing for $f$ to proximity
testing for a new function $f'$, defined over a smaller domain
$\mathcal{P}' = \mathcal{P}^{(2^s)}$ for some $s \ge 1$.
\begin{enumerate}
  \item \textbf{Sumcheck rounds.}
        The prover and verifier execute $s$ rounds of the Sumcheck protocol for the
        constraint
        \[
          \sum_{b \in \{0,1\}^m} \widehat w\bigl(\widehat{f}(b),\,b\bigr) = \sigma \,,
        \]
        where $\widehat{f}$ is the multilinear extension of $f$.
        In round $\ell$, the prover sends a univariate polynomial
        $h_\ell(X)$, the verifier checks $h_\ell(0)+h_\ell(1)=h_{\ell-1}(z_{\ell-1})$,
        samples $z_\ell \gets \F$, and sends it back.
        After $s$ rounds the original claim is reduced to
        \[
          h_s(z_s) =
          \sum_{b \in \{0,1\}^{m-s}} \widehat w\bigl(\widehat{f}(z_1, \ldots, z_s,b),z_1, \ldots, z_s,b\bigr)\,.
        \]

  \item \textbf{Send folded function.}
        The prover folds $f$ using the same randomness
        $z_1,\ldots,z_s$ from Sumcheck, obtaining
        \[
          g = f^{\mathrm{fold}}_{z_1,\ldots,z_s} \,,
        \]
        and sends its restriction $f' := g|_{\mathcal{P}'}$ to the verifier,
        where $\mathcal{P}' = \mathcal{P}^{(2^s)}$ is the evaluation domain of the next layer.

  \item \textbf{Out-of-domain sample.}
        The verifier samples a random point $x_0 \gets \F \setminus \mathcal{P}'$
        and sends it to the prover.

  \item \textbf{Out-of-domain answer.}
        The prover replies with
        \[
          y_0 = \widehat g\!\left(\overrightarrow{x_0}\right),
        \]
        where $\overrightarrow{x_0} = (x_0^{2^0},\dots,x_0^{2^{m-s-1}})$.

  \item \textbf{Shift queries and combination randomness.}
        For $j=1,\ldots,t-1$ the verifier samples
        $x_j \gets \mathcal{P}^{(2^s)}$ and sends these shift points to the prover.
        For each $x_j$, the verifier locally queries $f$ to compute
        $g(x_j)$.  The verifier also samples $\gamma \gets \F$.
        These values will be linearly combined in the recursive claim:
        \[
          y_0 \;+\; \gamma g(x_1) \;+\; \gamma^2 g(x_2)
          \;+\; \cdots \;+\; \gamma^{t-1} g(x_{t-1})\,.
        \]

  \item \textbf{Recursive claim.}
        A new weight polynomial $\widehat w'$ and new target $\sigma'$ are defined as
        \[
          \widehat w'(Z,X)
          \;:=\;
          \widehat w(Z,\mathbf{z},X)
          \;+\;
          Z \cdot
          \sum_{j=0}^{t-1} \gamma^{j+1}\,
          \Eq\!\left(x_j, X\right),
        \]
        \[
          \sigma'
          \;:=\;
          h_s(z_s)
          \;+\;
          \sum_{j=0}^{t-1} \gamma^{j+1} g(x_j).
        \]
        The verifier and prover then recursively test the new claim
        \[
          g \in \mathrm{CRS}\!\left[\frac{n}{2^s}, \frac{k}{2^s}, \mathcal{P}',\widehat w',\,\sigma'\right].
        \]
\end{enumerate}

\section{Proofs for constrained mutual correlated agreement}\label{app:mca}
\subsection{Previous Results}
Here is the restated version of~\cite[Lemma~4.6]{ben2020deep} specialized to the line-decodability.
\begin{lemma} \cite[Lemma~4.6]{ben2020deep} \label{lem:deep-line-decodability}
    Let $\Ccal\in\Fq^n$ be a linear code that is of dimension $k$ and $(\delta, L_\delta^*)$-list-decodable for some $\delta > 0$, and fix
    $G \in \F_q^{k \times n}$ to be its generator matrix.
    Let $E \subset \F_q^k$ be a $k$-robust set of size $N$.
    For $\mathbf{x} \in E$ and $\sigma \in \F_q$, define
    $
        \mathsf{cC}_{\Ccal, \mathbf{x},\sigma}
        \;=\;
        \bigl\{
        c \in \Ccal \;\big|\;
        c = \mathbf{\ell}_c \cdot G
        \;\text{ and }\;
        \langle \mathbf{\ell}_c, \mathbf{x} \rangle = \sigma
        \bigr\},
    $
    where
    $
        \langle \mathbf{\ell}, \mathbf{x} \rangle
        \;=\;
        \sum_{i=1}^k \mathbf{\ell}_i x_i .
    $

    Let $\varphi_l, \varphi_r \in \F_q^n$.
    For each $\mathbf{x} \in E$, let $B_\mathbf{x}(Z) \in \F_q[Z]$ be an arbitrary linear function.
    Suppose that for some $\varepsilon > 0$ the following holds:
    \[
        \Pr_{z \in \F_q,\; \mathbf{x} \in E}
        \Bigl[
            \Delta\bigl(\varphi_l + z \varphi_r,\; \mathsf{cC}_{\Ccal,\mathbf{x},B_\mathbf{x}(z)}\bigr) < \delta
            \Bigr]
        \;\ge\;
        \max\!\left(
        2 L_\delta^*
        \left(\frac{k}{N} + \varepsilon\right)^{1/3},
        \frac{4}{\varepsilon^2 q}
        \right).
    \]

    Then there exist codewords $v_0, v_1 \in \Ccal$ such that, for each valid $z$ and $\mathbf{x}$,
    $
        \Delta(\varphi_l + z\varphi_r, v_0 + z v_1) \le \delta.
    $

\end{lemma}

\subsection{Proof of the three-sample line-decodability bound}
We prove \Cref{lem:improved-deep-line-decodability}.
\label{proof:improved-deep-line-decodability}

\begin{proof}
    For every $z\in\Fq$, write
    \[
        \varphi_z:=\varphi_l+z\varphi_r.
    \]

    For each
    \[
        \overrightarrow{\mathbf{y}}
        :=
        (\mathbf{y}_1,\mathbf{y}_2,\mathbf{y}_3)
        \in E^3,
    \]
    use the supplied set $A_{\overrightarrow{\mathbf{y}}}\subseteq\Fq$
    and the supplied codewords
    $c_{z,\overrightarrow{\mathbf{y}}}
        =\mathbf f_{z,\overrightarrow{\mathbf{y}}}\cdot G\in\Ccal$
    for $z\in A_{\overrightarrow{\mathbf{y}}}$. By hypothesis, they satisfy
    \[
        \Delta(\varphi_z,c_{z,\overrightarrow{\mathbf{y}}})\leq\delta
    \]
    and
    \[
        \left\langle
        \mathbf f_{z,\overrightarrow{\mathbf{y}}},\mathbf{y}_i
        \right\rangle
        =
        B_{\overrightarrow{\mathbf{y}}}^{(i)}(z)
        \qquad
        \text{for }i\in\{1,2,3\}.
    \]
    These sets and codewords may depend on the entire OOD tuple;
    throughout the proof we retain these supplied choices.

    Here $\mathbb E_{\overrightarrow{\mathbf y}\gets E^3}[\cdot]$ denotes expectation over three independently and uniformly sampled vectors from the set $E$. Thus it averages over all OOD tuples. For a fixed tuple, $|A_{\overrightarrow{\mathbf y}}|/q$ is the probability that an independent uniform scalar belongs to the selected set; averaging this fraction gives the joint selection probability. Set
    \[
        \eta
        :=
        \mathbb E_{\overrightarrow{\mathbf{y}}\gets E^3}
        \left[
            \frac{|A_{\overrightarrow{\mathbf{y}}}|}{q}
            \right].
    \]
    By assumption,
    \[
        \eta
        \geq\beta
        >
        L\frac{s-1}{N}
        +
        \frac{\tau-1}{q}.
        \tag{1}\label{eq:improved-deep-assumption}
    \]

    For each $z\in\Fq$, define
    \[
        \operatorname{List}(\Ccal,\varphi_z,\delta)
        :=
        \left\{
        c\in\Ccal:
        \Delta(\varphi_z,c)\leq\delta
        \right\}.
    \]
    Since $\Ccal$ is $(\delta,L)$-list-decodable,
    \[
        \left|
        \operatorname{List}(\Ccal,\varphi_z,\delta)
        \right|
        \leq L.
        \tag{2}\label{eq:improved-deep-list-size}
    \]

    For every
    $c=\mathbf{f}_c\cdot G
        \in\operatorname{List}(\Ccal,\varphi_z,\delta)$,
    define
    \[
        T_{z,c}
        :=
        \left\{
        (\mathbf{y}_1,\mathbf{y}_2,\mathbf{y}_3)\in E^3
        \;\middle|\;
        \left\langle
        \mathbf{f}_c,\mathbf{y}_i
        \right\rangle
        =
        B_{\overrightarrow{\mathbf{y}}}^{(i)}(z)
        \text{ for }i\in\{1,2,3\}
        \right\}.
        \tag{3}\label{eq:def-T-z-c}
    \]

    For every $\overrightarrow{\mathbf{y}}\in E^3$ and
    $z\in A_{\overrightarrow{\mathbf{y}}}$, the supplied codeword satisfies
    \[
        c_{z,\overrightarrow{\mathbf{y}}}
        =
        \mathbf{f}_{z,\overrightarrow{\mathbf{y}}}
        \cdot G
        \in
        \operatorname{List}(\Ccal,\varphi_z,\delta)
    \]
    and
    \[
        \overrightarrow{\mathbf{y}}
        \in
        T_{z,c_{z,\overrightarrow{\mathbf{y}}}}.
    \]
    For every
    $\overrightarrow{\mathbf{y}}\in E^3$,
    define
    \[
        a_{\overrightarrow{\mathbf{y}}}
        :=
        \left|
        A_{\overrightarrow{\mathbf{y}}}
        \right|.
    \]
    By double counting,
    \[
        \mathbb E_{\overrightarrow{\mathbf{y}}\gets E^3}
        \left[
            a_{\overrightarrow{\mathbf{y}}}
            \right]
        =
        q\eta.
        \tag{4}\label{eq:expected-size-A-x}
    \]

    Suppose, toward a contradiction, that there do not exist an OOD tuple
    $\overrightarrow{\mathbf{y}}\in E^3$, codewords
    $v_0,v_1\in\Ccal$, and a set
    $T\subseteq A_{\overrightarrow{\mathbf{y}}}$ with $|T|\geq \tau$ such that
    \[
        c_{z,\overrightarrow{\mathbf{y}}}=v_0+zv_1
        \qquad
        \text{for every }z\in T.
        \tag{5}\label{eq:no-affine-family}
    \]

    For a fixed
    $\overrightarrow{\mathbf{y}}\in E^3$,
    let $D_{\overrightarrow{\mathbf{y}}}$ be the number of ordered triples
    of pairwise-distinct elements
    \[
        (z,\alpha,\gamma)
        \in
        A_{\overrightarrow{\mathbf{y}}}^3
    \]
    such that the corresponding codewords
    \[
        c_{z,\overrightarrow{\mathbf{y}}},
        \qquad
        c_{\alpha,\overrightarrow{\mathbf{y}}},
        \qquad
        c_{\gamma,\overrightarrow{\mathbf{y}}}
    \]
    do not lie on an ``affine codeword line'' with the parametrization
    $(z,\alpha,\gamma)$, i.e. there do \emph{not} exist $v_0,v_1\in C$ with $$c_{z,\overrightarrow{\mathbf{y}}}=v_0+zv_1, \quad c_{\alpha,\overrightarrow{\mathbf{y}}}=v_0+\alpha v_1, \quad c_{\gamma,\overrightarrow{\mathbf{y}}}=v_0+\gamma v_1.$$
    
    Towards giving a lower bound for $D_{\overrightarrow{\mathbf{y}}}$, note that for every two distinct
    $z,\alpha\in A_{\overrightarrow{\mathbf{y}}}$ (for which there are  $a_{\overrightarrow{\mathbf{y}}}
    \left(
    a_{\overrightarrow{\mathbf{y}}}-1
    \right)$ choices), the two codewords
    $c_{z,\overrightarrow{\mathbf{y}}}$ and
    $c_{\alpha,\overrightarrow{\mathbf{y}}}$
    determine a unique affine codeword line.
    By~\eqref{eq:no-affine-family}, in this line 
    there can be at most other $\tau-3$ codewords $c_{\gamma,\overrightarrow{\mathbf{y}}}$ with $\gamma\in A_{\overrightarrow{\mathbf{y}}}$. Hence among the $a_{\overrightarrow{\mathbf{y}}}-2$ elements in $A_{\overrightarrow{\mathbf{y}}}$ excluding $z,\alpha$, there will be at least \[\left(
    a_{\overrightarrow{\mathbf{y}}}-2-(\tau-3)
    \right)_+=\left(
    a_{\overrightarrow{\mathbf{y}}}-\tau+1
    \right)_+\] choices of $\gamma$ contributing to $D_{\overrightarrow{\mathbf{y}}}$, where $r_+:=\max\{r,0\}$.
   
       Therefore,
    \[
        \begin{aligned}
            D_{\overrightarrow{\mathbf{y}}}
             & \geq
            a_{\overrightarrow{\mathbf{y}}}
            \left(
            a_{\overrightarrow{\mathbf{y}}}-1
            \right)
            \left(
            a_{\overrightarrow{\mathbf{y}}}-\tau+1
            \right)_+ \\
             & \geq
            \left(
            a_{\overrightarrow{\mathbf{y}}}-\tau+1
            \right)_+^3,
        \end{aligned}
        \tag{6}\label{eq:D-lower-bound}
    \]

    We next prove an upper bound on
    $D_{\overrightarrow{\mathbf{y}}}$.
    Fix pairwise-distinct
    $z,\alpha,\gamma\in\Fq$
    and fix codewords
    \[
        c_z=\mathbf{f}_z\cdot G
        \in
        \operatorname{List}(\Ccal,\varphi_z,\delta),
    \]
    \[
        c_\alpha=\mathbf{f}_\alpha\cdot G
        \in
        \operatorname{List}(\Ccal,\varphi_\alpha,\delta),
    \]
    and
    \[
        c_\gamma=\mathbf{f}_\gamma\cdot G
        \in
        \operatorname{List}(\Ccal,\varphi_\gamma,\delta).
    \]
    Suppose that these three codewords do not lie on an affine codeword
    line with parametrization $(z,\alpha,\gamma)$.

    Consider
    \[
        T
        :=
        T_{z,c_z}
        \cap
        T_{\alpha,c_\alpha}
        \cap
        T_{\gamma,c_\gamma}.
        \tag{7}\label{eq:triple-T-intersection}
    \]
    Because $z\neq\alpha$, define
    \[
        \lambda
        :=
        \frac{\gamma-\alpha}{z-\alpha}.
    \]
    Then
    \[
        \gamma
        =
        \lambda z+(1-\lambda)\alpha.
    \]

    Define the interpolation defect
    \[
        \mathbf d
        :=
        \mathbf{f}_{\gamma}
        -
        \lambda\mathbf{f}_{z}
        -
        (1-\lambda)\mathbf{f}_{\alpha}.
        \tag{8}\label{eq:interpolation-defect}
    \]
    Since $c_z,c_\alpha,c_\gamma$ do not lie on an affine codeword
    line with parametrization $(z,\alpha,\gamma)$, we have
    \[
        \mathbf d\neq\mathbf 0.
    \]

    Now fix
    \[
        \overrightarrow{\mathbf{y}}
        =
        (\mathbf{y}_1,\mathbf{y}_2,\mathbf{y}_3)
        \in T.
    \]
    By the definition of $T$, for every $i\in\{1,2,3\}$ we have
    \[
        \left\langle
        \mathbf{f}_z,\mathbf{y}_i
        \right\rangle
        =
        B_{\overrightarrow{\mathbf{y}}}^{(i)}(z),
    \]
    \[
        \left\langle
        \mathbf{f}_\alpha,\mathbf{y}_i
        \right\rangle
        =
        B_{\overrightarrow{\mathbf{y}}}^{(i)}(\alpha),
    \]
    and
    \[
        \left\langle
        \mathbf{f}_\gamma,\mathbf{y}_i
        \right\rangle
        =
        B_{\overrightarrow{\mathbf{y}}}^{(i)}(\gamma).
    \]

    Since
    $B_{\overrightarrow{\mathbf{y}}}^{(i)}(Z)$
    has degree at most one and
    \[
        \gamma=\lambda z+(1-\lambda)\alpha,
    \]
    we have
    \[
        B_{\overrightarrow{\mathbf{y}}}^{(i)}(\gamma)
        =
        \lambda
        B_{\overrightarrow{\mathbf{y}}}^{(i)}(z)
        +
        (1-\lambda)
        B_{\overrightarrow{\mathbf{y}}}^{(i)}(\alpha).
    \]
    Consequently,
    \[
        \begin{aligned}
            \left\langle
            \mathbf d,\mathbf{y}_i
            \right\rangle
             & =
            \left\langle
            \mathbf{f}_{\gamma}
            -
            \lambda\mathbf{f}_{z}
            -
            (1-\lambda)\mathbf{f}_{\alpha},
            \mathbf{y}_i
            \right\rangle                                 \\
             & =
            B_{\overrightarrow{\mathbf{y}}}^{(i)}(\gamma)
            -
            \lambda
            B_{\overrightarrow{\mathbf{y}}}^{(i)}(z)
            -
            (1-\lambda)
            B_{\overrightarrow{\mathbf{y}}}^{(i)}(\alpha) \\
             & =0.
        \end{aligned}
        \tag{9}\label{eq:defect-orthogonal}
    \]

    Thus every
    $\overrightarrow{\mathbf{y}}
        =(\mathbf{y}_1,\mathbf{y}_2,\mathbf{y}_3)\in T$
    satisfies
    \[
        \mathbf{y}_1,\mathbf{y}_2,\mathbf{y}_3
        \in E\cap\mathbf d^\perp.
    \]
    Therefore,
    \[
        T
        \subseteq
        \left(E\cap\mathbf d^\perp\right)^3.
    \]

    We claim that
    \[
        |E\cap\mathbf d^\perp|
        \leq s-1.
    \]
    Indeed, if
    $|E\cap\mathbf d^\perp|\geq s$, then, since $E$ is $s$-robust, $E\cap\mathbf d^\perp$ contains a basis of $\Fq^k$. Since $\mathbf d$ is orthogonal to every vector in this basis, this would imply $\mathbf d=\mathbf 0$, contradicting \eqref{eq:interpolation-defect}.

    It follows that
    \[
        |T|
        \leq
        |E\cap\mathbf d^\perp|^3
        \leq
        (s-1)^3.
        \tag{10}\label{eq:non-affine-intersection-bound}
    \]

    For fixed pairwise-distinct $z,\alpha,\gamma$, there are at most
    $L^3$ choices of
    \[
        (c_z,c_\alpha,c_\gamma)
        \in
        \operatorname{List}(\Ccal,\varphi_z,\delta)
        \times
        \operatorname{List}(\Ccal,\varphi_\alpha,\delta)
        \times
        \operatorname{List}(\Ccal,\varphi_\gamma,\delta).
    \]
    For every non-affine choice, the corresponding intersection in
    \eqref{eq:triple-T-intersection} has size at most $(s-1)^3$.
    Every supplied non-affine triple is among these fixed candidate triples,
    even though the supplied sets and choices may depend on the OOD tuple.
    It follows that
    \[
        \Pr_{\overrightarrow{\mathbf{y}}\gets E^3}
        \left[
            \begin{array}{c}
                z,\alpha,\gamma
                \in A_{\overrightarrow{\mathbf{y}}}
                \text{ and} \\
                c_{z,\overrightarrow{\mathbf{y}}},
                c_{\alpha,\overrightarrow{\mathbf{y}}},
                c_{\gamma,\overrightarrow{\mathbf{y}}}
                \text{ are non-affine}
            \end{array}
            \right]
        \leq
        L^3
        \left(
        \frac{s-1}{N}
        \right)^3.
        \tag{11}\label{eq:fixed-triple-upper-bound}
    \]

    Summing~\eqref{eq:fixed-triple-upper-bound} over all ordered triples
    of pairwise-distinct elements of $\Fq$ gives
    \[
        \begin{aligned}
            \mathbb E_{\overrightarrow{\mathbf{y}}\gets E^3}
            \left[
                D_{\overrightarrow{\mathbf{y}}}
                \right]
             & \leq
            q(q-1)(q-2)
            L^3
            \left(
            \frac{s-1}{N}
            \right)^3 \\
             & \leq
            q^3L^3
            \left(
            \frac{s-1}{N}
            \right)^3.
        \end{aligned}
        \tag{12}\label{eq:D-upper-bound}
    \]

    The function
    \[
        u\longmapsto(u-\tau+1)_+^3
    \]
    is convex. Therefore, by Jensen's inequality,
    \[
        \begin{aligned}
            (q\eta-\tau+1)_+^3
             & =
            \left(
            \mathbb E_{\overrightarrow{\mathbf{y}}\gets E^3}
            \left[
                a_{\overrightarrow{\mathbf{y}}}
                \right]
            -\tau+1
            \right)_+^3                            \\
             & \leq
            \mathbb E_{\overrightarrow{\mathbf{y}}\gets E^3}
            \left[
                \left(
                a_{\overrightarrow{\mathbf{y}}}-\tau+1
                \right)_+^3
                \right] \\
             & \leq
            \mathbb E_{\overrightarrow{\mathbf{y}}\gets E^3}
            \left[
                D_{\overrightarrow{\mathbf{y}}}
                \right]     \\
             & \leq
            q^3L^3
            \left(
            \frac{s-1}{N}
            \right)^3.
        \end{aligned}
    \]
    Taking cube roots gives
    \[
        (q\eta-\tau+1)_+
        \leq
        qL\frac{s-1}{N}.
    \]
    It follows that
    \[
        \eta
        \leq
        L\frac{s-1}{N}
        +
        \frac{\tau-1}{q},
    \]
    contradicting~\eqref{eq:improved-deep-assumption}.

    Therefore, there exist an OOD tuple $\overrightarrow{\mathbf{y}}\in E^3$, 
    codewords $v_0,v_1\in\Ccal$, 
    and a set $T\subseteq A_{\overrightarrow{\mathbf{y}}}$ with $|T|\geq \tau$ such that
    \[
        c_{z,\overrightarrow{\mathbf{y}}}=v_0+zv_1
        \qquad
        \text{for every }z\in T.
    \]
    In particular, these selected codewords remain $\delta$-close to $\varphi_l+z\varphi_r$ for every $z\in T$.
    Write $v_0=\mathbf f_0G$ and $v_1=\mathbf f_1G$.
    Since $G$ has full row rank, the selected message at $z\in T$ is
    $\mathbf f_{z,\overrightarrow{\mathbf{y}}}=\mathbf f_0+z\mathbf f_1$.
    For each $i\in\{1,2,3\}$, the affine polynomials
    $\langle\mathbf f_0+Z\mathbf f_1,\mathbf y_i\rangle$ and
    $B_{\overrightarrow{\mathbf y}}^{(i)}(Z)$ agree at every $z\in T$.
    As $|T|\ge\tau\ge3$, agreement at two distinct points gives the identities
    \[
        \langle\mathbf f_0+Z\mathbf f_1,\mathbf y_i\rangle
        \equiv B_{\overrightarrow{\mathbf y}}^{(i)}(Z)
        \qquad(i=1,2,3).
    \]
    This completes the proof.
\end{proof}

\section{Analysis of ListFold PCS}\label{app:pcs}
\subsection{Full ListFold PCS}

\algcaption{\textsf{ListFold polynomial commitment}}{alg:listfold-pcs}
\begingroup
\footnotesize
\setlength{\abovedisplayskip}{3pt}
\setlength{\belowdisplayskip}{3pt}
\begin{description}[leftmargin=0pt,labelindent=0pt,itemsep=2pt,topsep=2pt]
    \item[\textsf{Commit}$(\mathbf f)$:]
          Send $\varphi_M\gets\operatorname{Enc}_{\Ccal_M}(\mathbf f)$.

    \item[\textsf{Evaluate}$(\varphi_M,\mathbf x,y)$:]
          Set $\widehat w_M(X_0,\bm X)=X_0\Eq_{\mathbf x}(\bm X)$ and $\sigma_M=y$.
          For $i=M,\ldots,1$, initialize
          $\mathbf z_{i,0}=\emptyset$, $\widehat w_{i,0}=\widehat w_i$, and
          $\sigma_{i,0}=\sigma_i$, and perform:
          \begin{enumerate}[label=(\roman*),leftmargin=*,itemsep=1pt,topsep=1pt]
              \item For $\ell=1,\ldots,s_i$, the verifier samples
                    $(\mathbf x_{i,\ell}^{(a)})_{a=1}^3\gets(\F^{m_i-\ell})^3$.
                    The prover sends three polynomials $B_{i,\ell}^{(a)}(Z)$
                    of degree at most $1$ and a polynomial $h_{i,\ell}(X)$
                    of degree at most $2$. The honest prover sets
                    \[
                        B_{i,\ell}^{(a)}(Z)
                        =\widehat f_i(
                        \mathbf x_{i,\ell}^{(a)},
                        Z,
                        \mathbf z_{i,\ell-1}
                        )
                    \]
                    and
                    \[
                        h_{i,\ell}(X)
                        =\sum_{\mathbf b\in\{0,1\}^{m_i-\ell}}
                        \widehat w_{i,\ell-1}
                        \bigl(\widehat f_i(\mathbf b,X,\mathbf z_{i,\ell-1}),
                        \mathbf b,X\bigr).
                    \]
                    The verifier then sends $z_{i,\ell}\gets\F$ and
                    $(\gamma_{i,\ell}^{\mathsf{OOD},(a)})_{a=1}^3\gets\F^3$.
                    Both parties set
                    $\mathbf z_{i,\ell}
                        =(z_{i,\ell}\Vert\mathbf z_{i,\ell-1})$,
                    and
                    \begin{align*}
                        \widehat w_{i,\ell}(X_0,\bm X)
                         & = \widehat w_{i,\ell-1}(X_0, \bm X, z_{i,\ell}) + X_0\sum_{a=1}^3 \gamma_{i,\ell}^{\mathsf{OOD},(a)} \Eq_{\mathbf x_{i,\ell}^{(a)}}(\bm X), \\
                        \sigma_{i,\ell}
                         & = h_{i,\ell}(z_{i,\ell}) + \sum_{a=1}^3 \gamma_{i,\ell}^{\mathsf{OOD},(a)} B_{i,\ell}^{(a)}(z_{i,\ell}),
                    \end{align*}
                    where $\bm X$ denotes the remaining $m_i-\ell$ variables.
              \item The prover sends the next oracle $\varphi_{i-1}$.
                    The honest prover sets
                    \[
                        \varphi_{i-1}
                        =\mathrm{Fold}(\varphi_i,(z_{i,1},\ldots,z_{i,s_i})).
                    \]
                    Both parties set $\widehat w_{i-1}=\widehat w_{i,s_i}$ and $\sigma_{i-1}=\sigma_{i,s_i}$.
          \end{enumerate}

    \item[\textsf{Verify}$(\varphi_M,\ldots,\varphi_0,\mathbf x,y)$:]
          Reject if any $B_{i,\ell}^{(a)}$ has degree greater than $1$ or any
          $h_{i,\ell}$ has degree greater than $2$.
          Recompute the constraints and targets using the updates above, and reject unless all the following checks pass:
          \begin{enumerate}[label=(\roman*),leftmargin=*,itemsep=1pt,topsep=1pt]
              \item For every layer $i$ and $\ell = 1, \ldots, s_i$,
                    $\sum_{b\in\{0,1\}}h_{i,\ell}(b)=\sigma_{i,\ell-1}$.
              \item \textbf{Chained consistency queries.}
                    After all oracle messages and algebraic messages and challenges have been fixed, sample
                    $\mu_1,\ldots,\mu_t$ independently and uniformly from
                    $\{0,\ldots,n_M-1\}$, with replacement.

                    For each $j=1,\ldots,t$, set $x_{M,j}:=\mu_j$.
                    For $i=M,\ldots,1$, perform the following:
                    \begin{enumerate}[label=(\alph*),leftmargin=*]
                        \item Set
                              \[
                                  x_{i-1,j}:=x_{i,j}\bmod n_{i-1}.
                              \]

                        \item Query $\varphi_{i-1}[x_{i-1,j}]$ and all symbols
                              of $\varphi_i$ in the recursive fiber
                              \[
                                  F_{i,j}:=
                                  \bigl\{
                                  x_{i-1,j}+r n_{i-1}
                                  : r=0,\ldots,2^{s_i}-1
                                  \bigr\}.
                              \]

                        \item From these upper-layer symbols, compute
                              $\widetilde y_{i-1,j}$ by recursively applying the binary folding steps with challenges
                              $z_{i,1},\ldots,z_{i,s_i}$, in this order,
                              using the corresponding public branch labels.

                        \item Reject unless
                              \[
                                  \widetilde y_{i-1,j}
                                  =\varphi_{i-1}[x_{i-1,j}].
                              \]
                    \end{enumerate}
              \item Check that $\varphi_0$ is a codeword of $\Ccal_0$ satisfying
                    $(\widehat w_0,\sigma_0)$; if so, accept.
          \end{enumerate}
\end{description}
\endgroup
\subsection{Interactive soundness}\label{proof:roundbyround}
We prove~\Cref{thm:roundbyround} in this section.

\paragraph{Foldable-code conventions.}
We make explicit the binary folding structure and message bases used in the analysis.
Let $k_0=2^{m_0}$ and let $G_0\in\F^{k_0\times n_0}$ be a public full-row-rank generator matrix.
Fix a generator $G_{i,\ell}$ and its message basis at every virtual layer, with $G_{i,0}=G_i$, $G_{i,s_i}=G_{i-1}$, and $G_{0,0}=G_0$; these identities preserve the message basis at oracle boundaries.
For each elementary step $(i,\ell)$, write $G_{\mathrm{down}}:=G_{i,\ell}\in\F^{k\times n}$ and $G_{\mathrm{up}}:=G_{i,\ell-1}$.
The public branch labels $t_b[j]$ include the shifts used by the fold operator and satisfy $t_0[j]\ne t_1[j]$ for every $j$.
With $D_b:=\operatorname{diag}(t_b[1],\ldots,t_b[n])$, require
\begin{equation}\label{eq:listfold-binary-generator-recursion}
    G_{\mathrm{up}}=
    \begin{pmatrix}
        G_{\mathrm{down}} & G_{\mathrm{down}}\\
        G_{\mathrm{down}}D_0 & G_{\mathrm{down}}D_1
    \end{pmatrix}.
\end{equation}
Distinct branch labels preserve full row rank, so all these encoders are injective.
Order the message coefficients so that an upper message $(\mathbf f_0,\mathbf f_1)$ represents
\[
    \widehat f(\bm X,Z)
    =\widehat f_0(\bm X)+Z\widehat f_1(\bm X),
\]
where $Z$ is the last remaining variable, eliminated in this step.
The two branches encode $\mathbf f_0G_{\mathrm{down}}+\mathbf f_1G_{\mathrm{down}}D_b$.
Coordinate-wise interpolation therefore gives
\begin{equation}\label{eq:listfold-message-fold}
    \operatorname{Fold}\bigl(
        \operatorname{Enc}_{\mathrm{up}}(\mathbf f_0,\mathbf f_1),z\bigr)
    =\operatorname{Enc}_{\mathrm{down}}(\mathbf f_0+z\mathbf f_1).
\end{equation}
These conventions apply to every base dimension $k_0=2^{m_0}$.
Writing $\nu:=\sum_i s_i$, they give $k_M=2^\nu k_0$ and $m_M=m_0+\nu$.
When the top message is indexed by $\nu$ bits in blocks of length $k_0$, bit $b_j$ records the exponent of the variable eliminated by the $j$-th folding challenge.

Given a function $\widehat f_i$ with $m_{i}$ variables, define its intermediate function by
\[
    \widehat f_{i,\ell}(\bm X)
    :=
    \widehat f_i(\bm X, \mathbf z_{i,\ell}).
\]
Initialize $\widehat w_{i,0}:=\widehat w_i$ and $\sigma_{i,0}:=\sigma_i$.
The aggregate weight and target are maintained by the protocol recurrence
\[
    \begin{aligned}
        \widehat w_{i,\ell}(X_0,\bm X)
         & :=\widehat w_{i,\ell-1}(X_0,\bm X,z_{i,\ell})
        +X_0\sum_{a=1}^3
        \gamma_{i,\ell}^{\mathsf{OOD},(a)}
        \Eq_{\mathbf x_{i,\ell}^{(a)}}(\bm X),           \\
        \sigma_{i,\ell}
         & :=h_{i,\ell}(z_{i,\ell})
        +\sum_{a=1}^3
        \gamma_{i,\ell}^{\mathsf{OOD},(a)}
        B_{i,\ell}^{(a)}(z_{i,\ell}).
    \end{aligned}
\]
Thus $\widehat w_{i,\ell}$ includes the OOD terms introduced so far.
Adding these terms preserves multilinearity.
Since a candidate message polynomial is also multilinear,
the true sumcheck polynomial in each folded variable has degree at most $2$.
At a layer boundary, set
$\widehat w_{i-1}:=\widehat w_{i,s_i}$ and
$\sigma_{i-1}:=\sigma_{i,s_i}$.
The intermediate constrained code is
\[
    \mathsf{cC}_{\Ccal_{i,\ell}, \hat{w}_{i,\ell}, \sigma_{i,\ell}}
    :=
    \left\{
    c\in\Ccal_{i,\ell}
    \;:\;
    \sum_{\bm b\in \{0,1\}^{m_i-\ell}}
    \widehat w_{i,\ell}
    \bigl(\hat c(\bm b),\bm b\bigr)
    =
    \sigma_{i,\ell}
    \right\}.
\]

For notational convenience, define
\[
    \begin{aligned}
        \mathsf{cC}^{(i)}
         & :=\mathsf{cC}_{\Ccal_i,\widehat w_i,\sigma_i},                      \\
        \mathsf{cC}^{(i,\ell)}
         & :=\mathsf{cC}_{\Ccal_{i,\ell},\widehat w_{i,\ell},\sigma_{i,\ell}}.
    \end{aligned}
\]
Here $\hat c$ is the multilinear message polynomial of $c$.
Thus $\mathsf{cC}^{(i,0)}=\mathsf{cC}^{(i)}$ and
$\mathsf{cC}^{(i,s_i)}=\mathsf{cC}^{(i-1)}$.
At the base level, use the same convention with
$\widehat w_{0,0}:=\widehat w_0$ and $\sigma_{0,0}:=\sigma_0$.

\paragraph{Partial authenticated oracles and spoiled sets.}
For the authenticated implementation, let
$\psi_i\in(\F\cup\{\bot\})^{n_i}$ be the partial word fixed by the Merkle query-table extraction:
the top word is fixed when its root is sent, before the first OOD points are sampled, and a lower
word is fixed when its root is supplied. A symbol $\bot$ is unavailable:
any query requiring it is rejected. Every available symbol has an
authentication path under that root. For the algebraic analysis only,
let $\varphi_i\in\F^{n_i}$ be the deterministic completion obtained by
replacing every $\bot$ by zero, and define the virtual folds
$\varphi_{i,\ell}$ from this completion as before. We do not assert that
the completed word has the committed root. In the ordinary oracle model,
take $\psi_i=\varphi_i$, so no symbol is unavailable.

Let $\Omega:=\{0,\ldots,n_M-1\}$ and
$\pi_i(\mu):=\mu\bmod n_i$. For $i\ge1$, define
\[
\begin{aligned}
    F_i(\mu)&:=\{\pi_{i-1}(\mu)+r n_{i-1}:
                          0\le r<2^{s_i}\},\\
    A_i&:=\{\mu\in\Omega:
                 \psi_i[j]=\bot\text{ for some }j\in F_i(\mu)\}.
\end{aligned}
\]
The entire recursive fiber is included because the verifier queries every
symbol in that fiber. Put $A_0:=\Omega$ if $\psi_0$ contains an unavailable
symbol, and $A_0:=\varnothing$ otherwise; the base check authenticates
the entire base word. Set $U_M:=A_M$ and, for $0\le i<M$, define
\[
    U_i:=\bigcup_{j=i}^{M}A_j\;\cup\!
    \bigcup_{j=i}^{M-1}
    \{\mu\in\Omega:
       \varphi_j[\pi_j(\mu)]
       \ne\varphi_{j+1,s_{j+1}}[\pi_j(\mu)]\}.
\]
Thus $U_i$ records unavailable queried fibers and boundary disagreements
at levels already supplied. Conditional on availability of the full base
word, a chained query with seed $\mu$ meets all availability and folding
conditions if and only if $\mu\notin U_0$. The authenticated verifier may
additionally reject missing or invalid paths, so acceptance implies this
condition. Outside $A_i$, all
symbols in the queried fiber are available, so completing the other
symbols does not change that query's folded value.

For words $\varphi,c\in\F^n$, where $n\mid n_M$, define
$$
    \Delta_U(\varphi,c):=
    \frac{1}{n_M}
    \left|
    U\cup
    \left\{
    \mu\in\{0,\ldots,n_M-1\}:
    \varphi[\mu\bmod n]\ne c[\mu\bmod n]
    \right\}
    \right|.
$$
For a set $\mathcal S$, let
$\Delta_U(\varphi,\mathcal S):=\min_{c\in\mathcal S}\Delta_U(\varphi,c)$,
with $\Delta_U(\varphi,\varnothing):=+\infty$,
and write
$
    \operatorname{List}_U(\Ccal,\varphi,\delta)
    :=\{c\in\Ccal:\Delta_U(\varphi,c)\le\delta\}.
$
Since $\Delta_U(\varphi,c)\ge\Delta(\varphi,c)$, this list is contained
in the ordinary decoding list and satisfies the same
list-size bound.

The set $U_i$ is fixed before the fresh OOD samples and during the folding steps of layer $i$.
When passing to the supplied oracle $\varphi_{i-1}$,
it is enlarged to $U_{i-1}$.

For each boundary $i\in\{1,\ldots,M\}$, let
the lifted disagreement set be
\[
    E_i:=
    \left\{\mu\in\Omega:
    \varphi_{i,s_i}[\pi_{i-1}(\mu)]
    \ne
    \varphi_{i-1}[\pi_{i-1}(\mu)]
    \right\}.
\]
By definition, $U_{i-1}=U_i\cup E_i\cup A_{i-1}$.
For $\psi,c\in\F^{n_{i-1}}$, write
\[
    D_i(\psi,c):=
    \left\{\mu\in\Omega:
    \psi[\pi_{i-1}(\mu)]
    \ne c[\pi_{i-1}(\mu)]
    \right\}.
\]
Outside $E_i$, the virtual and supplied oracles agree. Hence
\[
    U_i\cup D_i(\varphi_{i,s_i},c)
    \subseteq
    U_i\cup E_i\cup D_i(\varphi_{i-1},c).
\]
Taking cardinalities and dividing by $n_M$ proves, for every
$c\in\F^{n_{i-1}}$,
\begin{equation}\label{eq:spoiled-boundary-monotonicity}
    \Delta_{U_i}(\varphi_{i,s_i},c)
    \le
    \Delta_{U_{i-1}}(\varphi_{i-1},c).
\end{equation}

For a partial word $\psi\in(\F\cup\{\bot\})^n$ and $c\in\F^n$, write
\[
    \Delta_\bot(\psi,c):=
    \frac{|\{j:\psi[j]=\bot\text{ or }\psi[j]\ne c[j]\}|}{n}.
\]
Every unavailable top coordinate belongs to $A_M=U_M$. Consequently,
for every $c\in\Ccal_M$,
\begin{equation}\label{eq:partial-spoiled-domination}
    \Delta_\bot(\psi_M,c)
    \le\Delta_{U_M}(\varphi_M,c).
\end{equation}
All arguments below use the field-valued completions only together with
these spoiled sets. The inheritance lemma allows an arbitrary fixed
spoiled set; the boundary inequality remains valid after adding
$A_{i-1}$; and unavailable queries are rejected. Thus the same error
bounds apply to partial authenticated words. In particular, the
extraction conclusion $\Delta_{U_M}(\varphi_M,c)\le\delta_M$ implies
agreement with $c$ on at least $(1-\delta_M)n_M$ available, authenticated
top coordinates. Taking every $A_i$ empty recovers the original oracle
analysis.

\paragraph{Witness inheritance from constrained MCA.}
For the round-by-round analysis, we use a separate witness-inheritance form of the counting method underlying \Cref{thm:cag-mca}. It shows that a particular nearby folded codeword comes from folding nearby codewords, allowing smaller $\tau$ and an explicit radius loss.
We establish this form below using \Cref{lem:line-agreement-counting} and the three-sample counting argument from \Cref{proof:improved-deep-line-decodability}.

\begin{lemma}[Witness inheritance from constrained MCA]
    \label{lem:spoiled-mca-inheritance}
    Fix a folding step $(i,\ell)$, and write $n:=n_{i,\ell}$, $a:=m_i-\ell$, and $q:=|\F|$.
    The original and folded codes are $\Ccal_{i,\ell-1}\subseteq\F^{2n}$ and $\Ccal_{i,\ell}\subseteq\F^n$, respectively, with the generator recursion \eqref{eq:listfold-binary-generator-recursion} and message bases fixed above.
    Fix an original word $\psi\in\F^{2n}$ and a set $U\subseteq\{0,\ldots,n_M-1\}$ before sampling the OOD points.
    Suppose $0\le r\le d<1$, $3\le\tau\le q$, and
    \[
        r\frac{\tau}{\tau-1}\le d,
    \]
    and suppose $\Ccal_{i,\ell}$ is $(r,L)$-list-decodable.
    Set $\mathcal L:=\operatorname{List}_U(\Ccal_{i,\ell-1},\psi,d)$.

    For an OOD tuple $\overrightarrow{\mathbf x} =(\mathbf x^{(1)},\mathbf x^{(2)},\mathbf x^{(3)})\in(\F^a)^3$ and three affine response polynomials $B^{(1)},B^{(2)},B^{(3)}$,
    call $z\in\F$ \emph{exceptional} if there exists
    \[
        c\in\operatorname{List}_U
        (\Ccal_{i,\ell},\operatorname{Fold}(\psi,z),r)
    \]
    satisfying $\hat c(\mathbf x^{(j)})=B^{(j)}(z)$ for $j=1,2,3$,
    but no $f\in\mathcal L$ satisfies
    \begin{equation}\label{eq:spoiled-mca-witness}
        c=\operatorname{Fold}(f,z),
        \qquad
        \hat f(\mathbf x^{(j)},Z)\equiv B^{(j)}(Z)
        \quad(j=1,2,3).
    \end{equation}
    Here $\hat f(\bm X,Z)$ is the original message polynomial, with $Z$ the variable folded in this step. Let $A(\overrightarrow{\mathbf x})$ be the maximum number of exceptional scalars over all triples of affine responses, and put $\theta:=(La/q)^{3/4}$.
    For three independent uniform OOD points,
    \begin{equation}\label{eq:spoiled-mca-tail}
        \Pr_{\overrightarrow{\mathbf x}\gets(\F^a)^3}
        \left[A(\overrightarrow{\mathbf x})>\tau-1+q\theta\right]
        \le\theta.
    \end{equation}
    For every tuple outside this event, simultaneously for every triple of affine responses, all but at most $\tau-1+q\theta$ scalars $z$ have the following property: every folded spoiled-list candidate satisfying the three OOD equations has an original witness $f\in\mathcal L$ satisfying \eqref{eq:spoiled-mca-witness}.
    Moreover, for any choice of affine responses depending on the OOD tuple
    and made before the independent uniform challenge $z$, we have
    \begin{equation}\label{eq:spoiled-mca-joint}
        \Pr_{\overrightarrow{\mathbf x},z}
        [z\text{ is exceptional for the chosen responses}]
        \le\frac{La+\tau-1}{q}.
    \end{equation}
\end{lemma}

\begin{proof}
    Write $\alpha:=|U|/n_M$. If $\alpha>r$, every folded spoiled list is empty and $A=0$, so the claim is immediate. Assume $\alpha\le r$.
    At each parent position $x\in\{0,\ldots,n-1\}$, let $t_0(x)\ne t_1(x)$ be the public branch labels and set
    $\psi_b(x):=\psi[bn+x]$ for $b=0,1$.
    Define the interpolation coefficient words
    \[
        p_1(x):=\frac{\psi_1(x)-\psi_0(x)}{t_1(x)-t_0(x)},
        \qquad p_0(x):=\psi_0(x)-t_0(x)p_1(x).
    \]
    Then $\operatorname{Fold}(\psi,z)=p_0+zp_1$.
    In the counting below, every word is lifted to the top-layer index set by reduction modulo its length.

    For each OOD tuple, choose responses attaining $A:=A(\overrightarrow{\mathbf x})$ and one exceptional witness $c_z$ for each exceptional scalar. Suppose $\tau$ selected pairs lie on an affine codeword graph $c_z=v_0+zv_1$, with $v_0,v_1\in\Ccal_{i,\ell}$.
    At an index outside $U$ where $(p_0,p_1)$ and $(v_0,v_1)$ disagree,
    their affine combinations agree for at most one scalar.
    Each selected witness has at most $(r-\alpha)n_M$ disagreements outside $U$.
    Thus the line-agreement counting of \Cref{lem:line-agreement-counting}, restricted to these indices, bounds the number of coefficient-pair disagreements outside $U$ by $\tau(r-\alpha)n_M/(\tau-1)$.

    The generator recursion \eqref{eq:listfold-binary-generator-recursion} and the fixed message bases give $f\in\Ccal_{i,\ell-1}$ with
    \[
        f[bn+x]=v_0[x]+t_b(x)v_1[x],
        \qquad
        \hat f(\bm X,Z)=\hat v_0(\bm X)+Z\hat v_1(\bm X).
    \]
    Whenever the coefficient pairs agree at $\mu\bmod n$, the original words agree at $\mu\bmod 2n$. This holds for arbitrary $U$, so
    \[
        \Delta_U(\psi,f)
        \le\alpha+\frac{\tau}{\tau-1}(r-\alpha)
        \le\frac{\tau r}{\tau-1}\le d.
    \]
    Hence $f\in\mathcal L$ and $c_z=\operatorname{Fold}(f,z)$ for the selected scalars. For each $j$, the affine polynomials $\hat f(\mathbf x^{(j)},Z)$ and $B^{(j)}(Z)$ agree at these $\tau\ge2$ distinct scalars, so they are identical.
    This contradicts the exceptionalness of the selected witnesses.

    Consequently, each affine graph through two selected pairs contains at most $\tau-1$ selected pairs. The number of ordered triples with distinct scalars that do not lie on an affine graph is at least
    \[
        A(A-1)(A-\tau+1)_+\ge(A-\tau+1)_+^3,
        \qquad x_+:=\max\{x,0\}.
    \]
    For fixed distinct scalars $z_1,z_2,z_3$, their candidate lists are fixed before OOD sampling and each has size at most $L$.
    Every non-affine candidate triple $(c_1,c_2,c_3)$ has a nonzero multilinear interpolation defect
    \[
        (z_2-z_3)\hat c_1(\bm X)
        +(z_3-z_1)\hat c_2(\bm X)
        +(z_1-z_2)\hat c_3(\bm X).
    \]
    If all three candidates match the same affine response polynomials,
    this defect vanishes at all three OOD points. Its total degree is at most $a$, so the probability is at most $(a/q)^3$.
    Counting all fixed candidate triples therefore gives
    \[
        \mathbb E_{\overrightarrow{\mathbf x}}
        \bigl[(A-\tau+1)_+^3\bigr]
        \le q(q-1)(q-2)L^3(a/q)^3\le(La)^3.
    \]
    This count already covers the responses chosen to maximize $A$:
    every selected triple belongs to the fixed candidate lists, so no union bound over response polynomials is needed.
    For any such response strategy, the fraction of exceptional scalars at a
    fixed OOD tuple is at most $A/q$. Jensen's inequality therefore gives
    \[
        \begin{aligned}
            \Pr_{\overrightarrow{\mathbf x},z}[z\text{ is exceptional}]
             & \le\frac{\mathbb E[A]}{q}                           \\
             & \le\frac{\tau-1}{q}
            +\frac{\bigl(\mathbb E[(A-\tau+1)_+^3]\bigr)^{1/3}}{q} \\
             & \le\frac{La+\tau-1}{q},
        \end{aligned}
    \]
    which proves \eqref{eq:spoiled-mca-joint}.
    For $\theta>0$, Markov's inequality now gives
    \[
        \Pr[A>\tau-1+q\theta]
        \le\frac{(La)^3}{(q\theta)^3}=\theta.
    \]
    If $\theta=0$, the moment bound implies $A\le\tau-1$ for every OOD tuple. The simultaneous witness-inheritance conclusion follows from the definition of $A$.
\end{proof}

\begin{proof}[Proof of \Cref{thm:roundbyround}]
    We define a state function $\mathsf{State}(\cdot)$ on partial transcripts of the protocol, such that $\mathsf{State}(\mathbf{tr}) = 0$ implies that the current transcript $\mathbf{tr}$ is doomed, otherwise $\mathsf{State}(\mathbf{tr}) = 1$.
    We then show that if the previous transcript is doomed, the transcript after the next step is also doomed with high probability.
    A transcript that has failed a verifier check has state $0$, and all its extensions have state $0$.
    We call a prefix sumcheck valid if all degree bounds and sumcheck consistency equations determined by that prefix hold.
    \paragraph{State function}
    \begin{enumerate}
        \setcounter{enumi}{-1}
        \item \textbf{Initialization.}
              For the initial state, let $\mathbf{tr}_{M+1}=(\varphi_M,U_M,\widehat w_M,\sigma_M)$ be the oracle statement. In the PCS, the prefix also records $\mathbf{cm},\mathbf x,y$, with $\widehat w_M(X_0,\bm X)=X_0\Eq_{\mathbf x}(\bm X)$ and $\sigma_M=y$. Define
              \[
                \mathsf{State}(\mathbf{tr}_{M+1})=1
                \quad\Longleftrightarrow\quad
                \Delta_{U_M}(\varphi_M,\mathsf{cC}^{(M)})\le\delta_M.
              \]
              In the ordinary oracle model $U_M=\varnothing$, giving the initial condition of \Cref{thm:roundbyround}; for partial words, \eqref{eq:partial-spoiled-domination} shows that erasure distance greater than $\delta_M$ also gives initial state $0$.
    \end{enumerate}
    For $i = M, \dots, 1$:
    \begin{enumerate}
        \setcounter{enumi}{0}
        \item \textbf{Out-of-domain sampling at round $i, \ell$.} The partial transcript has the form \[
                  \mathbf{tr}^{(0)}_{i,\ell} := \begin{cases}
                      \mathbf{tr}_{i+1} \Vert \mathbf{x}^{(1)}_{i,1}, \mathbf{x}^{(2)}_{i,1}, \mathbf{x}^{(3)}_{i,1}                     & \text{if } \ell = 1 \\
                      \mathbf{tr}^{(1)}_{i,\ell-1} \Vert \mathbf{x}^{(1)}_{i,\ell}, \mathbf{x}^{(2)}_{i,\ell}, \mathbf{x}^{(3)}_{i,\ell} & \text{if } \ell > 1
                  \end{cases}
              \]
              Let's parse
              $\mathbf{tr}^{(0)}_{i,\ell}
                  =\mathbf{tr}'_{i,\ell}
                  \Vert\mathbf{x}^{(1)}_{i,\ell}
                  \Vert\mathbf{x}^{(2)}_{i,\ell}
                  \Vert\mathbf{x}^{(3)}_{i,\ell}$.
              Write $\overrightarrow{\mathbf x}_{i,\ell}:=
                  (\mathbf x^{(1)}_{i,\ell},\mathbf x^{(2)}_{i,\ell},\mathbf x^{(3)}_{i,\ell})$ and set
              \[
                  \theta_{i,\ell}:=
                  \left(\frac{L_{i,\ell}(m_i-\ell)}{|\F|}\right)^{3/4},
                  \qquad
                  \mathcal L_{i,\ell-1}:=
                  \operatorname{List}_{U_i}
                  (\Ccal_{i,\ell-1},\varphi_{i,\ell-1},\delta_{i,\ell-1}).
              \]
              Let $A_{i,\ell}(\overrightarrow{\mathbf x}_{i,\ell})$ be the
              exceptional-count function of \Cref{lem:spoiled-mca-inheritance}
              for the step $(i,\ell)$ with
              \[
                  \psi=\varphi_{i,\ell-1},\qquad U=U_i,\qquad
                  d=\delta_{i,\ell-1},\qquad r=\delta_{i,\ell}.
              \]
              Thus $A_{i,\ell}$ is determined before the prover supplies its responses.
              If the prefix already fails a verifier check, we set
              $\mathsf{State}(\mathbf{tr}^{(0)}_{i,\ell})=0$.
              Otherwise, we set $\mathsf{State}(\mathbf{tr}^{(0)}_{i,\ell}) = 1$
              if at least one of the following conditions holds, and set it to $0$ otherwise:
              \begin{enumerate}
                  \item There exist distinct codewords $u, v \in \operatorname{List}(\Ccal_{i,\ell-1},\varphi_{i,\ell-1},\delta_{i,\ell-1})$ such that for the corresponding multilinear polynomials $\hat u := (\hat u_l, \hat u_r), \hat v := (\hat v_l, \hat v_r)$, we have $\hat u_l(\mathbf{x}^{(j)}_{i,\ell}) = \hat{v}_l(\mathbf{x}^{(j)}_{i,\ell})$ and $\hat u_r(\mathbf{x}^{(j)}_{i,\ell}) = \hat{v}_r(\mathbf{x}^{(j)}_{i,\ell})$ for $j \in \{1, 2, 3\}$.
                  \item Both of the following conditions hold:
                        \begin{enumerate}
                            \item $\mathbf{tr}'_{i,\ell}$ is sumcheck valid.
                            \item $\Delta_{U_i}\bigl(\varphi_{i,\ell-1},\mathsf{cC}^{(i,\ell-1)}\bigr)\le\delta_{i,\ell-1}$.
                        \end{enumerate}
                  \item $A_{i,\ell}(\overrightarrow{\mathbf x}_{i,\ell})>
                            \tau_{i,\ell}-1+|\F|\theta_{i,\ell}$.
              \end{enumerate}
              This state is retained through the prover's response, unless that response
              fails a verifier check, in which case the state becomes $0$.
        \item \textbf{Sumcheck and Folding randomness at round $i, \ell$.} The partial transcript has the form \[
                  \mathbf{tr}^{(1)}_{i,\ell} := \mathbf{tr}^{(0)}_{i,\ell} \Vert
                  B^{(1)}_{i,\ell}, B^{(2)}_{i,\ell}, B^{(3)}_{i,\ell} \Vert
                  h_{i,\ell}\Vert
                  z_{i,\ell} \Vert
                  \gamma^{\mathsf{OOD},(1)}_{i,\ell}, \gamma^{\mathsf{OOD},(2)}_{i,\ell}, \gamma^{\mathsf{OOD},(3)}_{i,\ell}
              \]
              We set $\mathsf{State}(\mathbf{tr}^{(1)}_{i,\ell}) = 1$ if and only if both the following conditions hold:
              \begin{enumerate}
                  \item $\mathbf{tr}^{(1)}_{i,\ell}$ is sumcheck valid.
                  \item $\Delta_{U_i}\bigl(\varphi_{i,\ell}, \mathsf{cC}^{(i,\ell)}\bigr)\le\delta_{i,\ell}$.
              \end{enumerate}
        \item \textbf{Supplying the next oracle.}
              After the last folding step of layer $i$, the prover sends $\varphi_{i-1}$.
              Define
              \[
                  \mathbf{tr}_i:=
                  \mathbf{tr}^{(1)}_{i,s_i}\Vert\varphi_{i-1}.
              \]
              Subject to the convention that failed verifier checks are absorbing, set $\mathsf{State}(\mathbf{tr}_i)=1$ if and only if $\mathbf{tr}_i$ is sumcheck valid and
              \[
                  \Delta_{U_{i-1}}
                  \bigl(\varphi_{i-1},\mathsf{cC}^{(i-1)}\bigr)
                  \le\delta_{i-1,0}.
              \]
              Otherwise set $\mathsf{State}(\mathbf{tr}_i)=0$.
    \end{enumerate}
    After the last oracle message, write $\mathbf{tr}_0:=\mathbf{tr}_1$
    for the complete transcript before the query seeds are sampled,
    with its state inherited from $\mathbf{tr}_1$.
    \begin{enumerate}
        \setcounter{enumi}{3}
        \item \textbf{Chained-query randomness.} Sample $\mu_1,\ldots,\mu_t$ independently and uniformly from $\{0,\ldots,n_M-1\}$, with replacement, and set
              \[
                  \mathbf{tr}^{\mathsf{query}}:=\mathbf{tr}_0\Vert\mu_1\Vert\cdots\Vert\mu_t.
              \]
              We set $\mathsf{State}(\mathbf{tr}^{\mathsf{query}})=1$ if and only if all of the following conditions hold:
              \begin{enumerate}
                  \item The algebraic transcript and all supplied authentication paths pass the verifier's checks.
                  \item Every base symbol is available and authenticated, and $\psi_0=\varphi_0\in\mathsf{cC}^{(0)}$.
                  \item $\mu_j\notin U_0$ for every $j\in\{1,\ldots,t\}$.
              \end{enumerate}
              Thus the final state is $1$ exactly when the verifier accepts.
    \end{enumerate}

    \paragraph{Bounding the soundness error.}
    Write $q:=|\F|$. Each transition bound below holds for every fixed
    preceding transcript of state $0$ and every prover response made before
    the relevant verifier randomness. Prefixes that already fail a verifier
    check remain in state $0$, so we consider only valid prefixes.
    For $i=M,\ldots,1$:
    \begin{enumerate}
        \item \textbf{Out-of-domain sampling.}
              Fix the prefix $\mathbf{tr}'_{i,\ell}$ before the three OOD points.
              Its state is $0$, so the aggregate constrained proximity condition
              in the second branch of the OOD state definition is false.
              A transition to state $1$ therefore requires either a collision
              in the first branch or the exceptional-count event in the third
              branch. We first bound the collision probability.

              Set
              $L=|\operatorname{List}
                  (\Ccal_{i,\ell-1},\varphi_{i,\ell-1},\delta_{i,\ell-1})|$,
              and fix distinct $u,v$ in this list.
              Write
              $\hat u(\bm X,Z)=\hat u_l(\bm X)+Z\hat u_r(\bm X)$,
              and similarly for $v$.
              Since $u\ne v$, at least one of $\hat u_l-\hat v_l$ and $\hat u_r-\hat v_r$ is a nonzero multilinear polynomial of total degree at most $m_i-\ell$.
              The three response lines of $u$ and $v$ can agree only if this polynomial vanishes at all three independent OOD points.
              By Schwartz--Zippel, this has probability at most
              $((m_i-\ell)/q)^3$.
              A union bound over unordered pairs gives
              \[
                  \Pr[\text{an OOD collision}]
                  \le\binom{L}{2}\left(\frac{m_i-\ell}{q}\right)^3
                  \le\epsilon_{\mathrm{od}}(i,\ell),
              \]
              since $L\le L_{i,\ell-1}$.

              For the exceptional-count event, apply
              \Cref{lem:spoiled-mca-inheritance} with the original word,
              spoiled set, and radii from the state definition, and with
              $\tau=\tau_{i,\ell}$ and $L=L_{i,\ell}$.
              The original word and $U_i$ are fixed by the prefix, the
              required list bound holds by definition of $L_{i,\ell}$,
              and the radius condition is an assumption of
              \Cref{thm:roundbyround}. Since $a=m_i-\ell$, the lemma's
              parameter $\theta$ is exactly $\theta_{i,\ell}$, and
              \eqref{eq:spoiled-mca-tail} gives
              \begin{equation}\label{eq:ood-exceptional-tail}
                  \Pr_{\overrightarrow{\mathbf x}_{i,\ell}}
                  \left[A_{i,\ell}>\tau_{i,\ell}-1+q\theta_{i,\ell}\right]
                  \le\theta_{i,\ell}.
              \end{equation}
              Combining the two OOD events gives
              \[
                  \Pr\left[
                      \mathsf{State}(\mathbf{tr}^{(0)}_{i,\ell})=1
                      \,\middle|\,
                      \mathsf{State}(\mathbf{tr}'_{i,\ell})=0
                      \right]
                  \le\epsilon_{\mathrm{od}}(i,\ell)+\theta_{i,\ell}.
              \]

        \item \textbf{Sumcheck and folding randomness.}
              Fix a valid prefix $\mathbf{tr}^{(0)}_{i,\ell}$ of state $0$ and the prover's response polynomials.
              There is no OOD collision, the aggregate original condition is bad,
              \[
                  \Delta_{U_i}\left(
                  \varphi_{i,\ell-1},
                  \mathsf{cC}^{(i,\ell-1)}
                  \right)>\delta_{i,\ell-1},
              \]
              and $A_{i,\ell}\le\tau_{i,\ell}-1+q\theta_{i,\ell}$.
              By the simultaneous witness-inheritance conclusion of
              \Cref{lem:spoiled-mca-inheritance}, for these fixed response
              lines the probability over $z_{i,\ell}$ of an exceptional
              folded witness is at most
              \[
                  \theta_{i,\ell}+\frac{\tau_{i,\ell}-1}{q}.
              \]
              Outside this event, every folded spoiled-list candidate satisfying all three OOD equations is the fold of some $f\in\mathcal L_{i,\ell-1}$ whose three complete response lines equal the prover's lines.

              We must also account for the batching of the OOD equations.
              For fixed $z_{i,\ell}$ and
              $c\in\operatorname{List}_{U_i}
                  (\Ccal_{i,\ell},\varphi_{i,\ell},\delta_{i,\ell})$, put
              \[
                  \begin{aligned}
                      R(c)   & :=
                      \sum_{\mathbf b\in\{0,1\}^{m_i-\ell}}
                      \hat w_{i,\ell-1}
                      (\hat c(\mathbf b),\mathbf b,z_{i,\ell}),   \\
                      e_a(c) & :=\hat c(\mathbf x^{(a)}_{i,\ell})
                      -B^{(a)}_{i,\ell}(z_{i,\ell}),
                      \qquad a\in\{1,2,3\}.
                  \end{aligned}
              \]
              By the aggregate weight and target updates, $c$ satisfies the new constraint if and only if
              \[
                  (R(c)-h_{i,\ell}(z_{i,\ell}))
                  +\sum_{a=1}^3
                  \gamma^{\mathsf{OOD},(a)}_{i,\ell}e_a(c)=0.
              \]
              The candidate list is independent of the fresh OOD batching coefficients.
              If $e_a(c)\ne0$ for some $a$, then fixing the other two coefficients uniquely determines $\gamma^{\mathsf{OOD},(a)}_{i,\ell}$.
              Equivalently, the equation defines an affine hyperplane with $q^2$ solutions in $\F^3$, so its probability is $1/q$.
              A union bound over at most $L_{i,\ell}$ candidates therefore bounds the probability of a constrained candidate with
              $(e_1(c),e_2(c),e_3(c))\ne0$ by $L_{i,\ell}/q$.
              If all three errors are zero, the new constraint requires $R(c)=h_{i,\ell}(z_{i,\ell})$.

              Outside these two events, a common constrained folded witness must come from an original candidate matching all three complete response lines.
              If no such original candidate exists, the next state is $0$.
              Otherwise, the absence of an OOD collision makes this candidate $f$ unique and fixes it before $z_{i,\ell}$ is sampled.
              Since the aggregate original condition is bad, $f$ violates the old aggregate constraint.
              Define its true sumcheck polynomial using the pre-fold weight:
              \[
                  A_f(X):=
                  \sum_{\bm b\in\{0,1\}^{m_i-\ell}}
                  \hat w_{i,\ell-1}
                  \bigl(\hat f(\bm b,X),\bm b,X\bigr).
              \]
              Sumcheck validity and the violated constraint imply
              \[
                  A_f(0)+A_f(1)
                  \ne \sigma_{i,\ell-1}
                  =h_{i,\ell}(0)+h_{i,\ell}(1).
              \]
              Hence $A_f-h_{i,\ell}$ is a nonzero polynomial of degree at most $2$, fixed before the challenge.
              For $c=\operatorname{Fold}(f,z_{i,\ell})$, we have
              $R(c)=A_f(z_{i,\ell})$.
              Thus, once all OOD errors are zero, the new aggregate constraint can hold only if $z_{i,\ell}$ is a root of $A_f-h_{i,\ell}$, an event of probability at most $2/q$.
              Combining these events gives
              \[
                  \Pr_{z_{i,\ell},\boldsymbol\gamma^{\mathsf{OOD}}_{i,\ell}}
                  \left[
                      \mathsf{State}(\mathbf{tr}^{(1)}_{i,\ell})=1
                      \,\middle|\,
                      \mathsf{State}(\mathbf{tr}^{(0)}_{i,\ell})=0
                      \right]
                  \le \theta_{i,\ell}+\frac{\tau_{i,\ell}-1}{q}
                  +\frac{L_{i,\ell}}{q}
                  +\frac{2}{q}.
              \]
        \item \textbf{Supplying the next oracle.}
              This transition uses no verifier randomness.
              The boundary words both have length $n_{i-1}$, and $m_i-s_i=m_{i-1}$.
              Since $\Ccal_{i,s_i}=\Ccal_{i-1}$ and the weight and target are unchanged at the boundary, 
              we have $\mathsf{cC}^{(i,s_i)}=\mathsf{cC}^{(i-1)}$.
              The radius assumption in \Cref{thm:roundbyround} gives $\delta_{i,s_i}=\delta_{i-1,0}$, including when $i=1$.
              Suppose $\mathsf{State}(\mathbf{tr}_i)=1$.
              Then some $c\in\mathsf{cC}^{(i-1)}$ satisfies
              \[
                  \Delta_{U_i}(\varphi_{i,s_i},c)
                  \le
                  \Delta_{U_{i-1}}(\varphi_{i-1},c)
                  \le\delta_{i-1,0}
                  =\delta_{i,s_i},
              \]
              where the first inequality is \eqref{eq:spoiled-boundary-monotonicity}.
              Since sumcheck validity is preserved upon taking prefixes,
              $\mathsf{State}(\mathbf{tr}^{(1)}_{i,s_i})=1$.
              By contraposition, every state-$0$ prefix remains in state $0$ for every supplied oracle, even if chosen adaptively.
              Thus this transition contributes zero soundness error.
        \item \textbf{Chained-query randomness.}\label{item:queryrandomness}
              Fix the complete prequery transcript $\mathbf{tr}_0$ of state $0$. The set $U_0$ is now fixed.
              If an algebraic check, a base authentication, or the exact base-code check fails,
              the verifier rejects. Otherwise
              $\psi_0=\varphi_0\in\mathsf{cC}^{(0)}$ and $A_0=\varnothing$, and hence
              \[
                  \Delta_{U_0}(\varphi_0,\mathsf{cC}^{(0)})
                  =\frac{|U_0|}{n_M}.
              \]
              Indeed, every spoiled distance is at least $|U_0|/n_M$, and the candidate $c=\varphi_0$ attains this value.
              At $i=1$, the next-oracle state definition applies to $\mathbf{tr}_1=\mathbf{tr}_0$ after receiving $\varphi_0$.
              Since this prequery state is $0$ and the algebraic checks pass, the displayed quantity is greater than $\delta_{0,0}$.
              An accepted chain must have $\mu\notin U_0$; authentication failures can only cause further rejection. The $t$ seeds are independent and uniform, so
              \[
                  \Pr\left[
                      \mathsf{State}(\mathbf{tr}^{\mathsf{query}})=1
                      \,\middle|\,\mathbf{tr}_0
                      \right]
                  \le\left(1-\frac{|U_0|}{n_M}\right)^t
                  \le(1-\delta_{0,0})^t.
              \]
              Coincident reductions of different seeds modulo a lower-layer length do not affect this calculation: each query tests the same fixed set $U_0$ using an independent top-layer seed.
    \end{enumerate}

    \paragraph{Joint error bound and witness inheritance.}
    To obtain the stated acceptance bound, apply the joint estimate \eqref{eq:spoiled-mca-joint} to the OOD points and folding challenge together. 
    Fix any valid prefix immediately before the OOD samples of step $(i,\ell)$; its state need not be $0$. 
    The word and spoiled set are fixed at this point. 
    An OOD collision has probability at most $\epsilon_{\mathrm{od}}(i,\ell)$, and the probability that the chosen responses and the fresh challenge admit an exceptional folded candidate is at most $\beta(i,\ell)$. 
    The latter bound allows responses chosen after the OOD points and is applied without conditioning on the exceptional-count event used in the state analysis.

    For each fixed folding challenge, the false-batching calculation above bounds by $L_{i,\ell}/q$ the probability that any candidate in the folded spoiled list satisfies the aggregate constraint while violating an OOD equation. 
    Outside an OOD collision, at most one original candidate matches all three complete response lines, 
    and this candidate is fixed before the folding challenge. 
    If it violates the old aggregate constraint, sumcheck validity makes $A_f-h_{i,\ell}$ a nonzero polynomial of degree at most two. 
    The probability that its fold nevertheless satisfies the new constraint and all three OOD equations is therefore at most $2/q$. 
    This argument applies to an arbitrary valid prefix, 
    even when other nearby candidates satisfy the old constraint.

    Exclude these four events at every folding step, as well as acceptance of the chained queries when $|U_0|/n_M>\delta_{0,0}$. 
    Conditioning on the preceding history at each step and taking a union bound shows that their union has probability at most
    \begin{equation}\label{eq:listfold-inheritance-error}
        \kappa:=
        \sum_{i=1}^{M}\sum_{\ell=1}^{s_i}
        \left(
            \epsilon_{\mathrm{od}}(i,\ell)+\beta(i,\ell)
            +\frac{L_{i,\ell}}q+\frac2q
        \right)
        +(1-\delta_{0,0})^t.
    \end{equation}
    The query term follows from the preceding calculation for every fixed prequery transcript with $|U_0|/n_M>\delta_{0,0}$.

    In an accepting execution outside this union, the authenticated base word belongs to $\mathsf{cC}^{(0)}$ and has spoiled distance at most $\delta_{0,0}$ from itself. Trace this codeword backwards. 
    At each oracle boundary, \eqref{eq:spoiled-boundary-monotonicity} preserves the required proximity and aggregate constraint. 
    At each folding step, the absence of false batching and exceptional inheritance supplies an original candidate matching the complete response lines;
    the sumcheck bound ensures that it satisfies the old aggregate constraint. 
    Thus the base word is the iterated fold of a codeword $c^*\in\mathsf{cC}^{(M)}$ satisfying $\Delta_{U_M}(\varphi_M,c^*)\le\delta_M$ and the first three full-line identities. 
    The absence of a first-step OOD collision makes $c^*$ the unique member of the fixed top decoding list matching those lines. 
    Consequently, the probability of acceptance without this witness-inheritance conclusion is at most $\kappa$.

    In the ordinary oracle model $U_M=\varnothing$. 
    If the initial word is farther than $\delta_M$ from $\mathsf{cC}^{(M)}$, the conclusion
    is impossible, so acceptance has probability at most $\kappa$.
    This is bounded by the expression in \Cref{thm:roundbyround}, which allows $2L_{i,\ell}/q$ in place of $L_{i,\ell}/q$ at each step.

\end{proof}

\subsection{Knowledge extraction for a fixed evaluation prefix}\label{proof:knowledge-soundness}
We prove \Cref{thm:knowledge-soundness}.
\begin{lemma}[Predicate forking]\label{lem:predicate-forking}
    Let $N=\mathrm{poly}(\lambda)$ and let $\eta(\lambda)$ be a negligible function. Let
    $
        \Phi:\mathcal{R}^{*}\rightarrow\{0,1\}
    $
    be a predicate with $\Phi(\emptyset)=1$ such that, for every
    $0\le t<N$ and $(\rho_1,\ldots,\rho_t)\in\mathcal{R}^t$ satisfying
    $
        \Phi(\rho_1,\ldots,\rho_t)=1,
    $
    we have
    $
        \Pr_{\rho_{t+1}\gets\mathcal{R}}
        \left[
            \Phi(\rho_1,\ldots,\rho_t,\rho_{t+1})=1
            \right]
        \geq
        1-\eta(\lambda).
    $

    Suppose that, for a malicious prover
    $\mathsf{Prv}^*$, the indicator algorithm $A$ such that
    \[
        A(\rho)
        :=
        \bm{1}\iff\!\left[
            \mathsf{Vrf}^{\mathsf{Prv}^*}(\rho)=1
            \right]
    \]
    satisfies
    \[
        \Pr_{\rho\gets\mathcal{R}}
        [A(\rho)=1]
        \geq \epsilon\geq1/\mathrm{poly}(\lambda).
    \]

    Then there exists an extractor $\mathsf{Ext}^{\mathsf{Prv}^*}$ using an expected number of prover executions at most $N/\epsilon$ such that, except with probability at most
    $N\eta(\lambda)/\epsilon$, which is negligible, it outputs
    $
        \rho_1,\ldots,\rho_N
    $
    satisfying
    $
        A(\rho_j)=1
    $
    for all
    $
        j\in[N],
    $
    and
    $
        \Phi(\rho_1,\ldots,\rho_N)=1.
    $
    If one trial, including sampling and execution of $A$, costs at most $T$, the expected sampling runtime is $O(NT/\epsilon)$.
\end{lemma}
\begin{proof}
    The extractor repeatedly samples
    $
        \rho\gets\mathcal R
    $
    independently and keeps $\rho$ whenever $A(\rho)=1$. It stops after collecting $N$ accepting samples
    $
        \rho_1,\ldots,\rho_N.
    $

    Write
    \[
        \alpha:=\Pr_{\rho\gets\mathcal R}[A(\rho)=1]\geq\epsilon>0.
    \]
    The waiting times between successive retained samples are geometric with parameter $\alpha$. The procedure therefore terminates almost surely and the expected number of prover executions is
    $
        N/\alpha\le N/\epsilon.
    $
    Charging at most $T$ per trial gives expected sampling runtime $O(NT/\epsilon)$.
    By construction,
    $
        A(\rho_j)=1
    $
    for all
    $
        j\in[N].
    $

    The retained samples are independent and have distribution $\mathcal R$ conditioned on $A=1$.
    For every fixed good retained prefix $s=(\rho_1,\ldots,\rho_t)$ with $0\le t<N$, the extension hypothesis gives
    \[
        \begin{aligned}
            \Pr[\Phi(s,\rho)=0\mid A(\rho)=1]
            &=\frac{\Pr[\Phi(s,\rho)=0\ \wedge\ A(\rho)=1]}{\alpha}\\
            &\le\frac{\eta(\lambda)}{\alpha}
            \le\frac{\eta(\lambda)}{\epsilon},
        \end{aligned}
    \]
    where $\Phi(s,\rho)$ denotes the predicate on the concatenated sequence.
    Since $\Phi(\emptyset)=1$, failure of the final predicate requires a first failure at one of the $N$ retained extensions.
    Conditioning on the preceding retained samples and taking a union bound over these first-failure events yields
    \[
        \Pr[\Phi(\rho_1,\ldots,\rho_N)=0]
        \le\frac{N\eta(\lambda)}{\alpha}
        \le\frac{N\eta(\lambda)}{\epsilon}.
    \]
    This is negligible because $N$ and $1/\epsilon$ are polynomially bounded.
\end{proof}
\begin{proof}[Proof of \Cref{thm:knowledge-soundness}]
    Completeness follows from the honest encoding and the equality-weight identity for $\widehat w_M(X_0,\bm X)=X_0\Eq_{\mathbf x}(\bm X)$ and $\sigma_M=y$. Binding of the deterministic commitment algorithm follows from injectivity of the encoding and collision resistance of the canonical Merkle construction: distinct polynomial inputs give distinct encoded words, so equal roots yield a hash collision.
    For knowledge extraction, work first with partial authenticated oracles. The Merkle query-table extraction described in \Cref{subsec:knowledge-soundness} supplies the fixed top partial word $\psi_M$ and authentication paths $\boldsymbol\pi_M$ for every available coordinate, and transfers the following rewindable execution except for the error $\epsilon_{\mathsf{MT}}$. Use the field-valued completions $\varphi_i$ and the enlarged spoiled sets defined above. This does not require preimages for unavailable leaves or a completed word having the original root.
    Write $q:=|\F|$. Let
    $
        \nu := \sum_{i=1}^M s_i
    $
    be the total number of folding steps, and set
    $
        N := 2^\nu = \frac{k_M}{k_0}.
    $
    We construct an extractor that recovers the message corresponding to a codeword $c^*\in\mathsf{cC}^{(M)}$ satisfying $\Delta_{U_M}(\varphi_M,c^*)\le\delta_M$.

    Let $\xi$ be the public transcript prefix sampled by the actual evaluation, ending after the first OOD points, the response lines $B_{M,1}^{(a)}$, and the first sumcheck polynomial, but before $z_{M,1}$ is sampled. Let $P$ be the corresponding complete saved rewind configuration supplied to the extractor. It includes $\xi$, the prover's private state and fixed random tape, and the fixed public oracles. The commitment remains unchanged; the OOD points and lines are messages of this evaluation. The extractor does not choose or resample $\xi$.
    Outside the OOD collision event, at most one codeword in $\operatorname{List}(\Ccal_M,\varphi_M,\delta_M)$ satisfies the three full-line identities recorded in $\xi$. Let $c(P)$ denote the unique such codeword when it exists, and leave $c(P)$ undefined when there are zero or multiple such codewords.
    By \Cref{lem:spoiled-mca-inheritance}, outside the exceptional challenges,
    every nearby folded candidate satisfying the three OOD equations is the fold of a nearby original candidate matching the complete response lines, with the radius loss allowed by \Cref{thm:roundbyround}.
    The sumcheck bound also applies candidate by candidate at an arbitrary prefix: after the complete OOD response lines have selected an original candidate, that candidate is fixed before the folding challenge. If it violates the current aggregate constraint, its true sumcheck polynomial and the prover's polynomial differ by a nonzero polynomial of degree at most two, because the verifier checks the latter's sum at $0$ and $1$. A constrained folded witness can therefore descend from this invalid candidate only at one of at most two roots, with probability at most $2/q$. This argument does not require all other nearby candidates to violate the current constraint.
    Tracing an accepted base codeword backwards through this inheritance and \eqref{eq:spoiled-boundary-monotonicity}, and excluding the false batching, sumcheck, and missed-consistency events bounded in \Cref{proof:roundbyround},
    therefore identifies the same $c^*=c(P)\in\mathsf{cC}^{(M)}$ with $\Delta_{U_M}(\varphi_M,c^*)\le\delta_M$ for every such accepting continuation of $P$. Over the honest distribution of prefixes and continuations, the probability of acceptance without this conclusion is bounded by \eqref{eq:listfold-inheritance-error}. An accepted base word has no unavailable coordinates, so it provides the starting codeword for this backward inheritance.

    To match the probability comparison in \Cref{def:pcs}, the extractor first continues the supplied configuration $P$ once with honest verifier coins. If this continuation rejects, it outputs $\bot$. If it accepts, the extractor rewinds to $P$ and collects exactly $N$ accepting continuations using independent subsequent verifier coins. It then performs the reconstruction below and outputs $\bot$ if the rank or final witness check fails; it does not retry until a valid witness is obtained.

    Write $\epsilon_P:=\Pr[\mathrm{Accept}\mid P]$, and let $\mathcal D(P)$ be the probability that the honest-prefix experiment supplies $P$, before conditioning on the acceptance gate. A prefix passing that gate has $\epsilon_P>0$. Gathering $N$ accepting continuations costs an expected $N/\epsilon_P$ trials conditional on passing the gate, but the probability of this happening at $P$ is $\mathcal D(P)\epsilon_P$. Thus the unconditional expected number of rewind trials is at most
    \[
      \sum_{P:\epsilon_P>0}
        \mathcal D(P)\epsilon_P\frac{N}{\epsilon_P}
      \le N.
    \]
    This avoids any assumption that every selected prefix has noticeable acceptance probability.

    Let $\widehat{\mathbf f}\in\F^{k_M}$ be the message corresponding to $c^*$, that is,
    $
        c^*=\mathsf{Enc}_{C_M}(\widehat{\mathbf f}).
    $
    We show how to recover $\widehat{\mathbf f}$ without decoding $\varphi_M$ directly.

    Let $\rho$ be the complete future verifier random tape for a continuation of the fixed prefix $P$, with all challenges sampled in advance, including those unused if the execution rejects early. Let
    $
        \mathbf z(\rho)
        =(z_1,\ldots,z_\nu)\in\F^\nu
    $
    denote the sequence of folding challenges on this tape. Before conditioning on acceptance, $\mathbf z(\rho)$ is uniform in $\F^\nu$.
    For $\mathbf z\in\F^\nu$, define its expansion vector
    $
        \exp_\nu(\mathbf z)
        :=
        \left(
        \prod_{j=1}^{\nu} z_j^{b_j}
        \right)_{\mathbf b\in\{0,1\}^{\nu}}
        \in\F^N.
    $

    Define $\Phi(\emptyset)=1$. For $1\le t\le N$, set
    $\Phi(\rho_1,\ldots,\rho_t)=1$ if and only if the vectors
    \[
        \exp_\nu(\mathbf z(\rho_1)),\ldots,
        \exp_\nu(\mathbf z(\rho_t))
    \]
    are linearly independent.

    We first verify that $\Phi$ satisfies the condition of \Cref{lem:predicate-forking}. Suppose that $\Phi(\rho_1,\ldots,\rho_t)=1$ for $t<N$. Let $W$ be the span of the corresponding expansion vectors. Since $\dim W<N$, there exists a nonzero vector $a\in\F^N$ orthogonal to $W$.
    Define
    \[
        p(\mathbf z)
        :=
        \left\langle a,\exp_\nu(\mathbf z)\right\rangle .
    \]
    The polynomial $p$ is a nonzero multilinear polynomial of total degree at most $\nu$. Therefore, by the Schwartz--Zippel lemma,
    \[
        \Pr_{\mathbf z\gets\F^\nu}
        \left[
            \exp_\nu(\mathbf z)\in W
            \right]
        \leq
        \frac{\nu}{|\F|}.
    \]
    The rejection-sampling construction of \Cref{lem:predicate-forking} therefore yields the required rows, subject to the rank check. We account for its error over the initial acceptance gate below, rather than assume a negligible conditional error for every prefix. The extractor collects
    $
        \rho_1,\ldots,\rho_N
    $
    such that all corresponding executions accept, and tests that
    $
        \exp_\nu(\mathbf z(\rho_1)),\ldots,
        \exp_\nu(\mathbf z(\rho_N))
    $
    are linearly independent.

    It remains to show how these accepting executions determine $\widehat{\mathbf f}$.

    Write the top-level message in $N$ blocks of length $k_0$,
    \[
        \widehat{\mathbf f}
        =
        \left(
        \widehat{\mathbf f}_{\mathbf b}
        \right)_{\mathbf b\in\{0,1\}^{\nu}},
        \qquad
        \widehat{\mathbf f}_{\mathbf b}\in\F^{k_0}.
    \]
    By foldability, folding an honest codeword with challenge vector $\mathbf z$ corresponds to evaluating the associated multilinear polynomial in the folded variables. Hence the message of the final base codeword is
    \[
        \mathsf{Fold}_{\mathbf z}(\widehat{\mathbf f})
        =
        \sum_{\mathbf b\in\{0,1\}^{\nu}}
        \exp_\nu(\mathbf z)[\mathbf b]\,
        \widehat{\mathbf f}_{\mathbf b}.
    \]

    For every accepting execution $\rho_j$, let $\mathbf u_j\in\F^{k_0}$ be the message corresponding to its final oracle $\varphi_0^{(j)}$, recovered by the assumed base-code decoder. On executions without the exceptional events in the witness-inheritance argument, every continuation of the same prefix identifies the same $c^*$. Therefore,
    \[
        \mathbf u_j
        =
        \mathsf{Fold}_{\mathbf z(\rho_j)}
        (\widehat{\mathbf f})
    \]
    for every $j\in[N]$.

    Let $E\in\F^{N\times N}$ be the matrix whose $j$-th row is
    $
        \exp_\nu(\mathbf z(\rho_j)),
    $
    let $U\in\F^{N\times k_0}$ have rows $\mathbf u_j$, and let $F\in\F^{N\times k_0}$ have rows $\widehat{\mathbf f}_{\mathbf b}$. Then
    $
        U=EF.
    $
    By the definition of $\Phi$, the rows of $E$ are linearly independent, so $E$ is invertible. The extractor therefore computes
    $
        F=E^{-1}U.
    $
    Thus the extractor recovers the message
    $\widehat{\mathbf f}$ corresponding to $c^*$. Let $\widehat f$ be
    the multilinear polynomial whose coefficient vector is
    $\widehat{\mathbf f}$. Since
    $
        c^*
        =
        \operatorname{Enc}_{\Ccal_M}(\widehat f)
    $
    and
    $
        \Delta_{U_M}(\varphi_M,c^*)\leq\delta_M,
    $
    we obtain
    $
        \Delta_\bot\left(
        \psi_M,
        \operatorname{Enc}_{\Ccal_M}(\widehat f)
        \right)
        \leq\delta_M.
    $
    Here the last implication is \eqref{eq:partial-spoiled-domination}.

    Furthermore, $c^*\in\mathsf{cC}^{(M)}$. The original top constraint therefore gives $\widehat f(\mathbf x)=y$. The candidate selected by the first response lines also satisfies
    \[
      \widehat f(\mathbf x)=y,\qquad
      \widehat f(\mathbf x_{M,1}^{(a)},Z)
        \equiv B_{M,1}^{(a)}(Z)
        \quad(a=1,2,3).
    \]
    The paths $\boldsymbol\pi_M$ authenticate every available symbol of $\psi_M$ under $\mathbf{cm}$. Together with the erasure-distance bound and the OOD lines recorded in the supplied prefix $\xi$, these are exactly the requirements on $(\widehat f,\psi_M,\boldsymbol\pi_M)$ for the instance $(\mathbf{cm},\mathbf x,y)$ of $R_{\mathsf{Eval},\mathsf{pp}}^\xi$. Equivalently, at least $\lceil(1-\delta_M)n_M\rceil$ authenticated top coordinates agree with the extracted encoding. The extractor verifies this relation and returns the triple only if it holds.

    It remains to bound the effect of the exceptional events under rejection sampling. Call an accepting continuation of $P$ bad if $c(P)$ is undefined, if it fails membership in $\mathsf{cC}^{(M)}$ or the bound $\Delta_{U_M}(\varphi_M,c(P))\le\delta_M$, or if its iterated fold under that continuation's challenges differs from the authenticated base word. This event depends only on the fixed top candidate and the continuation, independently of the extractor's accumulated hash-query records. Let $b(P)$ be the probability of this event for a fresh continuation conditional on $P$. The global witness-inheritance bound \eqref{eq:listfold-inheritance-error} gives
    \[
        \sum_P\mathcal D(P)b(P)\le\kappa.
    \]
    Conditional on the gate passing at $P$, the probability that one of the $N$ accepted continuations is bad is at most $Nb(P)/\epsilon_P$. Multiplying by the probability of passing the gate there and summing gives at most $N\kappa$. Including the initial accepting continuation gives the upper bound $(N+1)\kappa$.
    Similarly, for every fixed good retained prefix, a fresh trial produces a row in its span with probability at most $\nu/q$ before conditioning on acceptance. Conditioning on acceptance increases this bound to at most $\nu/(q\epsilon_P)$. A union bound over the $N$ possible first failures gives conditional rank-failure probability at most $N\nu/(q\epsilon_P)$. Multiplying by the gate probability $\mathcal D(P)\epsilon_P$ and summing bounds the unconditional probability of rank failure by $N\nu/q$.

    The extractor outputs a valid witness only when its initial continuation accepted. Conversely, except with probability at most $(N+1)\kappa+N\nu/q$, an initially accepting partial-oracle continuation leads to successful reconstruction for the supplied prefix $\xi$. The Merkle reduction adds at most $\epsilon_{\mathsf{MT}}$ to the acceptance/extraction comparison, with the expected-time query bound handled as in \Cref{subsec:knowledge-soundness}. All these quantities are negligible, and $N\le n_M$ and the expected trial count above are polynomial. This proves the expected running time and the probability comparison of \Cref{def:pcs}. Candidate uniqueness applies to continuations of the same prefix; this argument does not identify a single polynomial across different evaluation prefixes sharing a commitment.

\end{proof}

\subsection{Complexity Analysis}
\begin{itemize}
    \item \textbf{Rounds.} The protocol has $O\!\left(\sum_{i=1}^{M} s_i\right)$ rounds of interaction, dominated by the sumcheck phases across layers.
    \item \textbf{Proof length.} Each folding step sends one degree-$2$
          polynomial $h_{i,\ell}$ and three degree-$1$ polynomials
          $B_{i,\ell}^{(a)}$.
          Thus the prover's algebraic transcript has
          $O(\sum_{i=1}^M s_i)$ field elements.
          The $t$ chained queries open recursive fibers at every layer.
          Counting individual field symbols, their responses and the exact
          base-code check use $O(t\sum_{i=1}^M2^{s_i}+n_0)$ field elements.
          These counts exclude oracle commitments and Merkle authentication paths.
    \item \textbf{Commitment time.} Encoding the top-layer oracle $\varphi_M$ takes $O(n_M \log n_M)$ time. This is also the total commitment time.
    \item \textbf{Prover time.} The prover's time is dominated by the sumcheck computations and the folding operations. Each sumcheck round requires $O(n_i)$ time to compute the univariate polynomials, and each folding operation requires $O(n_i)$ time. Thus, the total prover time is $O\!\left(\sum_{i=1}^{M} s_i n_i\right)$.
    \item \textbf{Input queries.} The $t$ chains each query a
          $2^{s_M}$-symbol fiber in the top oracle, for at most $t2^{s_M}$
          individual field-symbol queries.
    \item \textbf{Proof queries.} Counting individual field symbols,
          the lower-oracle queries cost
          $O(tM+t\sum_{i=1}^{M-1}2^{s_i}+n_0)$, including the exact base-code
          check. If recursive fibers are packed into single oracle symbols,
          the consistency-query count is $O(tM)$.
    \item \textbf{Verification time.} The verifier checks
          $\sum_{i=1}^M s_i$ sumcheck equations and performs the recursive
          folding checks using $O(t\sum_{i=1}^M2^{s_i})$ field operations.
          Full verification also includes evaluating the aggregate weights,
          the exact base-code check, and Merkle authentication.
\end{itemize}

\end{document}